\documentclass[a4paper,11pt]{article}
\pdfoutput=1 %

\usepackage{jcappub} %
\usepackage[export]{adjustbox}
\usepackage{subfigure} 
\usepackage[table,xcdraw]{xcolor}

\usepackage[T1]{fontenc} %
\usepackage{graphicx}	%
\usepackage{amsmath}	%
\usepackage{textcase}
\usepackage{widetext} %
\usepackage[normalem]{ulem}

\newcommand{\beq}{\begin{equation}}
\newcommand{\eeq}{\end{equation}}
\newcommand{\bea}{\begin{eqnarray}}
\newcommand{\eea}{\end{eqnarray}}
\newcommand{\bi}{\begin{itemize}}
\newcommand{\ei}{\end{itemize}}
\newcommand{\bfi}{\begin{figure}[!t]
\epsfxsize=9cm
\epsffile}
\newcommand{\bfig}{\begin{figure*}[!t]
\center{}
\epsfxsize=15cm
\epsffile}
\newcommand{\efi}{\end{figure}}
\newcommand{\efig}{\end{figure*}}
\newcommand{\no}{\nonumber}

\newcommand{\hmpc}{h/{\rm Mpc}}
\newcommand{\muKa}{\mu K\mathchar`-{\rm arcmin}}

\newcommand{\bfk}{{\boldsymbol{k}}}
\newcommand{\bfv}{{\boldsymbol{v}}}
\newcommand{\bfn}{{\boldsymbol{n}}}

\newcommand{\bfs}{{\boldsymbol{s}}}

\newcommand{\pgg}{P^{\rm s}_{\delta\delta}}
\newcommand{\mpgg}{\widetilde{P^{\rm s}_{\delta\delta}}}
\newcommand{\pgk}{{P^{\rm s}_{gk}}}
\newcommand{\mpgk}{\widetilde{P^{\rm s}_{gk}}}
\newcommand{\pkk}{P^{\rm s}_{kk}}
\newcommand{\mpkk}{\widetilde{P^{\rm s}_{kk}}}

\definecolor{zhuogreen}{HTML}{319556}

\definecolor{oldgray}{HTML}{999999}

\title{\boldmath Multi-Tracer Analysis of Galaxy Clustering and the Kinetic Sunyaev–Zel'dovich Effect for Future Cosmological Surveys}

\author[a]{Zhuoyang Li,}
\author[b,c]{Yi Zheng}

\affiliation[a]{Department of Astronomy, Tsinghua University, No. 30 Shuangqing Road Beijing 100084, China}
\affiliation[b]{School of Physics and Astronomy, Sun Yat-sen University, 2 Daxue Road, Tangjia, Zhuhai, 519082, China}
\affiliation[c]{CSST Science Center for the Guangdong-Hong Kong-Macau Greater Bay Area, SYSU, Zhuhai, 519082, China}

\emailAdd{lizhuoya23@mails.tsinghua.edu.cn}
\emailAdd{zhengyi27@mail.sysu.edu.cn}

\abstract{We study the synergy of galaxy clustering (GC) and kinetic Sunyaev--Zel'dovich (kSZ) effect from future cosmological surveys in this paper. The next generation of galaxy and CMB surveys are considered, and we compare the behaviors of the traditional slit-based spectroscopic galaxy survey (e.g. DESI) and the slitless spectroscopic galaxy survey (CSST as an example). For a more realistic forecast, non-linear models of redshift-space distortions (RSD) and kSZ effect are utilized in the Fisher matrix analyses. The results show that this synergy not only improves our constraints on dark energy and gravity, but also enhances our understanding of the gas distribution in and around dark matter halos.}

\begin{document}
\maketitle
\flushbottom

\section{Introduction}
\label{sec:Intro}

Both the redshift space distortion (RSD) effect in the galaxy clustering (GC)~\cite{Jackson72,Sargent77,Kaiser87} and the kinetic Sunyaev--Zel'dovich effects~\cite{kSZ1970,kSZ1972,kSZ1980} originate from the cosmic peculiar velocity field. They are complementary to each other on constraining cosmology and astrophysics. On the one hand, the velocity information encoded in the kSZ observation helps to improve the RSD constraint on the growth history of the cosmic structure~\cite{Sugiyama2017}. On the other hand, the tight constraints on the linear growth rate $f$ and the galaxy bias $b$ from the RSD observation can help break the parameter degeneracies between the optical depth $\tau$ and $f$, $b$ in the kSZ analysis~\cite{XiaoL2023}. In addition, as multi-tracers of the same matter velocity field, canceling the cosmic variance associated with both statistics improves the statistical precision~\cite{McDonald09}. As a result, the synergy between the GC and kSZ effects enables us to simultaneously constrain the properties of dark energy and gravity at cosmological scales~\cite{Okumura22}, and study the baryonic feedback effect on dark matter halo scales~\cite{Amodeo2021,ZhengY2024,Hadzhiyska2024}, the latter of which leads to one of the main systematics in the weak lensing (WL) analysis~\cite{JingYP2006,Semboloni2011,Harnois-Deraps2015,Bigwood2024}.

The next generations of galaxy redshift surveys, such as DESI~\cite{DESI2016}, Euclid~\cite{Euclid}, LSST~\cite{LSST2012}, CSST~\cite{CSST2026}, PFS~\cite{PFS12}, MUST~\cite{ZhaoC2024} and WST~\cite{Mainieri2024} et al., will observe one more order of magnitude galaxies than current ones, and will improve constraints on the cosmic expansion and structure growth histories to sub-percent levels. The coming generations of CMB surveys, such as AdvACT~\cite{Farren2023}, Simons Observatory (SO)~\cite{Ade2019}, CMB-S4~\cite{CMBS42019-2} and CMB-HD~\cite{CMBHD2020} et al., will improve the resolution of beyond half-sky CMB experiments to $\mathcal{O}(1')$ level, and suppress the instrument noise to $\mathcal{O}(10)-\mathcal{O}(1)\muKa$ levels. Individually, each experiment will leave impressive remarks on our understanding of the universe. The synergy of them, such as by the multi-tracer analysis of the GC and kSZ effects studied in this work, will set tighter constraints to both the cosmological and astrophysical physics. This possibility has been previously discussed in~\citep{Sugiyama2017,Okumura22} by applying the Fisher forecast technique. More importantly, \cite{LiSH2026a} first demonstrated from data, using CMASS and ACT, that a joint GC+kSZ analysis indeed improves the precision of cosmological parameter constraints relative to a GC-only analysis. %

In this work, we revisit the synergy between the GC and kSZ effects and aim to improve upon previous analyses in the following key aspects:

(1) \textit{Non-linear modelling}: Given the high signal-to-noise (S/N) ratios expected from future kSZ detections, linear theory becomes inadequate for accurately describing the kSZ statistics at the scales of interest~\cite{XiaoL2023}. To achieve a more realistic forecast, we employ a non-linear model for both the GC and kSZ effects, which incorporates the Finger-of-God (FoG) effect and the second-order nonlinear bias parameter $b_2$. This model, developed in~\cite{Zheng20,XiaoL2023}, has been successfully applied to analyze pairwise kSZ power spectra from observational data in~\cite{LiSH2024}. We acknowledge that our galaxy clustering model may not be sufficiently accurate on nonlinear scales compared to more sophisticated frameworks such as EFT~\cite{Maus2025,ChenSF2025}, which has more nuisance parameters than us to describe small scale physics. To mitigate this, we restrict our analysis to $k_{\rm max}=0.2\,h$/Mpc and argue that within this range the model is adequate for our primary goal, namely to quantify the improvement over GC-only analyses enabled by incorporating the kSZ signal. 

(2) \textit{Full-shape Analysis}: Moving beyond the classic GC approach that derives cosmological constraints from compressed parameters like RSD ($f\sigma_8$) and BAO parameters ($H(z)$, $D_A(z)$), we additionally perform a full-shape analysis. This method leverages additional information from the overall shape of the power spectrum for cosmological inference, thereby enhancing the constraining power~\cite{Brieden2021}. In doing so, we incorporate both the ShapeFit~\cite{Brieden2021} and full-modelling approaches, and they perform equally well in our analysis. %

(3) \textit{Optical Depth and Baryonic Physics}: In addition to cosmology, we also pay attention to constraining the optical depth $\tau$ from the kSZ effect. The degeneracy between $\tau$, the growth rate $f$, and the bias $b$ can be effectively broken by incorporating non-linear GC information~\cite{XiaoL2023}. Since the optical depth profile is sensitive to the gas density distribution in and around halos, its measurement provides a powerful probe of baryonic feedback effects~\cite{Amodeo2021,ZhengY2024,Hadzhiyska2024}. Insights gained into these effects can either inform priors for subgrid physics in hydrodynamic simulations~\cite{Crain2023} or improve our understanding of the baryonic damping of the matter power spectrum $S(k)$, which requires sub-percent precision for next-generation weak lensing analyses~\cite{Giri2021,Arico2021,Salcido2023}.

(4) \textit{Practical Survey Combinations}: From a practical standpoint, we present forecasts for a range of realistic combinations of future galaxy redshift surveys and CMB surveys.

A primary goal of this analysis is to perform a comprehensive multi-tracer study using a single, unified galaxy sample for both the galaxy clustering and kSZ signals. While targeting a high-mass halo catalog (e.g., $M_h > 10^{13} M_\odot/h$, as studied in~\cite{Chenzy2024}) would maximize the kSZ S/N due to a higher optical depth, it would necessitate introducing a separate set of nuisance parameters (e.g., $b_1$, $b_2$, $\sigma_v$) for that catalog. Therefore, for the kSZ analysis we choose to work with the same galaxy sample used for the galaxy clustering analysis. This approach avoids doubling the number of nuisance parameters and simplifies the joint analysis, despite a potential reduction in the kSZ S/N. It represents a more pragmatic and self-consistent framework for a comprehensive joint analysis of GC and kSZ effects.

The rest of the paper is organized as follows. Section~\ref{sec:method} provides an overview of the methodology employed in this study. Fisher matrix forecasts for Stage-IV and Stage-V surveys are presented in Sections~\ref{sec:result_stageIV} and~\ref{sec:result_stageV}, respectively. Section~\ref{sec:conclusion} is for conclusions and discussions. Throughout the paper, we adopt the Planck18 cosmology shown in Table~\ref{tab:fiducial_cosmology}~\cite{PLANK2018} .

\begin{table}[t!]
    \centering
    \caption{Fiducial cosmological parameters adopted in this work~\citep{PLANK2018}.}
    \label{tab:fiducial_cosmology}
    \begin{tabular}{c c c}
        \hline
        Parameter & Description & Fiducial value \\
        \hline
        $\Omega_{\rm b}$ & Baryon density parameter & $0.049$ \\
        $\Omega_{\rm dm}$ & Dark matter density parameter & $0.266$ \\
        $\Omega_{k}$ & Spatial curvature density parameter & $0$ \\
        $h$ & Dimensionless Hubble parameter & $0.674$ \\
        $H_0$ & Hubble constant $[\mathrm{km\,s^{-1}\,Mpc^{-1}}]$ & $67.4$ \\
        $\sigma_8$ & Matter fluctuation amplitude at $z=0$ & $0.811$ \\
        $w_0$ & Present-day dark energy equation-of-state parameter & $-1.0$ \\
        $w_a$ & Time-evolution parameter of dark energy & $0.0$ \\
        $\gamma$ & Growth index in $f=\Omega_{\rm m}(z)^\gamma$ & $6/11$ \\
        $\ln(10^{10}A_s)$ & Scalar fluctuation amplitude & $3.044$ \\
        $n_s$ & Scalar spectral index & $0.965$ \\

        \hline
    \end{tabular}
\end{table}

\section{Methodology}
\label{sec:method}

In this section we outline the methodology of this work, including the setup of the mock observations, the theoretical non-linear models of the GC and kSZ effects and the Fisher matrix technique.%

\subsection{Mock observations}
\label{subsec:mocks}
In this work, we consider both Stage-IV and Stage-V cosmological surveys. For the Stage-IV surveys, we adopt realistic experimental specifications, with particular attention to conservative CMB noise levels and the actual sky overlap between galaxy and CMB surveys. For the Stage-V era, we assume an idealized CMB experiment, and systematically vary the overlapping sky coverage fraction between the galaxy and CMB surveys to quantify its impact on the final cosmological constraints.

\subsubsection{Stage-IV surveys}
\label{subsubsec:stageIV-setup}

\begin{table*}%
\begin{center}
\centerline{\begin{tabular}{ccccccccc}\hline\hline
$z$  &   $V_{\rm GC}(V_{\rm kSZ})$   & $n_g$ & $b_g$ &   $M_{200c}$   & $\bar{\tau}^{\rm S4}(\bar{\tau}^{\rm SO})$ & $\theta_c^{\rm S4}(\theta_c^{\rm SO})$ & $R_N^{\rm S4}(R_N^{\rm SO})$\\
  &   $[({\rm Gpc}/h)^3]$    & $[10^{-4}(h/{\rm Mpc})^{3}]$ &   &   $[10^{12}M_\odot/h]$   & $[10^{-5}]$ & $[\rm arcmin]$ &  \\\hline
DESI\\\hline
0.0-0.2 & 0.26(0.15) & 225 & 1.41 & 16.2 & 4.62(5.95) & 1.31(1.93) & 20(33)\\
0.2-0.4 & 1.54(0.88) & 24.0 & 1.57 & 15.2 & 4.75(5.96) & 1.16(1.70) & 17(31)\\
0.6-0.8 & 5.22(2.98) & 11.8 & 1.71 & 7.60 & 3.52(4.17) & 1.16(1.62) & 24(47)\\
0.8-1.0 & 6.85(3.92) & 10.1 & 1.58 & 3.16 & 2.10(2.39) & 1.16(1.62) & 42(84)\\
1.0-1.2 & 8.18(4.67) & 4.90 & 1.48 & 1.36 & 1.20(1.35) & 1.08(1.54) & 73(154)\\
1.2-1.4 & 9.20(5.26) & 2.83 & 1.57 & 1.06 & 1.09(1.17) & 1.08(1.54) & 83(183)\\\hline
CSST\\\hline
0.0-0.3 & 1.03(0.47) & 148 & 1.15 & 5.27 & 1.90(2.39) & 1.31(1.85) & 48(81)\\
0.3-0.6 & 5.43(2.48) & 37.9 & 1.45 & 7.39 & 2.92(3.63) & 1.16(1.70) & 28(53)\\
0.6-0.9 & 10.6(4.83) & 15.7 & 1.75 & 7.23 & 3.51(4.13) & 1.16(1.62) & 25(48)\\
0.9-1.2 & 14.7(6.74) & 2.93 & 2.05 & 6.17 & 3.58(4.29) & 1.08(1.62) & 24(48)\\
1.2-1.5 & 17.6(8.05) & 0.17 & 2.35 & 4.97 & 3.65(4.21) & 1.08(1.54) & 25(51)\\\hline
PFS\\\hline
0.6-0.8 & 0.55(0.55) & 2.08 & 1.18 & 1.27 & 0.98(1.12) & 1.16(1.62) & 88(174)\\
0.8-1.0 & 0.72(0.72) & 6.66 & 1.26 & 1.03 & 0.89(1.01) & 1.08(1.54) & 95(199)\\
1.0-1.2 & 0.86(0.86) & 6.55 & 1.34 & 0.82 & 0.82(0.89) & 1.08(1.54) & 107(234)\\
1.2-1.4 & 0.96(0.96) & 8.87 & 1.42 & 0.64 & 0.73(0.77) & 1.08(1.47) & 123(281)\\
1.4-1.6 & 1.04(1.04) & 6.29 & 1.50 & 0.50 & 0.64(0.65) & 1.08(1.47) & 146(345)\\
1.6-2.0 & 2.23(2.23) & 3.58 & 1.62 & 0.35 & 0.47(0.48) & 1.01(1.39) & 202(498)\\
2.0-2.4 & 2.31(2.31) & 3.11 & 1.78 & 0.22 & 0.34(0.34) & 1.01(1.39) & 297(763)\\\hline
Euclid\\\hline
0.9-1.1 & 8.10(4.32) & 6.72 & 1.46 & 1.68 & 1.34(1.54) & 1.08(1.54) & 64(133)\\
1.1-1.3 & 9.35(4.99) & 5.46 & 1.61 & 1.56 & 1.41(1.57) & 1.08(1.54) & 63(135)\\
1.3-1.5 & 10.3(5.49) & 4.11 & 1.75 & 1.37 & 1.39(1.51) & 1.08(1.54) & 66(145)\\
1.5-1.8 & 16.6(8.87) & 2.55 & 1.90 & 1.07 & 1.21(1.28) & 1.08(1.47) & 79(180)\\\hline
\end{tabular}}
\end{center}
\caption{Details of the mock observations. (1) $V_{\rm GC}$ is the galaxy survey volume of each redshift bin. $V_{\rm kSZ}$ is the corresponding overlapped survey volume with SO and CMB-S4. The sky coverages of 4 surveys are 14000 $\rm deg^2$ (DESI), 17500 $\rm deg^2$ (CSST), 1464 $\rm deg^2$ (PFS), and 15000 $\rm deg^2$ (Euclid). We assume an 8000 $\rm deg^2$ sky overlap between DESI/CSST/Euclid and SO/CMB-S4, and that PFS is fully overlapped with SO/CMB-S4. (2) $n_g$ is the galaxy number density. For that of CSST, we have applied a moderate estimate of the redshift success rate: $f_z = f_z^0/(1+z)$ and $f_z^0 = 0.5$. (3) $b_g$ is the galaxy bias parameter derived with formulas proposed by survey white papers. For CSST, we adopt $b_g(z)=1+z$~\cite{GongY2019}. For DESI, it is calculated by $b_g(z) = \sum_i b_{g,i}(z) n_{g,i}(z)/n_{g,all}(z)$, with $n_{g,all}(z) = \sum_i n_{g,i}(z)$, $b_i$ coming from~\cite{DESI2016} and $i=\rm BGS,LRG,ELG$. (4) $M_{200c}$ is the halo mass inferred from $b_g$ by the $M_{200c}-b_g$ relationship of~\cite{Tinker2010}. (5) $\bar{\tau}$ is the observed halo optical depth evaluated assuming a Baryon correction model (BCM) of the gas density profile~\cite{ZhengY2024},  together with a Gaussian beam function and the AP filter. (6) $\theta_c$ is the AP filter radius that minimizes $R_N$ of the kSZ detection (eq.~(\ref{eq:R_N})) and (7) the corresponding $R_N$. Parameters with a superscript `S4' are for CMB-S4 and those with a superscript    `SO' are for SO. Finally, the galaxy redshift error of a survey is estimated by $\sigma_z = \sigma_{z,0}(1+z)$, with DESI ($\sigma_{z,0}=0$), CSST ($\sigma_{z,0}=0.002$), PFS ($\sigma_{z,0}=0$), and Euclid ($\sigma_{z,0}=0.001$).}
\label{tab:mock_setup}
\end{table*}

We combine two CMB experiments with four major spectroscopic surveys of the next generation in this work. Adopted CMB experiments are large aperture telescopes of the Simons Observatory (SO)~\cite{Ade2019} and the CMB-S4~\cite{CMBS42019-2}, whose detailed channel setups can be found in table 1 of~\cite{Ade2019} and table 2-3 of~\cite{CMBS42019-2}. For each experiment,  we consider a CMB+kSZ map derived from the constrained internal linear combination (cILC) technique~\cite{Remazeilles2011}, having an approximate beam FWHM of 1.5 arcmin. In order to remove contamination from tSZ or CIB which may bias the kSZ measurements, we assume the application of tSZ and CIB deprojections in the component separation procedure, which will result in conservative resultant noise levels of 9.89 $\muKa$~\cite{Ade2019} for SO and 3 $\muKa$ for CMB-S4~\cite{CMBS42019-2} after the foreground cleaning.

We caution that for CMB-S4, the quoted residual noise level of  $3\,\muKa$ is a rough estimate, without the detailed simulational modelling presented in works such as~\cite{Ade2019}. For SO, we only consider the \textit{Baseline Depth}, which corresponds to the configuration with 7 optics tubes. If the \textit{Goal Depth} design corresponding to 13 tubes is realized, the residual noise level would roughly lie between $4\,\muKa$ and $9.89\,\muKa$~\cite{SO2025}. The resulting cosmological constraints are therefore expected to fall between those forecast for SO and CMB-S4 in this paper.

Four considered galaxy surveys contain two ground-based slit spectroscopic surveys (DESI~\cite{DESI2016} and PFS~\cite{PFS12}), and the other two space-based slitless spectroscopic surveys (CSST~\cite{CSST2026} and Euclid~\cite{Euclid}). The survey volumes, galaxy number densities and galaxy density biases at various redshift bins are evaluated from survey setups of corresponding survey white papers, explained in detail in the caption of table~\ref{tab:mock_setup}, where we list the detailed specifications of the galaxy surveys.

\subsubsection{Stage-V surveys}
\label{subsubsec:stageV-setup}

Furthermore, we look ahead to  forecast the potential of even better cosmic surveys in the future, broadly categorized as Stage-V in this work. Our Stage-V setup includes two planned spectroscopic surveys: MUST(-like)~\cite{ZhaoC2024} and WST(-like)~\cite{Mainieri2024}, and an ideal CMB experiment, with ${\rm FWHM}\sim 1 \rm arcmin$ and a map noise of $1\muKa$ after the foreground cleaning, which can possibly be achieved by and sometimes quoted as CMB-HD~\cite{CMBHD2022} later. Given the uncertainty in the final observational footprints, we explore scenarios with sky overlap fractions of $40\%$, $70\%$, and $100\%$ between the galaxy and CMB surveys. Stage-V spectroscopic surveys will target significantly higher redshifts, leveraging the high abundance of emission-line galaxies to densely probe larger cosmic volumes~\cite{ZhaoC2024,Mainieri2024}. Survey details are summarized in table~\ref{tab:mock_setup_stageV}.

\begin{table*}[t!]
\begin{center}
\centerline{\begin{tabular}{ccccccccc}\hline\hline
$z$  &   $V_{\rm GC}$   & $n_g$ & $b_g$ &   $M_{200c}$   & $\bar{\tau}$ & $\theta_c$ & $R_N$\\
  &   $[({\rm Gpc}/h)^3]$    & $[10^{-4}(h/{\rm Mpc})^{3}]$ &   &   $[10^{13}M_\odot/h]$   & $[10^{-5}]$ & $[\rm arcmin]$ &  \\\hline
MUST\\\hline
0.1-0.7 & 6.44 & 57.0 & 1.60 & 1.27 & 4.79 & 0.83 & 8.95\\
0.9-1.4 & 20.8 & 24.9 & 2.02 & 0.52 & 3.89 & 0.78 & 11.6\\
2.2-3.5 & 60.9 & 2.10 & 4.50 & 0.25 & 5.28 & 0.72 & 10.5 \\
3.2-4.5 & 56.5 & 1.60 & 5.30 & 0.10 & 3.72 & 0.72 & 16.7 \\
4.0-5.5 & 59.3 & 0.60 & 6.40 & 0.06 & 3.16 & 0.72 & 21.4 \\\hline
WST\\\hline
0.1-0.7 & 9.67 & 96.9 & 1.60 & 1.27 & 4.79 & 0.83 & 8.95\\
0.9-1.4 & 31.2 & 41.8 & 2.03 & 0.52 & 3.89 & 0.78 & 11.5\\
2.2-3.5 & 91.4 & 7.00 & 4.50 & 0.25 & 5.28 & 0.72 & 10.5 \\
3.2-4.5 & 84.8 & 8.00 & 5.30 & 0.10 & 3.72 & 0.72 & 16.7 \\
4.0-5.5 & 89.0 & 3.90 & 6.40 & 0.06 & 3.16 & 0.72 & 21.4 \\\hline
\end{tabular}}
\end{center}
\caption{Details of the mock observations for Stage-V galaxy surveys such as MUST~\cite{ZhaoC2024} and WST~\cite{Mainieri2024}. The sky coverages are 12000 deg$^2$ (MUST-like) and 18000 deg$^2$ (WST-like). We assume an ideal CMB experimental setting, with $\theta_{\rm FWHM}=1$ arcmin and the residual map noise after foreground cleaning is $1\muKa$. }
\label{tab:mock_setup_stageV}
\end{table*}

\subsection{Power spectrum models}
\label{subsec:models}

The key part of the Fisher forecast is the modelling of the multi-tracer observations, which we select to be the galaxy-galaxy power spectrum $P^{\rm s}_{gg}$, the galaxy-kSZ cross power spectrum $P^{\rm s}_{gk}$, and the kSZ auto power spectrum $P^{\rm s}_{kk}$ in this work. All spectra are in redshift space by default, whose phenomenological non-linear models are presented as follows. 

\subsubsection{Modelling the RSD effect}
\label{subsubsec: RSD_model}

Galaxies are observed in redshift space. The RSD effect is the anisotropic properties of the galaxy clustering statistics induced by the galaxy peculiar velocities along the line-of-sight. We calculate the galaxy power spectrum in redshift space by the following formula:
\beq
\label{eq:P_g}
P_{gg}^{\rm s}(k,\mu) = (b+f\Tilde{W}\mu^2)^2P_{\delta\delta}(k)\frac{\exp(-k^2\mu^2\hat{\sigma}_z^2)}{1+k^2\mu^2\hat{\sigma}_v^2}\,,
\eeq
in which we define $\hat{\sigma}_z \equiv c\sigma_z/H$ and $\hat{\sigma}_v \equiv \sigma_v/aH$. This phenomenological model includes a Kaiser term $(b+f\Tilde{W}\mu^2)^2$, a Lorentzian FoG damping function $(1+k^2\mu^2\hat{\sigma}_v^2)^{-1}$, and a Gaussian damping term induced by the slitless spec-z error $\exp(-k^2\mu^2\hat{\sigma}_z^2)$.

In eq.~(\ref{eq:P_g}), $f\equiv d\ln D/d\ln a$ is the linear growth rate and $D$ is the linear growth factor. $\mu\equiv\hat{\bfk}\cdot\hat{r}\in[-1,1]$ denotes the cosine of the angle between $\bfk$ and the LOS unit vector $\hat{r}$. $P_{\delta\delta}$ is the non-linear dark matter density power spectrum, and  $\sigma_v^2=\int f^2a^2H^2P_{\delta\delta}(k)dk/6\pi^2$ is the LOS physical velocity dispersion~\footnote{For being consistent with the kSZ model where the kSZ effect is induced by the physical velocity, all velocities mentioned in this work refer to physical ones.}.
In order to deal with the redshift uncertainty induced by the limited spectral resolution of the slitless spectroscopy, we add an additional Gaussian smearing term in which $\sigma_z=(1+z)\sigma_z^0$.

In addition, we adopt a non-linear bias function $b(k) = b_1+b_2k^2$, and a window function $\Tilde{W}$ quantifying the non-linear density-velocity relation, such that 
\beq
\label{eq:W}
\Tilde{W}(k) \equiv \frac{P_{\delta\theta}}{fP_{\delta\delta}} = \frac{1}{1+\Delta\alpha(z)\Delta^2_{\delta\delta}(k,z)}\,.
\eeq
Here $\Delta^2_{\delta\delta}(k,z) = k^3P_{\delta\delta}/2\pi^2$ is the dimensionless density power spectrum, and $\Delta\alpha(z) =0.331+0.082z$~\cite{Zheng13}. The addition of $\tilde{W}(k)$ to the model was proven to improve cosmological parameter constraints in the analysis of real observational data~\cite{WangY2017}.

Finally, the observed galaxy power spectrum includes the shot-noise term, such as%
\beq
\label{eq:P_g_obs}
\widetilde{P_{gg}^{\rm s}} = P_{gg}^{\rm s} + \frac{1}{n_g}\,.
\eeq
This power spectrum is used to calculate the covariance matrix in eq.~(\ref{eq:covariance}). In the galaxy clustering data analysis, we usually subtract the shot-noise term from the observed power spectrum and fit for a residual shot-noise term to be fitted and marginalized over, such as
\beq
\label{eq:P_g_obs2}
\widehat{P_{gg}^{\rm s}} = P_{gg}^{\rm s} + P^{\rm rSN}_{gg}\,.
\eeq
This power spectrum will be used in calculating the Fisher matrix from eq.~(\ref{eq:fisher}).

\subsubsection{Modelling the kSZ effect}
\label{subsubsec:kSZ_model}

The kSZ effect is a secondary CMB anisotropy in which the temperature of CMB photons is slightly changed by their inverse Compton scattering off of free electrons with a bulk motion. It detects the momentum field of free electrons in our universe, as illustrated by 
\beq
\label{eq:DeltaT_kSZ}
\frac{\Delta T_{\rm kSZ}(\hat{\bfn})}{T_{\rm CMB}} = -\sigma_{\rm T}\int dl n_{\rm e} \left(\frac{{\bfv}_{\rm e}\cdot \hat{\bfn}}{c}\right)  \,.
\eeq
Here $T_{\rm CMB}\simeq 2.7255\rm K$ is the averaged CMB temperature, $\sigma_{\rm T}$ is the Thomson-scattering cross-section, $c$ is the speed of light, $\hat{n}$ is the unit vector along the line of sight (LOS), $n_{\rm e}$ is the physical free electron number density, $\bfv_{\rm e}$ is the proper peculiar velocity of free electrons, defined to be positive for those recessional objects, and the integration $\int dl$ is along the LOS given by $\hat{\bfn}$.

Under the condition that the CMB photons coming from the $\hat{\boldsymbol{n}}$ direction are only scattered once by the $i$th halo, and that all halos share approximately the same optical depth $\tau\equiv \int dl \sigma_{\rm T}n_{\rm e}$, the kSZ effect generated by the cloud of free electrons around this halo can be simplified to
\begin{equation}
\label{eq:Delta_T_i}
    \begin{split}
    \frac{\Delta T_{i,\rm kSZ}}{ T_{\rm CMB}}(\hat{\boldsymbol{n}}_i) =-\bar{\tau}\frac{\bfv_i\cdot\hat{\boldsymbol{n}}_i}{c}\,,
    \end{split}
\end{equation}
where $\bfv_i$ is the physical bulk motion of the $i$th halo, and $\bar{\tau}$ is the average optical depth.

The measurement described by equation~(\ref{eq:Delta_T_i}) is basically the optical-depth-weighted galaxy momentum. The clear optical depth degeneracy therein prevents us using the amplitude of the kSZ signal to study cosmology, but the anisotropic feature and the shape of the kSZ statistics still provide us  cosmological information~\cite{XiaoL2023}: (1) we measure the kSZ statistics in redshift space, therefore the anisotropic feature induced by the RSD effect contains the velocity information; (2) the kSZ statistics are measured in an isotropic universe that we assume, therefore we can make AP test to constrain cosmology; (3) nonlinear structure evolution makes the optical depth to be combined with different orders of linear growth rate in the kSZ power spectrum, therefore their degeneracy can be broken by data points at nonlinear scales.

In turn, the discrete kSZ fields can be constructed from equation~(\ref{eq:Delta_T_i}) via
\beq
\label{eq:deltaT_kSZ}
\delta T_{\rm kSZ}(\bfs) = \sum_i
\Delta T_{\rm kSZ}(\hat{\bfn}_i)
\delta_{\rm D}(\bfs-\bfs_i)
= -\frac{T_{\rm CMB}\bar{\tau}}{c}
\sum_i (\bfv_i\cdot\hat{\bfn}_i)
\delta_{\rm D}(\bfs-\bfs_i)\,.
\eeq
It captures the LOS galaxy momentum field. Denoting the
cross-power spectrum of the $n$th and $m$th density-weighted
LOS velocity moments in redshift space by
$P^{\rm s}_{(n)(m)}$, we have~\cite{Sugiyama2016}
\beq
\label{eq:P_nm}
P^{\rm s}_{(n)(m)}(\bfk)
= (-1)^m\left(i\frac{aH}{k\mu}\right)^{n+m}
\left.
\left[
\frac{\partial^n}{\partial\gamma_1^n}
\frac{\partial^m}{\partial\gamma_2^m}
P^{\rm s}_{(0)(0)}(\bfk;\gamma_1,\gamma_2)
\right]\right|_{\gamma_1=\gamma_2=1}\,,
\eeq
where $\gamma_1$ and $\gamma_2$ are auxiliary parameters
that independently rescale the LOS peculiar velocities
of the two galaxies in the redshift-space mapping.
For $\gamma_1=\gamma_2=1$, $P^{\rm s}_{(0)(0)}$ reduces
to $P^{\rm s}_{gg}$.

Inserting eq.~(\ref{eq:P_g}) into eq.~(\ref{eq:P_nm}), we have the cross power spectrum
\bea
\label{eq:P_gk}
P^{\rm s}_{gk}(k,\mu)&=& \frac{T_{\rm CMB}\bar{\tau}}{c}P^{\rm s}_{(0)(1)}\\\no
&=&\frac{T_{\rm CMB}\bar{\tau}}{c}iaHf\mu(b+f\Tilde{W}\mu^2)\frac{P_{\delta\delta}(k)}{k}S_{(0)(1)} \frac{\exp(-k^2\mu^2\hat{\sigma}_z^2)}{1+k^2\mu^2\hat{\sigma}_v^2}\,, \\
S_{(0)(1)}&=&\Tilde{W}-(b/f+\Tilde{W}\mu^2)\frac{k^2\hat{\sigma}_v^2}{1+k^2\mu^2\hat{\sigma}_v^2}\,.\no
\eea
This non-linear model well describes the dipole and octopole of measured $P^{\rm s}_{gk}$~\cite{XiaoL2023} in simulations. As the shot-noise term vanishes in a cross-correlation statistic, the observed $\widetilde{P^{\rm s}_{gk}}=\widehat{P^{\rm s}_{gk}}=P^{\rm s}_{gk}$.

As for the auto kSZ power spectrum, the non-linear $P^{\rm s}_{kk}$ model following the same derivation suffers from ill-behaved negative values at large $k$ modes. This pathology comes from both the simplicity of the RSD model in eq.~(\ref{eq:P_g}), and the assumption that $\bfv\propto f$ which only works perfectly at linear scales in eq.~(\ref{eq:P_nm}). In order to avoid this model pathology and guarantee the invertibility of the Fisher matrix, we model $\pkk$ by the linear theory of $P^{\rm s}_{(1)(1)}$, namely
\bea
\label{eq:P_kk_lin}
P^{\rm s}_{kk}(k,\mu)
&=& \left(\frac{T_{\rm CMB}\bar{\tau}}{c}\right)^2
P^{\rm s,lin}_{(1)(1)}\\\no
&=& \left(\frac{T_{\rm CMB}\bar{\tau}}{c}\right)^2
(aHf\mu)^2\frac{P_{\delta\delta}(k)}{k^2}
\frac{\exp(-k^2\mu^2\hat{\sigma}_z^2)}
{1+k^2\mu^2\hat{\sigma}_v^2}\,.
\eea
As indicated by figure~\ref{fig:StoN}, given that the S/Ns of $\pkk$ measurements are 1-2 orders of magnitude lower than those of $\mpgg$ and half of those of $\mpgk$, and since $\pkk$ at nonlinear scales are overwhelmed by the shot-noise term, we do not expect that this ignorance of higher-order non-linear corrections in modelling $\mpkk$ will bias main conclusions of this paper.

Finally, the observed kSZ auto power spectrum  also includes the shot-noise term, such as
\beq
\label{eq:P_kSZ_obs}
\widetilde{P^{\rm s}_{kk}} = P^{\rm s}_{kk} + (1+R_N^2)\left(\frac{T_{\rm CMB}\bar{\tau}}{c}\right)^2\frac{\sigma^2_v}{n_g},
\eeq
where 
\beq
\label{eq:R_N}
R_N\equiv \frac{\sigma_{\rm N}}{\sigma_{\rm kSZ}}\,,\,\,\,\,\,\,\,\,\sigma_{\rm kSZ}\equiv \left(\frac{T_{\rm CMB}\bar{\tau}}{c}\right)\sigma_v\,
\eeq
and
\beq
\sigma_{\rm N}^2(\theta_{\rm c}) = \sum^{\ell_{\rm max}}_\ell\frac{2\ell+1}{4\pi}\langle C^{\rm obs}_\ell\rangle U(\ell\theta_{\rm c}) U(\ell\theta_{\rm c}) \,.
\eeq
Here $U(\ell\theta_{\rm c})$ is the Fourier transform of the AP filter~\citep{David2016}, and $\langle C^{\rm obs}_\ell\rangle$ is the ensemble average of the observed CMB angular power spectrum. $\langle C^{\rm obs}_\ell\rangle = B^2_\ell C^{\rm the}_\ell + N_\ell$, with a Gaussian beam function $B_\ell$,  the theoretical prediction of the CMB power spectrum $C^{\rm the}_\ell$ including the CMB lensing and the detector noise term $N_\ell$. The $\theta_{\rm c}$ that minimizes $R_N$ is chosen in the calculation. We show $R_N$'s and the corresponding $\theta_{\rm c}$'s in table~\ref{tab:mock_setup}.

As shown in Eq.~(\ref{eq:P_kSZ_obs}), the parameter $R_N$ quantifies the shot-noise level in the observed kSZ power spectrum. In Table~\ref{tab:mock_setup}, the $R_N$ values for PFS and Euclid are substantially larger than those for DESI and CSST, suggesting that the kSZ detection S/N for the former will be significantly lower--a point we will verify later. The power spectrum in eq.~(\ref{eq:P_kSZ_obs}) will be used in calculating the covariance matrix in eq.~(\ref{eq:covariance}). Again, in calculating the Fisher matrix, we will utilize a power spectrum with a residual shot-noise term, which has a fiducial value of 0, to be fitted and marginalized over:
\beq
\label{eq:P_kk_obs2}
\widehat{P^{\rm s}_{kk}} = P^{\rm s}_{kk} + P^{\rm rSN}_{kk}\,.
\eeq

\subsubsection{Modelling the AP effect}
\label{subsubsec:AP_effect}

We rely on a fiducial cosmology to convert the galaxy redshift to the distance and measure various clustering statistics. A wrongly assumed cosmology will bring additional anisotropies to the measured galaxy power spectrum, which is known as the Alcock-Paczynski (AP) effect~\cite{APtest}. Denoting $\bfk$ as the Fourier mode under the fiducial cosmology, and $\bfk'$ as that of the real cosmology, the AP effect can be parameterized by
\beq
k'_{||}(k_{||})= k_{||}\frac{H(z)}{H^{\rm fid}(z)}~,~~~~~~~~k'_{\perp}(k_{\perp}) = k_{\perp}\frac{D_A^{\rm fid}(z)}{D_A(z)}\,,
\eeq
and the observed power spectrum can be expressed as
\beq
\widehat{P^{\rm s,ap}_a}\left(k_{||},k_{\perp}\right) = \frac{H(z)D_A^{\rm fid}(z)^2}{H^{\rm fid}(z)D_A(z)^2}\widehat{P^{\rm s}_a}\left(k'_{||}(k_{||}),k'_{\perp}(k_{\perp})\right)\,,
\eeq
where $a=gg;gk;kk$.

In terms of the $(k,\mu)$ coordinate,
\beq
\widehat{P^{\rm s,ap}_a}\left(k,\mu\right) = \frac{H(z)D_A^{\rm fid}(z)^2}{H^{\rm fid}(z)D_A(z)^2}\widehat{P^{\rm s}_a}\left(k'(k,\mu),\mu'(\mu)\right)\,,
\eeq
and
\bea
k'(k,\mu)&=&k\left[\left(\frac{H}{H^{\rm fid}}\right)^2\mu^2+\left(\frac{D_A^{\rm fid}}{D_A}\right)^2\left(1-\mu^2\right)\right]^{1/2}\,,\\
\mu'(\mu)&=&\frac{H}{H^{\rm fid}}\mu\left[\left(\frac{H}{H^{\rm fid}}\right)^{2}\mu^2+\left(\frac{D_A^{\rm fid}}{D_A}\right)^2\left(1-\mu^2\right)\right]^{-1/2}\,.
\eea

\subsection{Classic GC vs. Full-shape}
\label{subsec:3 ways}
Two approaches are usually taken when analyzing the  galaxy power spectrum in redshift space. They are well summarized and compared in~\cite{Brieden2021}. In short, the classic GC approach compresses the power spectrum into several intermediate results, such as the RSD ($f\sigma_8$) and BAO parameters ($H(z)$,$D_A(z)$), which in turn can be compared with various cosmological models. In this way, we only need to evaluate several numbers from each cosmological model, making model fitting and comparison quick and efficient. However, the shape of the linear matter power spectrum from the fiducial cosmology is kept fixed when observationally deriving the intermediate results, and in this sense the cosmological information contained in the power spectrum shape is excluded in the classic GC analysis. On the contrary, the full-shape approach analyzes the galaxy power spectrum in a similar way by which we analyze the CMB data, and constrains the cosmological parameters by directly fitting the power spectrum measurements. It naturally incorporates information of the power spectrum shape, such as the power spectrum turnover at the epoch of matter-radiation equality. As such it is not surprising to find that the full-shape approach gives tighter constraints on the cosmological parameters than the classic one.%

Furthermore, the full-shape analysis can be implemented in two ways. The first is the `ShapeFit'~\cite{Brieden2021} which summarizes the shape information into one or two additional parameters and constrains cosmological models from these early and late time intermediate cosmological observables. The other is the full-modelling approach that robust models, such as the effective field theory of large scale structure (EFTofLSS)~\cite[e.g.,][]{ChenSF2021,Noriega2025,LaiY2025,ChenSF2025}, directly map the cosmological parameters to the observed galaxy power spectrum, and constrain cosmological parameters in a straightforward CMB-like way. In this work, we will implement and compare both approaches with the Classic GC one using the nonlinear galaxy power spectrum models described in the previous sections.

\subsection{The Fisher matrix analysis}
\label{subsec:Fisher}

\begin{table*}[t!]
\centering
\begin{tabular}{ccc}
\hline\hline
& Parameter & Prior \\
\hline
Nuisance
& $b_1$ & $N(b_{1,\rm fid},10)$ \\
& $b_2$ & $N(b_{2,\rm fid},10)$ \\
& $\sigma_v$ & $N(\sigma_{v,\rm fid},1000\,\mathrm{km\,s^{-1}})$ \\
& $P^{\rm rSN}_{gg}$ & $N(0,\infty)$ \\
& $P^{\rm rSN}_{kk}$ & $N(0,\infty)$ \\
& $\bar{\tau}$ & $N(\bar{\tau}_{\rm fid},10^{-3})$ \\
\hline
Classic GC and ShapeFit
& $f\sigma_{s8}(z)$ & - \\
& $\alpha_\parallel(z)$ & - \\
& $\alpha_\perp(z)$ & - \\
ShapeFit only
& $m(z)$ & - \\
\hline
Cosmological parameters
& $w_0$ & $N(-1,5)$ \\
& $w_a$ & $N(0,10)$ \\
& $\Omega_m$ & $N(0.315,1)$ \\
& $H_0$ & $N(67.4,100)\,\mathrm{km\,s^{-1}\,Mpc^{-1}}$ \\
& $\sigma_{8,0}$ & $N(0.811,0.5)$ \\
& $\mu_0$ & $N(0,10)$ \\
\hline\hline
\end{tabular}
\caption{Fisher matrix parameters and their Gaussian priors
$N(\theta_{\rm fid},\sigma_\theta)$. A dash indicates that
no prior is imposed. The nuisance parameter priors are applied
independently in each redshift bin, while the cosmological
parameter priors are applied once after combining all redshift
bins for each of the three analysis methods. The parameters
$P^{\rm rSN}_{kk}$ and $\bar{\tau}$ are included only in
the joint GC+kSZ analysis, and $\mu_0$ is varied only in
the modified gravity model.}
\label{tab:paras}
\end{table*}
We evaluate the Fisher matrix based on three power spectra: namely $\widehat{P^{\rm s,ap}_a}$ where $a=gg;gk;kk$. Given a set of free parameters $\{\phi_\alpha\}$ where $\alpha = 1...N_\theta$, the Fisher matrix is calculated by (e.g.,~\cite{Okumura22})
\beq
\label{eq:fisher}
F_{\alpha\beta}=\frac{1}{4\pi^2}\sum_{a,b}\int^{k_{\rm max}}_{k_{\rm min}}dk k^2\int^1_{-1}d\mu \frac{{\partial \widehat{P^{\rm s,ap}_a}}(k',\mu')}{\partial \phi_\alpha}[{\rm Cov}^{-1}]_{ab}\frac{\partial \widehat{P^{\rm s,ap}_b}(k',\mu')}{\partial \phi_\beta} + (prior)\,.
\eeq
Here, $k_{\rm min}=2\pi/V_s^{1/3}$, and $k_{\rm max}=0.2\hmpc$~\footnote{Given that our model becomes too simplistic at $k_{\rm max}>0.2\hmpc$---the scale sometimes considered for Stage-V analyses~\cite{Mainieri2024,ZhaoC2024}---we therefore adopt a more conservative cutoff of $k_{\rm max}=0.2\hmpc$ for both Stage-IV and Stage-V galaxy survey analyses.}. $V_s$ is the survey volume, which is chosen to be $V_{\rm GC}$ in table~\ref{tab:mock_setup} when $a=b=gg$ or $V_{\rm kSZ}$ for other cases. The covariance matrix is evaluated by 
\begin{align}
{\rm Cov}_{ab}(k,\mu;z) =
\left[
\begin{array}{ccc}
2 \{\widetilde{P^{\rm s}_{gg}}\}^2/V_{\rm GC} & 2 \widetilde{P^{\rm s}_{gg}} \widetilde{P^{\rm s}_{gk}} /V_{\rm GC}  & 2\{\widetilde{P^{\rm s}_{gk}}\}^2 /V_{\rm GC} \\ 
2 \widetilde{P^{\rm s}_{gg}} \widetilde{P^{\rm s}_{gk}} /V_{\rm GC}  & \left(\widetilde{P^{\rm s}_{gg}}\widetilde{P^{\rm s}_{kk}}+\{\widetilde{P^{\rm s}_{gk}}\}^2\right) /V_{\rm kSZ} & 2 \widetilde{P^{\rm s}_{kk}} \widetilde{P^{\rm s}_{gk}}/V_{\rm kSZ}\\ 
2\{\widetilde{P^{\rm s}_{gk}}\}^2  /V_{\rm GC}  &2 \widetilde{P^{\rm s}_{kk}}\widetilde{P^{\rm s}_{gk}}/V_{\rm kSZ}     &2 \{\widetilde{P^{\rm s}_{kk}}\}^2/V_{\rm kSZ}\\ 
\end{array}
\right] ~.
\label{eq:covariance}
\end{align}
The $(prior)$ term is a diagonal matrix with its diagonal element being $1/\sigma^2_\alpha$, in which $\sigma_\alpha^2$ is the variance of the Gaussian prior of the $\alpha$th parameter.

The corresponding cross-correlation coefficients between $\pgg$ and $\pgk$ and between $\pgg$ and $\pkk$ are given by:
\begin{eqnarray}
    r_{gg,gk} &=&
    \frac{2\pgk}{\sqrt{2\left\{\left(\pgg+\frac{1}{n_g}\right)\left[P^{\rm s}_{kk} + (1+R_N^2)\left(\frac{T_{\rm CMB}\bar{\tau}}{c}\right)^2\frac{\sigma^2_v}{n_g}\right]+(\pgk)^2\right\}/\frac{V_{\rm kSZ}}{V_{\rm GC}}}}\,,
    \label{eq:cross_coeff1}\\
    r_{gg,kk} &=& \frac{(\pgk)^2}{\sqrt{\left(\pgg+\frac{1}{n_g}\right)^2\left[P^{\rm s}_{kk} + (1+R_N^2)\left(\frac{T_{\rm CMB}\bar{\tau}}{c}\right)^2\frac{\sigma^2_v}{n_g}\right]^2/\frac{V_{\rm kSZ}}{V_{\rm GC}}}}\,.
    \label{eq:cross_coeff2}
\end{eqnarray}
These coefficients quantify the degree to which cosmic variance is canceled in a multi-tracer analysis. The expressions above show that larger coefficients---and thus greater cancellation of cosmic variance---are achieved by survey combinations with a high galaxy number density, low CMB instrument noise, and a large overlapping sky area between the galaxy and CMB surveys. Optimizing these parameters is key to realizing the full potential of the multi-tracer approach~\cite{Bernstein2011,CaiYC2012}.

Hereafter, we will make Fisher matrix forecasts for both classic GC and full-shape  strategies. {In the full-modelling (FM) analysis, we directly calculate the partial derivatives of the power spectrum with respect to the cosmological parameters $\{q\}$ numerically, such as
\begin{equation}
    \label{eq:dpdq}
    \frac{\partial \hat{P}}{\partial q_i}
    \simeq
    \frac{
    \hat{P}(\mathbf{q}^{\rm fid}+\Delta q_i\,\hat{\mathbf{e}}_i)-
    \hat{P}(\mathbf{q}^{\rm fid}-\Delta q_i\,\hat{\mathbf{e}}_i)
    }{2\Delta q_i}\,,
\end{equation}
where $\hat{\mathbf{e}}_i$ is the unit vector in the $i$-th parameter direction and all remaining parameters are fixed at their fiducial values. The relative steps  of parameter values are the same as those explained later after equation~(\ref{eq:dthetadq}).

}

For the classic GC and ShapeFit approaches, we will first make predictions for the constraints on cosmological observables $\{\theta_\alpha\}$, and then translate them into specific cosmological model constraints by projecting the Fisher matrix into the cosmological parameter space $\{q_n\}$, such that
\beq
F'_{nm} = \sum_{i=1}^{N_z}\sum_{\alpha,\beta=1}^{N_\theta}\frac{\partial \theta_{\alpha,i}}{\partial q_{n,i}}F_{\alpha\beta,i}\frac{\partial \theta_{\beta,i}}{\partial q_{m,i}}\,,
\label{eq:fisher_proj}
\eeq
where we sum over Fisher matrices at all $N_z$ redshift bins to get $F'_{nm}$. To explore cosmological constraining ability of late time large scale structure alone, no CMB priors are applied in this work.

\subsection{From cosmological observables to parameters}
\label{subsec:obs-to-par}

{We now describe the relationships between the cosmological parameters
and the observables in classic GC and the ShapeFit approaches.

In this work, the cosmological parameters of interest include the physical density parameter of cold dark matter and baryons $\omega_{cb}$ and the dimensionless Hubble parameter $h$. We are also interested in dynamical dark energy (DE) and modified gravity (MG). For DE, we adopt the CPL parameterization, $w(a)=w_0+w_a(1-a)$~\cite{Chevallier2001,Linder2003}, where $w_0$ is the present-day dark energy equation-of-state parameter and $w_a$ describes its evolution with the scale factor $a$. For MG, we adopt the $\mu$--$\eta$ parameterization~\cite{Zhao2009}, as implemented in \texttt{MGCLASS II}~\cite{Sakr2022}. We introduce $\mu_0$ to describe the effective Newtonian constant, $G_{\rm eff}=\mu(a)G$, with $\mu(a)=1+\mu_0\Omega_{\rm DE}(a)/\Omega_{\rm DE,0}$. Therefore, the cosmological parameter set becomes
\begin{equation}
    \mathbf{q}_{\rm MG}
    =
    \{\omega_{cb},h,w_0,w_a,\sigma_{8,0},\mu_0\}\,.
\end{equation}
In addition to the cosmological parameters, the joint GC+kSZ analysis includes the nuisance parameters $\{b_1,b_2,\sigma_v,P^{\rm rSN}_{gg},P^{\rm rSN}_{kk}, \bar{\tau}(z)\}$, where $b_1$ and $b_2$ describe the galaxy bias, $\sigma_v$ is the line-of-sight velocity dispersion, $P^{\rm rSN}_{gg}$ and $P^{\rm rSN}_{kk}$ are the residual shot-noise terms in the corresponding power spectra, and $\bar{\tau}(z)$ is the mean optical depth. For the GC-only analysis, $P^{\rm rSN}_{kk}$ and $\bar{\tau}(z)$ are absent.

In Classic GC, we fit the power-spectrum template to the data by varying two BAO dilation parameters and an RSD amplitude. We therefore first obtain joint constraints on these three cosmological observables, $\boldsymbol{\theta}_{\mathrm{Classic}}(z) = \bigl(\alpha_\parallel(z),\,\alpha_\perp(z),\,f\sigma_{s8}(z)\bigr)$. Here $\sigma_{s8}$ is evaluated at the smoothing radius $8s\,h_{\rm fid}^{-1}\,\mathrm{Mpc}$, where $s\equiv r_d/r_d^{\rm fid}$, so that it remains fixed in units of the BAO ruler across cosmologies~\cite{Brieden2021}. In the fiducial cosmology, $s=1$ and $f\sigma_{s8}(z)$ reduces to the standard RSD growth observable $f\sigma_8(z)$.

In the ShapeFit analysis, the power-spectrum template is allowed to vary in shape by introducing an additional parameter $m$. This parameter describes a change in the broadband slope of the power spectrum around a pivot scale $k_p$~\cite{Brieden2021}. Specifically, we tilt the fiducial matter power-spectrum template as
\begin{equation}
    P_{\rm SF}(k,z)
    =
    P_{\rm fid}(k,z)
    \exp\left[
        \frac{m}{a_m}
        \tanh\left(a_m\ln\frac{k}{k_p}\right)
    \right]\,,
    \label{eq:shapefit_template}
\end{equation}
where $a_m=0.6$ and $k_p=\pi/r_d^{\rm fid}$. The ShapeFit intermediate parameter set is therefore $\boldsymbol{\theta}_{\rm ShapeFit}(z) = \bigl(\alpha_\parallel(z),\,\alpha_\perp(z),\, f\sigma_{s8}(z),\,m(z)\bigr)$.

In both approaches, {we first take analytical derivatives of the power spectrum with respect to the cosmological observables using the power spectrum models described above, and then
calculate the derivatives $\partial\theta/\partial q$ using the following relations}. 

For the growth observable, the prediction at a cosmological parameter set $\mathbf q$ is
\begin{equation}
    f\sigma_{s8}(\mathbf q,z)
    \simeq
    \left[f\sigma_{s8}(z)\right]_{\rm fid}
    \frac{f(\mathbf q,z)}{f_{\rm fid}(z)}
    \left[
        \frac{A_{\rm sp}(\mathbf q,z)}
             {A_{\rm sp}^{\rm fid}(z)}
    \right]^{1/2}\,,
    \label{eq:fsGR}
\end{equation}
We use $\mathbf q=\{\omega_{cb},h,w_0,w_a,\sigma_{8,0},\mu_0\}$ as inputs to \texttt{MGCLASS II}, which predicts $\sigma_8(z)$, the linear matter power spectrum $P_{\rm lin}(k,z)$, and the sound horizon $r_d$, from which we obtain $s=r_d/r_d^{\rm fid}$. The growth rate is then calculated from $f(z)=\frac{d\ln\sigma_8(z)}{d\ln a}$, and the amplitude $A_{\rm sp}$ is defined as~\cite{Brieden2021}
\begin{equation}
    A_{\rm sp}(\mathbf q,z)
    =
    \frac{1}{s^3}
    P_{\rm lin,nw}
    \left(\frac{k_p}{s},z;\mathbf q\right)\,,
    \label{eq:Asp}
\end{equation}
where $P_{\rm lin,nw}$ is the no-wiggle linear matter power spectrum.

For the shape parameter $m$, we estimate the logarithmic
slope of the linear power spectrum ratio around the pivot
scale $k_p$~\cite{Brieden2021,Ghaemi2025} using a linear fit of the form
\begin{equation}
    \ln\left[
    \frac{P_{\rm lin}(k/s,z;\mathbf q)}
         {P_{\rm lin}^{\rm fid}(k,z)}
    \right]
    \simeq
    c_0 + m\ln\frac{k}{k_p}\,,
    \label{eq:shapefit_m}
\end{equation}
where $c_0$ is a free constant and the fitting range is
$-0.9\leq\ln(k/k_p)\leq0.9$.

The BAO dilation parameters are related to the expansion rate and
angular-diameter distance by
\begin{equation}
    \alpha_\parallel(z)
    =
    \frac{[H(z)r_d]_{\rm fid}}{H(z)r_d}\,,
    \qquad
    \alpha_\perp(z)
    =
    \frac{D_A(z)/r_d}{[D_A(z)/r_d]_{\rm fid}}\,.
\end{equation}
For the flat CPL background, the expansion rate is $H(z)=H_0E(z)$, with
\begin{equation}
    E(z)
    =
    \left[
        \Omega_{\rm m}(1+z)^3
        + \Omega_{\rm DE,0}
        (1+z)^{3(1+w_0+w_a)}
        \exp\left(-\frac{3w_a z}{1+z}\right)
    \right]^{1/2}\,.
\end{equation}
The corresponding angular-diameter distance is
\begin{equation}
    D_A(z)
    =
    \frac{c}{1+z}
    \int_0^z \frac{dz'}{H(z')}\,.
\end{equation}

Finally, to compute the Jacobian matrix in eq.~(\ref{eq:fisher_proj}), we evaluate the observables with \texttt{MGCLASS II} using central finite differences around the fiducial cosmology, such that
\begin{equation}
    \label{eq:dthetadq}
    \frac{\partial \theta_\alpha}{\partial q_i}
    \simeq
    \frac{
    \theta_\alpha(\mathbf{q}_{\rm MG}^{\rm fid}+\Delta q_i\,\hat{\mathbf{e}}_i)
    -
    \theta_\alpha(\mathbf{q}_{\rm MG}^{\rm fid}-\Delta q_i\,\hat{\mathbf{e}}_i)
    }{2\Delta q_i}\,,
\end{equation}
where $\hat{\mathbf{e}}_i$ is the unit vector in the $i$-th parameter direction and all remaining parameters are fixed at their fiducial values. Specifically, we use a $1\%$ relative step ($\Delta q_i = 0.01\,q_i^{\rm fid}$) for $\{\omega_{cb}, h, w_0, \sigma_{8,0}\}$, and additive steps of $\Delta w_a = 0.01$ and $\Delta \mu_0 = 0.05$.
}

\section{Forecasts on Stage-IV surveys}
\label{sec:result_stageIV}
In this section, we will first show the expected detection S/N ratios of the three power spectra. Then we present their constraints on the cosmological parameters. Results of Stage-IV surveys are presented.

\subsection{Measurement S/N ratios}
\label{subsec:SN_stageIV}
\begin{figure}[t!]
\centering
\includegraphics[width=1.\textwidth]{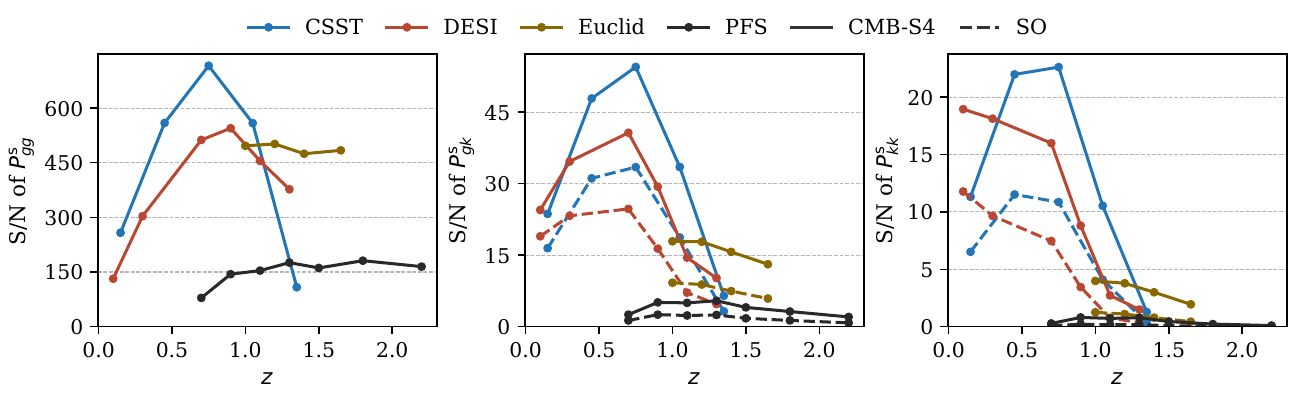}
\caption{Measurement S/N ratios of three power spectra. $k_{\rm max}=0.2\,\hmpc$ is adopted. We caution that S/Ns here cannot be directly compared to each other as $\Delta z$ is different.}
\label{fig:StoN}
\end{figure}

We define the S/N of the measured power spectrum in terms of
the S/N of its amplitude parameter $A$, such that
$P^{\mathrm{s}}_a = A P^{\mathrm{s}}_{a,\mathrm{fid}}$
with a fiducial value of $A = 1$. This corresponds to a one-parameter Fisher forecast, yielding $\mathrm{S/N} \equiv \sqrt{F_{AA}}$. Additionally, when computing the S/N, the shot-noise contribution is excluded from the power spectrum but retained in the covariance matrix, thereby ensuring that the S/N reflects the useful cosmological information.

In figure~\ref{fig:StoN}, we show the detection S/Ns of $\pgg$, $\pgk$, and $\pkk$ from left to right, in the case of $k_{\rm max} = 0.2\hmpc$. In the left panel, the S/N of $\pgg$ reaches $\mathcal{O}(100)$ all the way up to $z=2$. These high S/Ns reflect larger survey volumes and higher galaxy number densities of the newest galaxy redshift surveys. On the contrary, two disadvantages reduce those of kSZ related power spectra in the middle panel. One is the smaller overlapped volumes between galaxy and CMB surveys, and the other is the additional noises from the CMB observation, such as the primordial CMB fluctuation, the detector noise, and other foreground contamination. As a result, the S/N of $\pgk$ is typically a few tens for
CSST and DESI at $z<1$, but much lower for PFS.
At $z>1.5$, it drops to $\mathcal{O}(1)$ for PFS but still
reaches $\sim13$ for Euclid+CMB-S4 at $z=1.65$.

These predicted S/Ns of $\pgk$ at $z<1.5$ are several times higher than those of current kSZ measurements, and are similar to those of~\cite{Schiappucci2025}, where realistic mock catalogs from simulations are used for predictions. This consistency gives us confidence that our Fisher analysis has correctly taken into account major noise terms in a realistic kSZ data analysis of the future.

We note that our predicted kSZ S/Ns at $z>1$ are considerably lower than those forecast by~\cite{Chenzy2024}. The latter study, which considered a combination of CMB-S4 and galaxy groups with $M>10^{13} M_\odot/h$ from the PFS survey, projected detection significances in the range of $50$---$300$ (see their figures 4 and 5). This discrepancy stems from two primary factors. First,~\cite{Chenzy2024} adopted an idealized CMB instrument model with a noise level of $\Delta_T=1 \mu K$-arcmin and a beam resolution of $\theta_{\mathrm{FWHM}}=1$ arcmin, likely representative of a single frequency channel. In contrast, our forecast assumes a CMB map constructed via a constrained Internal Linear Combination (ILC) method to mitigate foreground contamination (e.g., from CIB and tSZ). This process necessarily results in higher effective noise and a degraded resolution. Second, the halo samples used for cross-correlation differ significantly. Our joint analysis of GC and kSZ effects utilizes the same galaxy sample for both the galaxy clustering measurement and the kSZ detection. As detailed in table~\ref{tab:mock_setup}, this sample is primarily composed of Emission Line Galaxies (ELGs) at high redshifts, which reside in lower-mass halos ($M<10^{13} M_\odot/h$). The corresponding optical depth for such halos is of the order of $\mathcal{O}(10^{-5})$, implying a kSZ signal one to two orders of magnitude weaker than that from the high-mass halos ($M>10^{13} M_\odot/h$) considered in~\cite{Chenzy2024}.

{Furthermore, the right panel of figure~\ref{fig:StoN} shows that the S/N of $P^{\mathrm{s}}_{kk}$ is approximately half of that of the corresponding $P^{\mathrm{s}}_{gk}$ at $z<0.5$, with this ratio generally decreasing with increasing redshift and reaching $\sim10\%$ at $z\geq1$.}
{This can be attributed to the stronger impact of kSZ shot noise (eq.~(\ref{eq:P_kSZ_obs})) compared to galaxy shot noise (eq.~(\ref{eq:P_g_obs})), with the S/N of $\pkk$ being  more sensitive to kSZ shot noise.}
This same effect is responsible for the order-of-magnitude decrement in S/N from $P^{\mathrm{s}}_{gg}$ to $P^{\mathrm{s}}_{gk}$~\footnote{The $1/k$ and $1/k^2$ scalings in eqs.~(\ref{eq:P_gk}) and~(\ref{eq:P_kk_lin}) make $P^{\mathrm{s}}_{gk}$ and $P^{\mathrm{s}}_{kk}$ being dominated by information at large scales, where cosmic variance is the primary limitation. Consequently, the S/N decrement from $P^{\mathrm{s}}_{gk}$ to $P^{\mathrm{s}}_{kk}$ is less severe than that from $P^{\mathrm{s}}_{gg}$ to $P^{\mathrm{s}}_{gk}$.}.
Despite this reduction, the achieved S/N provides a promising opportunity for the first detection of the density-weighted kSZ auto-power spectrum in future observations. A successful detection would yield valuable information on the galaxy momentum field, which is currently only accessible at very low redshifts through peculiar velocity surveys~\cite{QinF2019,ShiY2024,QinF2025a,QinF2025b}.

\subsection{Cross-correlation coefficients}
\label{subsec:cross-coeff_stageIV}
\begin{figure}[t!]
    \centering
    \includegraphics[width=\linewidth]{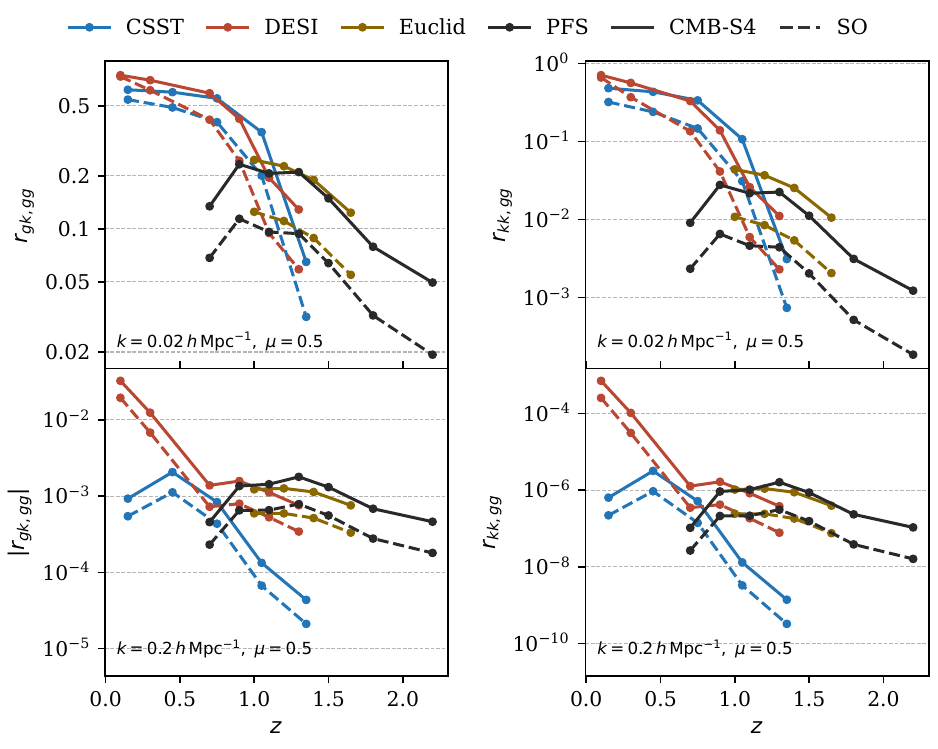}
\caption{Representative cross-correlation coefficients between
$\pgg$ and $\pgk$ (or $\pkk$) of Stage-IV surveys.
In the lower-left panel, we show $|r_{gk,gg}|$,
as $r_{gk,gg}$ is negative in the three lowest redshift
bins of CSST and DESI and positive elsewhere.}
    \label{fig:cross_coeff}
\end{figure}

Figure~\ref{fig:cross_coeff} shows the representative cross-correlation coefficients between $\pgg$ and $\pgk$ (or $\pkk$). At lower redshifts and on larger scales, the shot noise contributions in eqs.~(\ref{eq:cross_coeff1}) and~(\ref{eq:cross_coeff2}) become subdominant relative to the signal terms $\pgg$ and $\pkk$. Consequently, the coefficients {generally} increase toward lower redshifts and smaller $k$ modes. This implies that the multi-tracer improvement in constraining cosmological observables and parameters is more pronounced at lower redshifts, as will be shown in the following section.

\subsection{Constraints on cosmological observables}
\label{subsec:cons_inter_paras_stageIV}

\begin{figure}[t!]
    \centering
    \includegraphics[width=\linewidth]{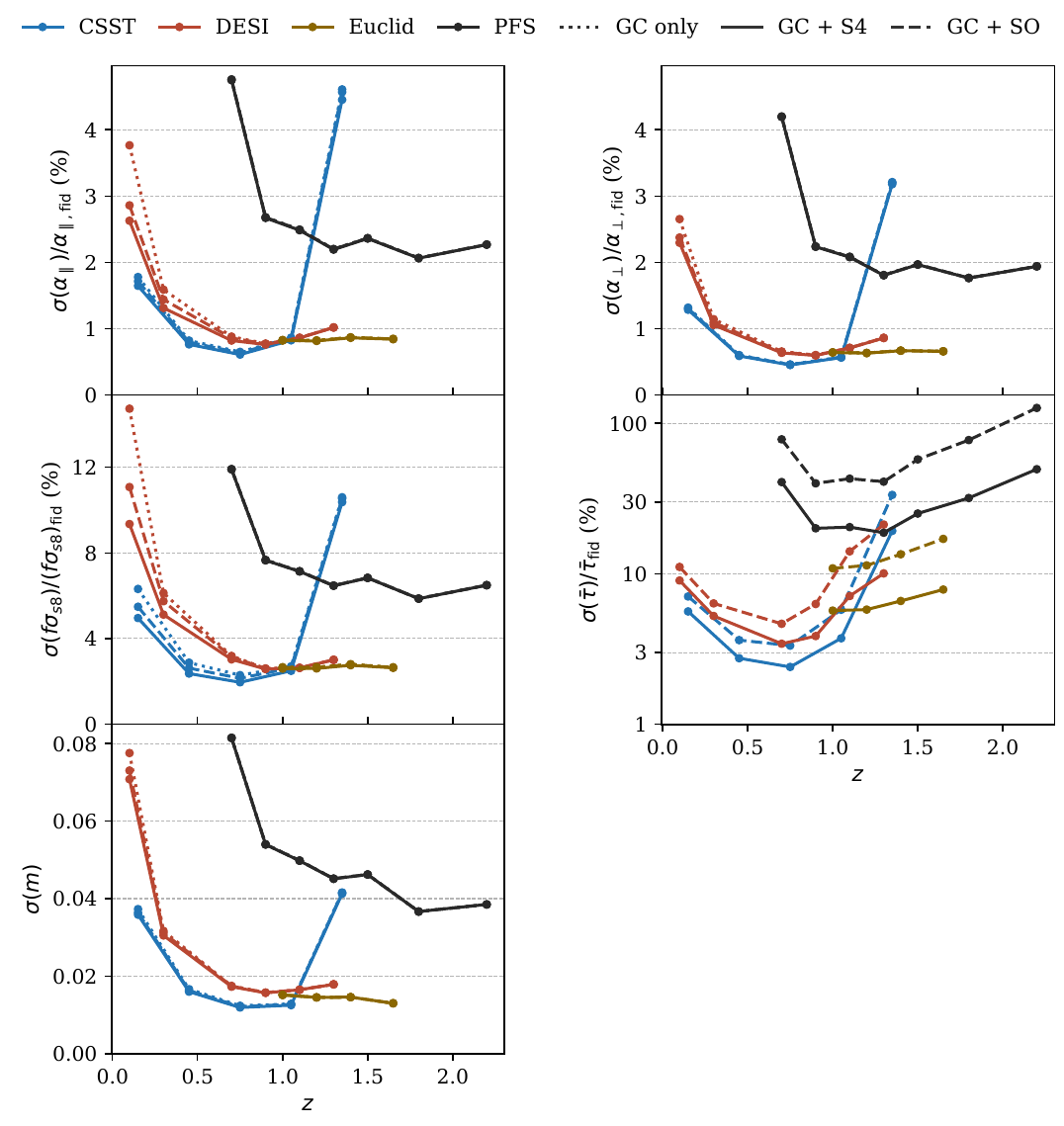}
\caption{Constraints on $\{\alpha_\parallel(z),\alpha_\perp(z),
f\sigma_{s8}(z),\bar{\tau}(z),m\}$ from Stage-IV surveys
using ShapeFit. Classic GC yields similar constraints on
$\{\alpha_\parallel(z),\alpha_\perp(z),f\sigma_{s8}(z),
\bar{\tau}(z)\}$. Constraints on $m$ are obtained only
with ShapeFit.}
    \label{fig:fHDT_stageIV}
\end{figure}

\begin{figure}[t!]
    \centering
    \includegraphics[width=0.8\linewidth]{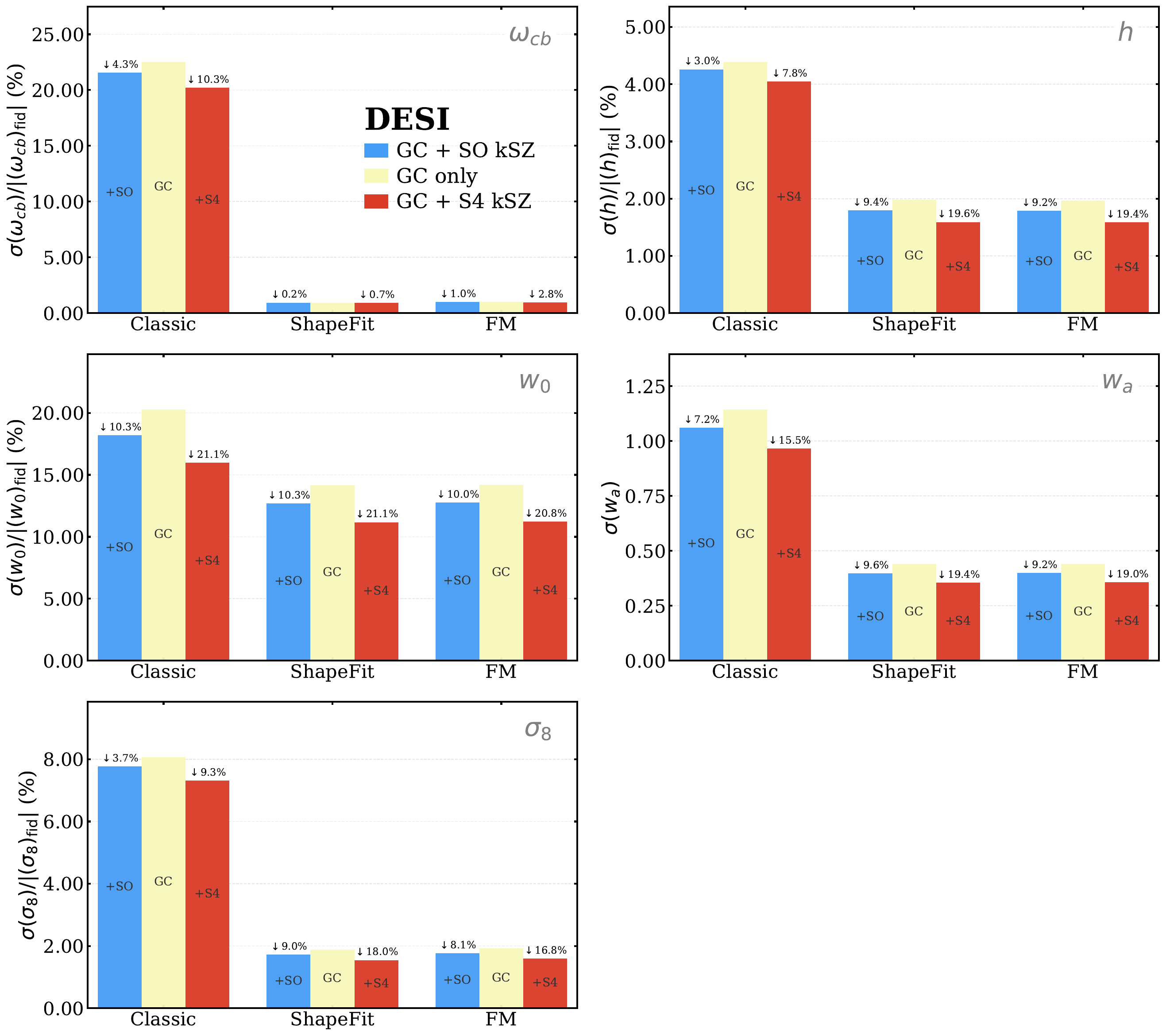}
    \caption{Forecast constraints on cosmological parameters (dynamical dark energy) for DESI. {In each panel, the three bars correspond to Classic, ShapeFit and FM analyses, from left to right. We show the relative uncertainties for all parameters except $w_a$, for which the absolute uncertainty is shown.} Each group shows GC-only (yellow) and joint GC+kSZ constraints with CMB-SO (blue) and CMB-S4 (red). Downward arrows indicate the fractional gain of joint over GC-only analyses.}
    \label{fig:cosmo_para_DE_DESI}
\end{figure}

\begin{figure}[t!]
    \centering
    \includegraphics[width=0.49\linewidth]{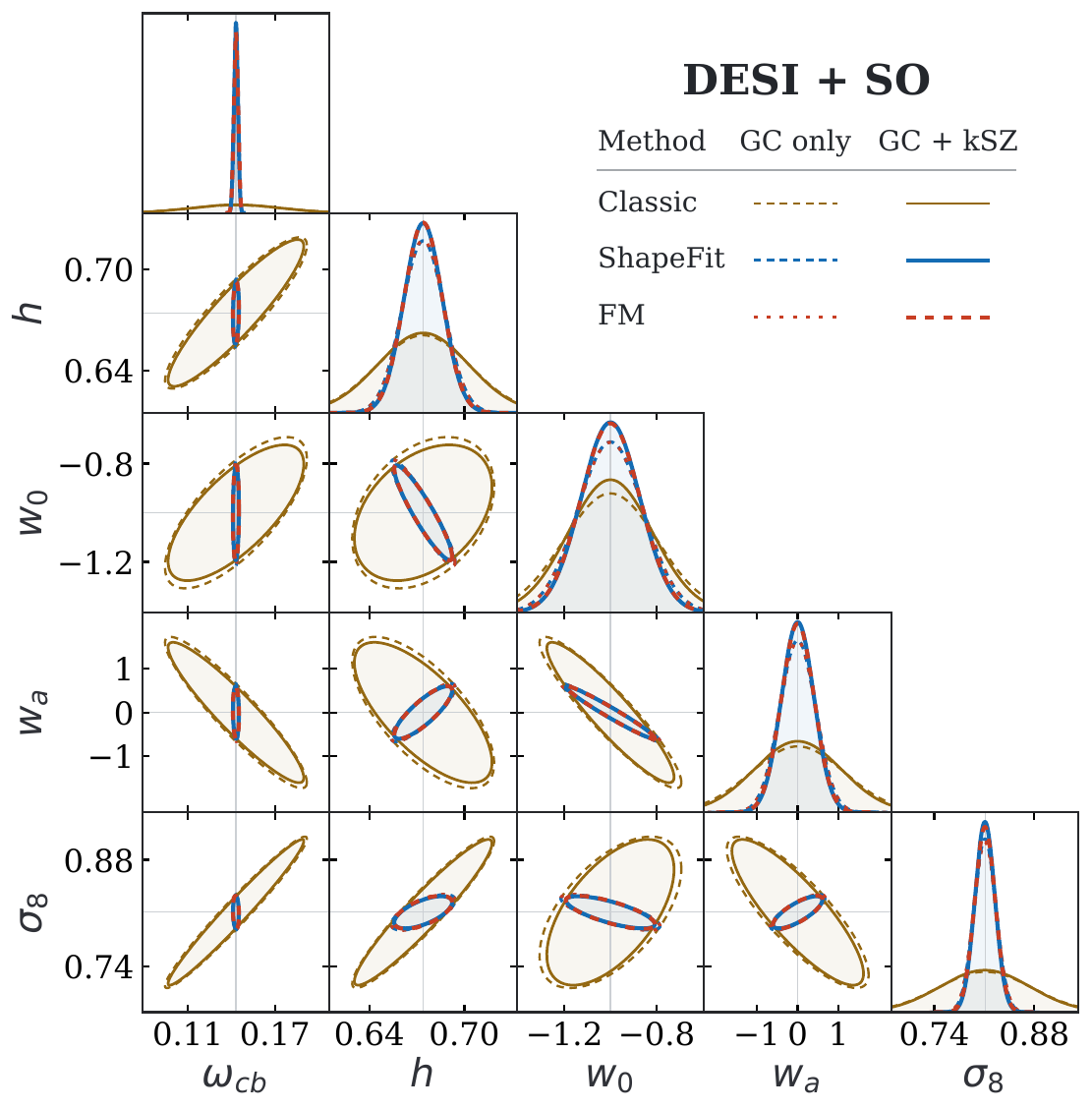}
    \includegraphics[width=0.49\linewidth]{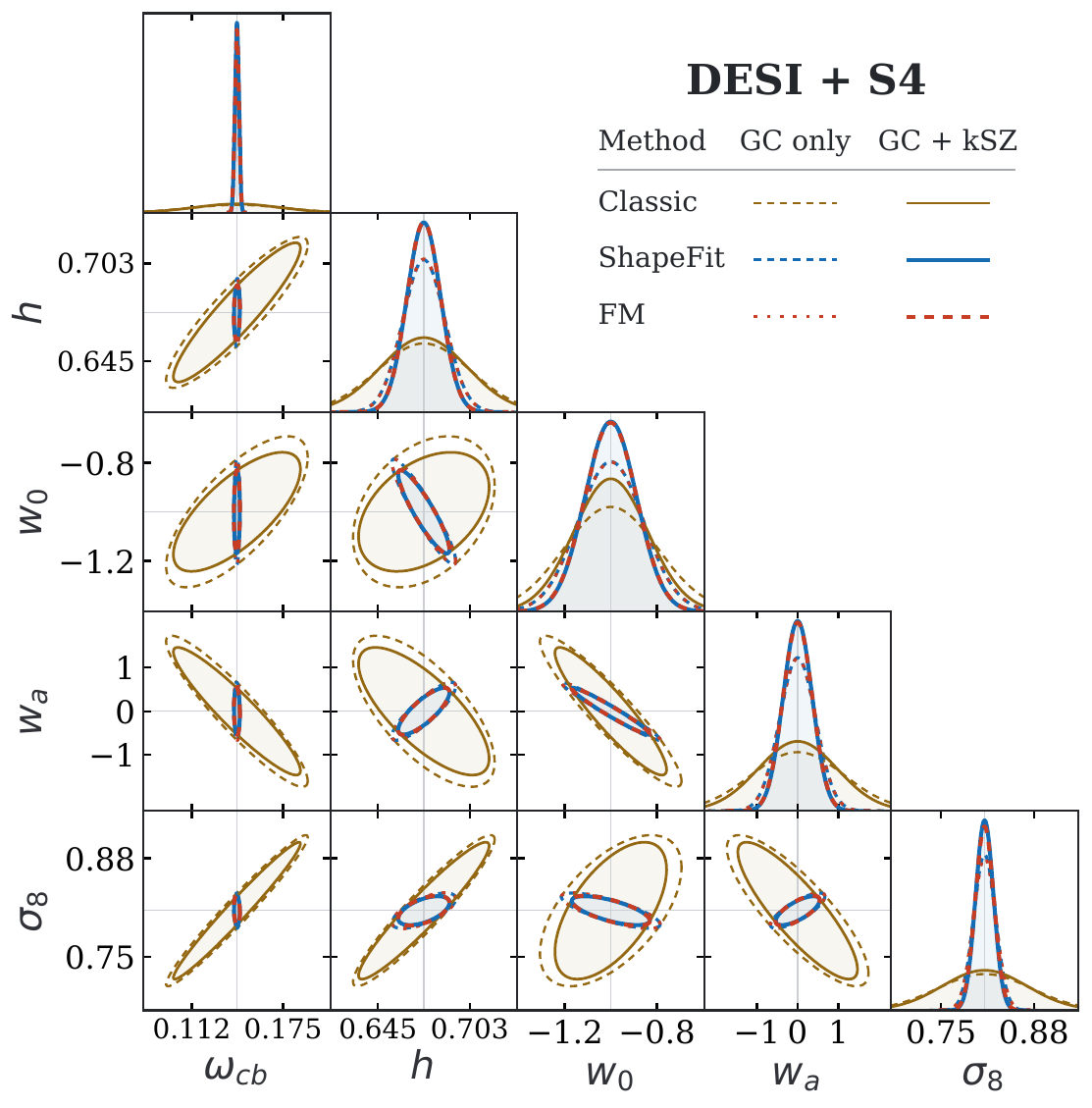}
    \caption{Forecast 2-D confidence contours and 1-D PDFs for cosmological parameters (including dynamical dark energy parameters) from DESI combined with CMB experiments. {The left and right panels correspond to DESI combined with CMB-SO and CMB-S4, respectively.} }
    \label{fig:contours_DE_DESI}
\end{figure}

\begin{figure}[t!]
    \centering
    \includegraphics[width=0.8\linewidth]{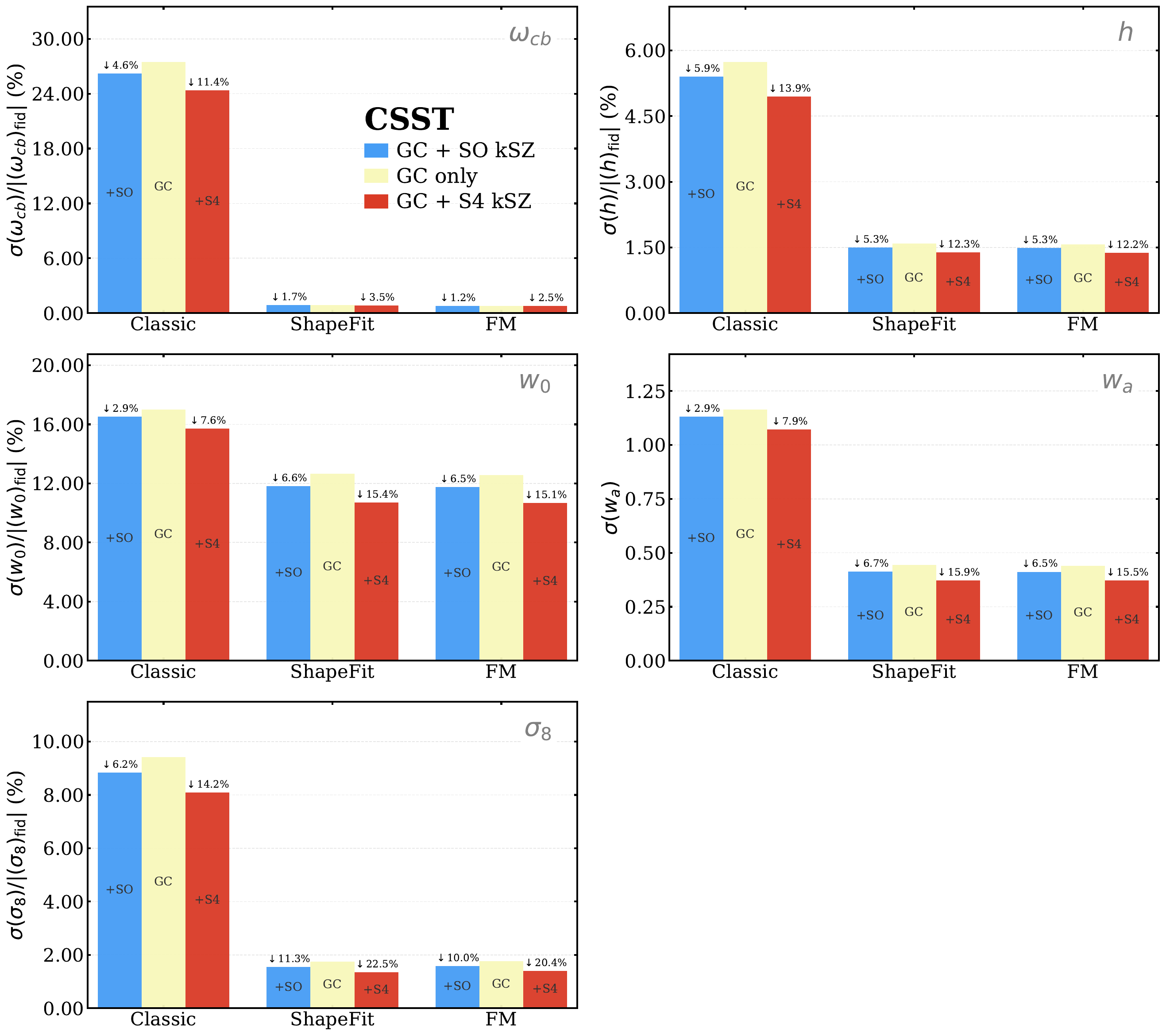}
    \caption{The same as figure~\ref{fig:cosmo_para_DE_DESI}, but for CSST.}
    \label{fig:cosmo_para_DE_CSST}
\end{figure}

\begin{figure}[t!]
    \centering
    \includegraphics[width=0.8\linewidth]{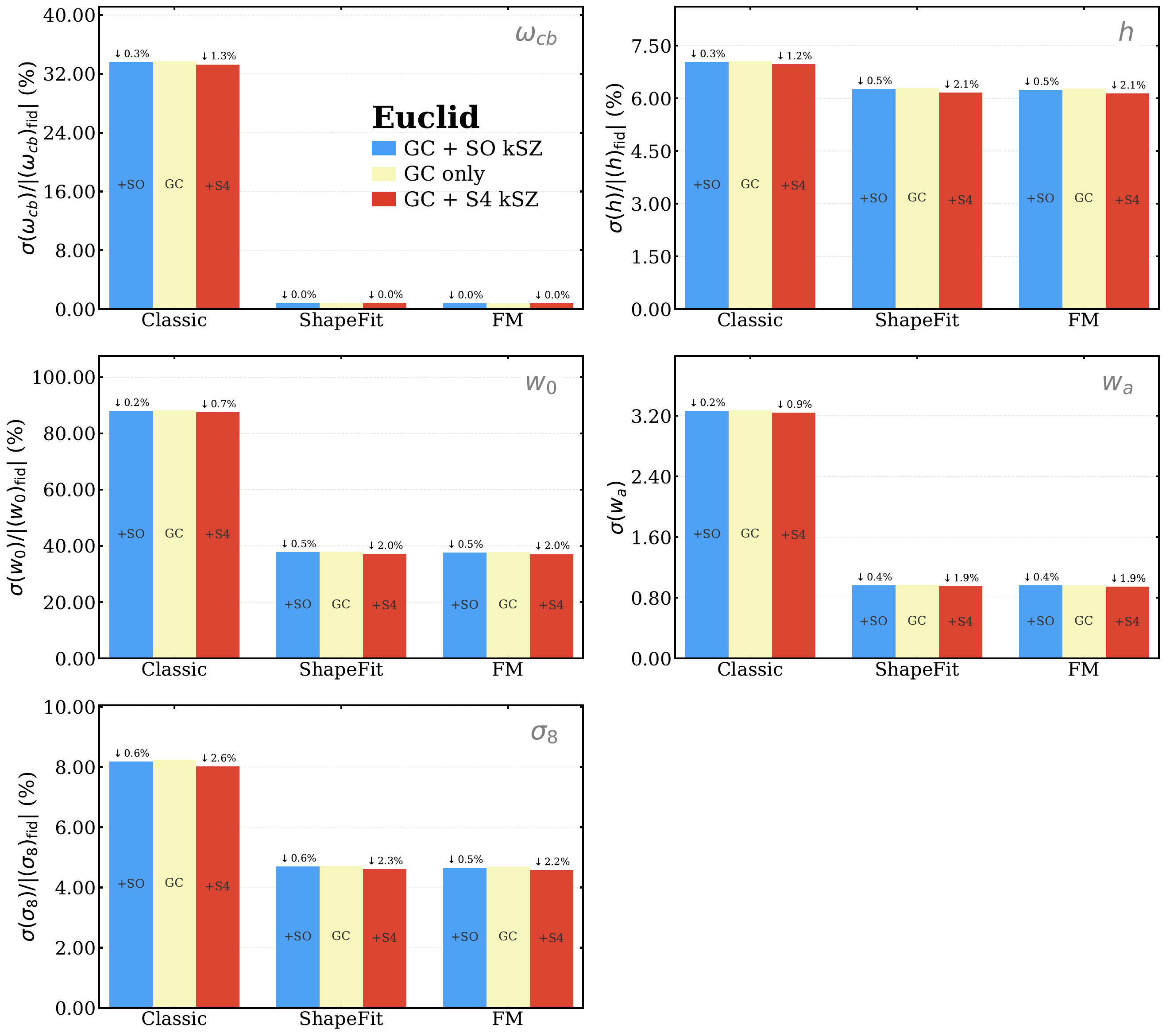}
    \caption{The same as figure~\ref{fig:cosmo_para_DE_DESI}, but for Euclid.}
    \label{fig:cosmo_para_DE_Euclid}
\end{figure}

\begin{figure}[t!]
    \centering
    \includegraphics[width=0.8\linewidth]{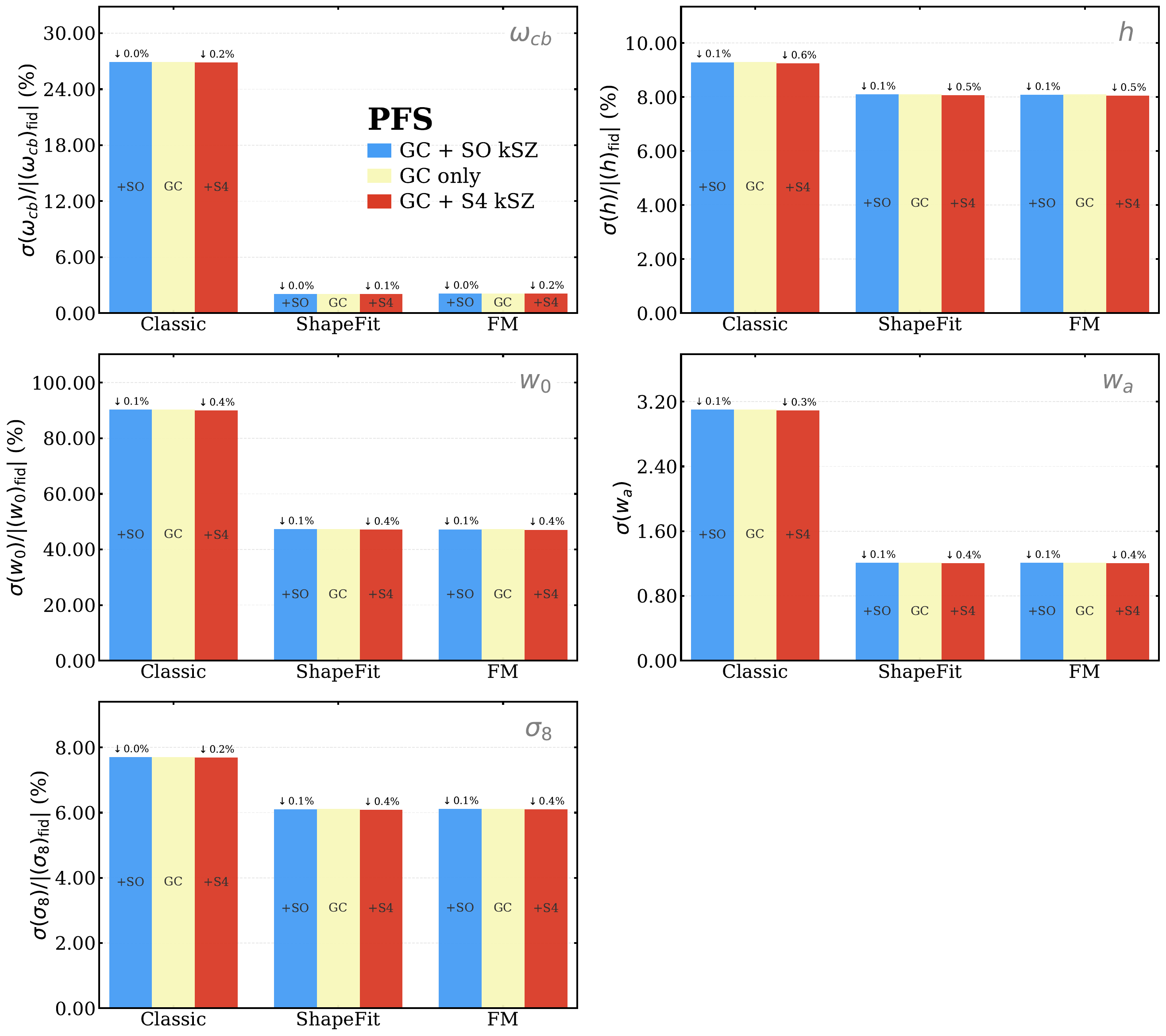}
    \caption{The same as figure~\ref{fig:cosmo_para_DE_DESI}, but for PFS.}
    \label{fig:cosmo_para_DE_PFS}
\end{figure}

In figure~\ref{fig:fHDT_stageIV}, we show the predicted constraints on {$\{\alpha_\parallel(z),\alpha_\perp(z),f\sigma_{s8}(z),\bar{\tau}(z),m\}$} from different Stage-IV galaxy surveys combined with SO and CMB-S4, where cases with the GC-only analysis are compared with the synergy of GC and kSZ effects.

In general, the {dotted lines} indicate that the GC-only analysis can measure the BAO parameters {$\{\alpha_\parallel(z),\alpha_\perp(z)\}$} with percent-level precision, and the {RSD amplitude $f\sigma_{s8}(z)$} with a precision of several percent. The absolute uncertainty on $m$ is $\mathcal{O}(10^{-2})$. The redshift evolution of these constraints varies among the different surveys, which results from the competing effects of survey volume and galaxy number density.

The corresponding constraints with the inclusion of the kSZ signal are shown by the {solid and dashed lines for CMB-S4 and SO, respectively}. The improvement is most pronounced at lower redshifts. {For example, in the lowest DESI redshift bin ($z=0.1$),
incorporating the kSZ signal from CMB-S4 reduces the
uncertainties on $\alpha_\parallel$, $\alpha_\perp$ and
$f\sigma_{s8}$ by $30\%$, $13\%$ and $37\%$, respectively,
compared to the GC-only case.}
This enhancement diminishes at higher redshifts, becoming only marginal for surveys like PFS.

This redshift dependence is attributable to three factors. First, the S/N ratios of $\pgk$ and $\pkk$ to that of $\pgg$ {generally decrease } with redshift (figure~\ref{fig:StoN}). Second, at higher redshifts, the large-scale structure is more linear, which actually weakens the role of non-linear evolution in breaking the $f$–$\tau$ degeneracy~\cite{XiaoL2023}. Third, the cross-correlation coefficients between the power spectra are significant only at low redshift (figure~\ref{fig:cross_coeff}), thereby limiting the multi-tracer advantage at higher redshifts.

The GC+kSZ analysis also measures the optical depth $\bar{\tau}$ of the galaxy sample, which encodes information about the free electron column density around galaxies. By varying the aperture of the AP filter, the resulting optical depth profile can be used to infer the gas density profile of the host halo and to study baryonic feedback processes (e.g.,~\cite{Amodeo2021,ZhengY2024,Hadzhiyska2024,RiedGuachalla2025}). As shown in the middle-right panel of figure~\ref{fig:fHDT_stageIV}, a classic GC or the ShapeFit analysis can measure $\bar{\tau}$ with a S/N of up to 30 for CSST+SO and up to 42 for CSST+CMB-S4, improving upon current $\bar{\tau}$ measurements by a factor of several~\cite[e.g.,][]{LiSH2026b,QuF2026,Hadzhiyska2026}. More importantly, these $\bar{\tau}$ constraints can be further tightened by jointly analyzing multiple redshift bins, as we explore in section~\ref{subsec:tau_stageIV}.

\subsection{Constraints on dynamical dark energy}
\label{subsubsec:cons_DE_stageIV}

We present forecast $1\sigma$ uncertainty constraints on dynamical dark energy extension upon standard $\Lambda$CDM parameters for Stage-IV surveys in figures~\ref{fig:cosmo_para_DE_DESI},~\ref{fig:cosmo_para_DE_CSST}--\ref{fig:cosmo_para_DE_PFS}. %
2-D confidence contours and the corresponding one-dimensional probability distribution functions (1-D PDFs) for DESI+CMB are shown in figure~\ref{fig:contours_DE_DESI} and those of other Stage-IV survey combinations are shown in appendix~\ref{app:cosmo_stageIV}. 

We first examine the results from the GC-only analysis. As shown, the full-shape methodology significantly enhances the precision of parameter constraints, and aligns with expectations from earlier studies (e.g., \cite{Brieden2021}), confirming that the inclusion of the full power spectrum shape extracts substantially more cosmological information beyond the standard RSD and BAO signatures. The ShapeFit and full-modelling approaches have very similar constraining power, as also expected~\cite{Brieden2021}, since they both account for the broadband shape of the galaxy power spectrum. This similarity also encourages the use of both methods in future galaxy clustering analyses to cross-check each other's results.

The improvement is most pronounced for $\omega_{cb} \equiv \Omega_{cb} h^2$ (which we specifically show in our results, rather than $\Omega_{cb}$), as this parameter is tightly linked to the matter--radiation equality epoch. In the full-shape analysis, this information is extracted from the broadband shape of the power spectrum---particularly the turnover scale around $k \sim 0.02 \, h/\mathrm{Mpc}$---which serves as a direct probe of the equality scale. The additional constraining power on $\omega_{cb}$ in turn helps break parameter degeneracies, leading to substantial improvements in other cosmological parameters as well. For example, the constraint on $w_a$ improves by more than $50\%$ in the cases of all four Stage-IV galaxy surveys. Detecting the turnover scale requires a large survey volume; it is therefore not surprising that PFS, despite its high redshift reach, has relatively limited constraining power on $\omega_{cb}$ due to its smaller effective volume. This behavior further corroborates that the turnover signature from the matter--radiation equality epoch is indeed one of the primary information sources driving the gains of the full-shape analysis.

We next quantify the improvements from incorporating kSZ observations. As established earlier, the kSZ signal provides stronger gains for lower-redshift surveys (DESI, CSST) than for their higher-redshift counterparts. For the classical GC approach, adding SO kSZ data improves parameter constraints by $3\%$--$10.3\%$ for DESI and $2.9\%$--$6.2\%$ for CSST; with the more sensitive CMB-S4, the improvements increase to $7.8\%$--$21.1\%$ (DESI) and $7.6\%$--$14.2\%$ (CSST). The full-shape analysis exhibits a similar trend across all parameters. Notably, in both approaches, the largest improvements are seen for the dynamical dark energy parameters ($w_0$ and $w_a$) in DESI and $\sigma_8$ in CSST,  highlighting the complementarity of the kSZ effect in constraining dark energy models and the power spectrum amplitude with future surveys.

The classical GC+kSZ combination was also studied for Euclid and PFS in~\cite{Okumura22}, where the reported improvements on cosmological parameter constraints are larger than those found in our analysis. We attribute this difference primarily to their adoption of a relatively low and constant kSZ noise level of $R_N = 10$ across all redshifts. In our analysis, by contrast, we adopt redshift-dependent $R_N$ values estimated from more realistic survey specifications (see Table~\ref{tab:mock_setup}), which are consistently higher than $R_N = 10$. As we will show in section~\ref{sec:result_stageV}, adopting Stage-V survey configurations with a more ideal CMB experiment leads to substantially larger improvements from including kSZ data.

\subsection{Constraints on dynamical dark energy + modified gravity}
\label{subsubsec:cons_DE_MG_stageIV}

\begin{figure}[t!]
    \centering
    \includegraphics[width=0.8\linewidth]{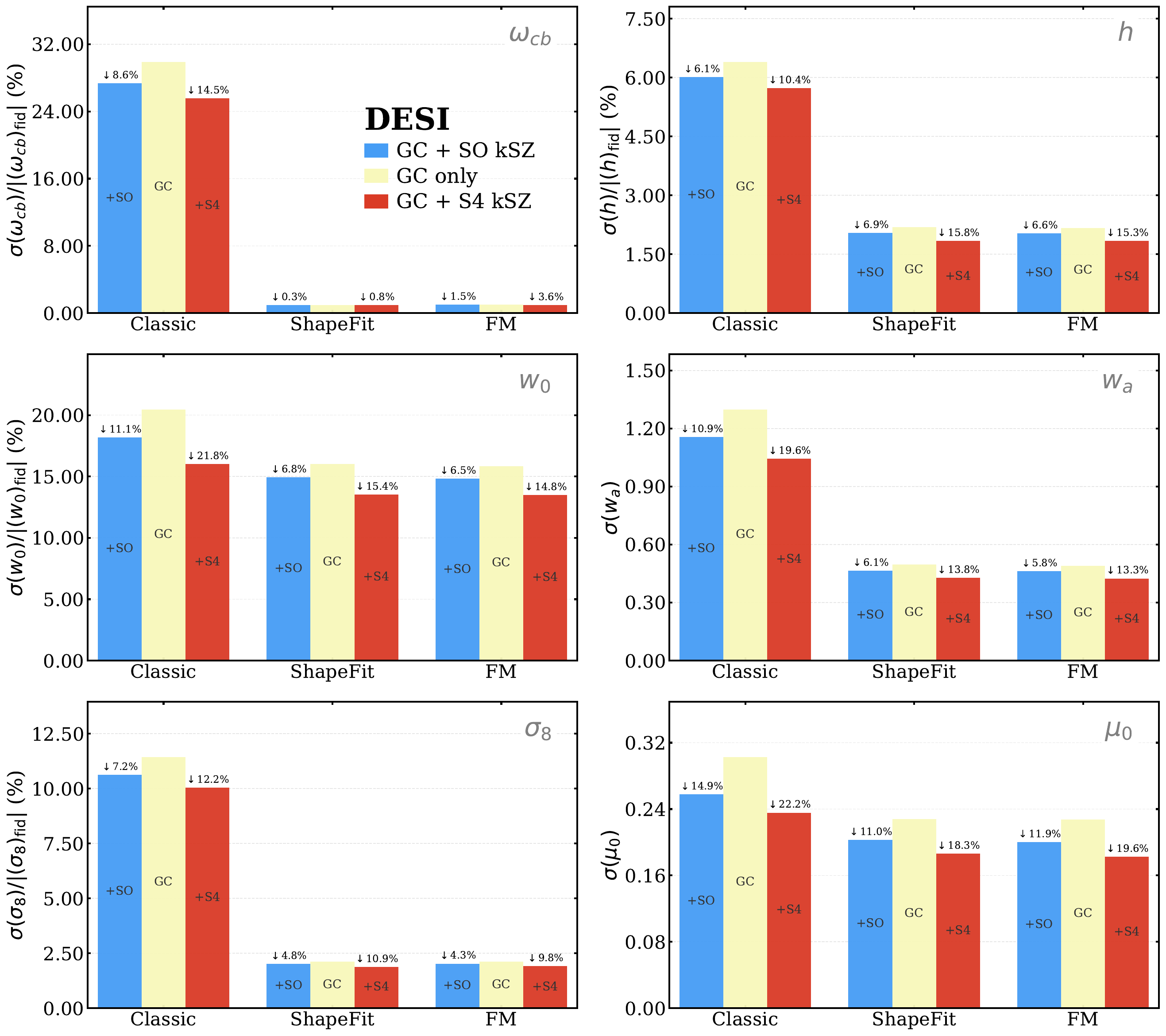}
    \caption{Forecast constraints on cosmological parameters (dynamical dark energy + modified gravity) for DESI. {In each panel, the three bars correspond to Classic, ShapeFit and FM analyses, from left to right. We show the relative uncertainties for all parameters except $w_a$ and $\mu_0$, for which the absolute uncertainties are shown.} Each group shows GC-only (yellow) and joint GC+kSZ constraints with CMB-SO (blue) and CMB-S4 (red). Downward arrows indicate the fractional gain of joint over GC-only analyses. }
    \label{fig:cosmo_para_DE_MG_DESI}
\end{figure}
\begin{figure}[t!]
    \centering    \includegraphics[width=0.49\linewidth]{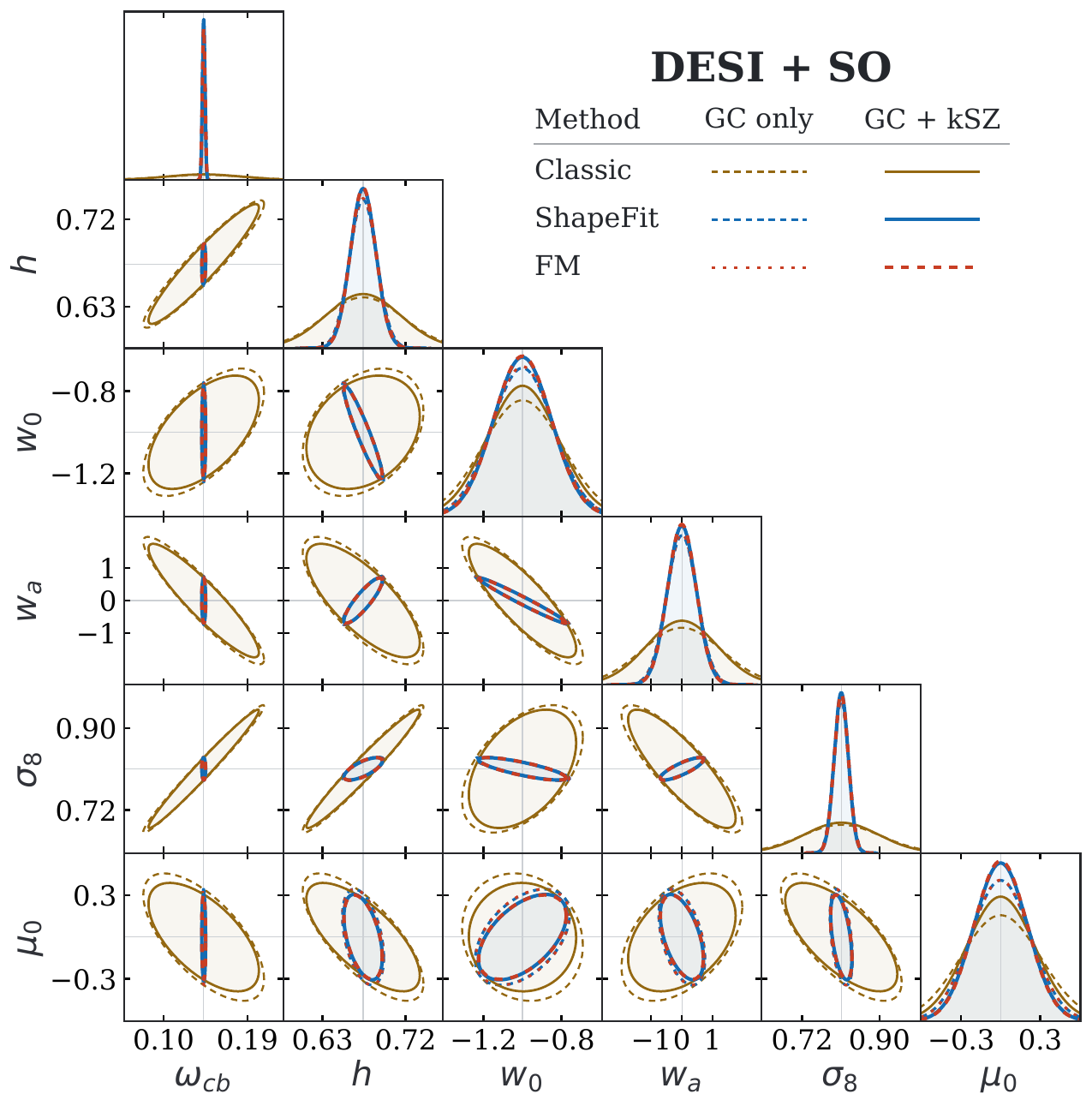} \includegraphics[width=0.49\linewidth]{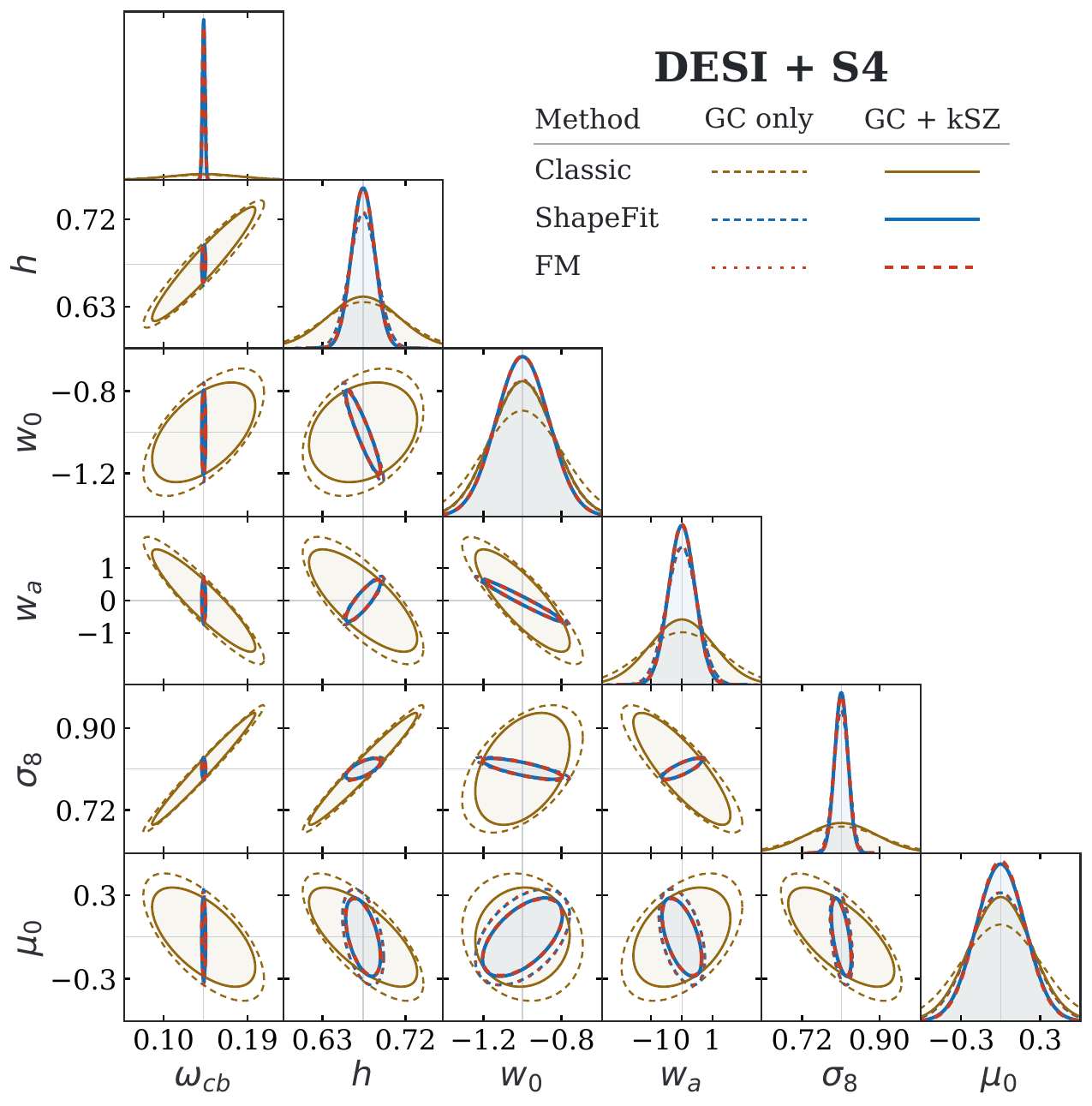}
    \caption{Forecast 2-D confidence contours and 1-D PDFs for cosmological parameters (including dynamical dark energy + modified gravity parameters) from DESI combined with CMB experiments.} 
    \label{fig:contours_DE_MG_DESI}
\end{figure}

We now turn to forecasts that simultaneously constrain dynamical dark energy and modified gravity. To this end, we introduce one additional free parameter $\mu_0$, which parameterizes deviations from the Newton gravitational constant. Forecast 1-D marginalized uncertainties are presented in figures~\ref{fig:cosmo_para_DE_MG_DESI},~\ref{fig:cosmo_para_DE_MG_CSST}--\ref{fig:cosmo_para_DE_MG_PFS}. The full 2-D  contours and the corresponding 1-D PDFs are shown in figures~\ref{fig:contours_DE_MG_DESI},~\ref{fig:contours_DE_MG_CSST}--\ref{fig:contours_DE_MG_PFS}.

In general, allowing the gravity model to vary is expected
to weaken the constraints on dark energy. This is because,
within GR, the growth rate $f(z)\approx\Omega_{\rm m}(z)^{0.55}$
serves as a probe of the cosmic expansion history and hence
of dark energy. When we introduce $\mu_0$, which modifies
the effective gravitational strength and hence the growth
rate $f(z)$, additional parameter degeneracies are introduced.
However, as shown in figures~\ref{fig:cosmo_para_DE_DESI}
and~\ref{fig:cosmo_para_DE_MG_DESI}, the resulting degradation
of the constraints on $w_0$ and $w_a$ is
relatively modest for DESI. This can be because the GR
relation $f(z)\approx\Omega_{\rm m}(z)^{0.55}$ provides
less additional constraining power on dark energy than
one might expect. Moreover, including kSZ data continues
to improve the dark energy constraints. For example, for
DESI in the full-modelling case, the improvements on $w_0$
($w_a$) are $6.5\%$ ($5.8\%$) with SO and $14.8\%$
($13.3\%$) with CMB-S4.

{Next we examine the forecast constraints on the modified gravity parameter $\mu_0$. Among the four Stage-IV galaxy surveys, DESI and CSST yield the tightest constraints, with marginalized uncertainties of $\sigma(\mu_0)\sim0.2$ in the full-shape analysis. The inclusion of kSZ observations further improves the constraints on $\mu_0$. In the full-modelling analysis, combining DESI and CSST with CMB-S4 reduces the uncertainties on $\mu_0$ by $19.6\%$ and $17.6\%$, respectively, yielding $\sigma(\mu_0)=0.183$ and $0.165$. In contrast, the corresponding improvements for Euclid and PFS are below $2\%$.} 
{We also find that ShapeFit and full-modelling yield consistent constraints on $\mu_0$, with differences in the marginalized uncertainties of less than $5\%$ for all four Stage-IV surveys in the GC-only case.}

\subsection{Improved optical depth constraints from multiple redshift bins}
\label{subsec:tau_stageIV}

\begin{figure}[t!]
    \centering
    \includegraphics[width=\linewidth]{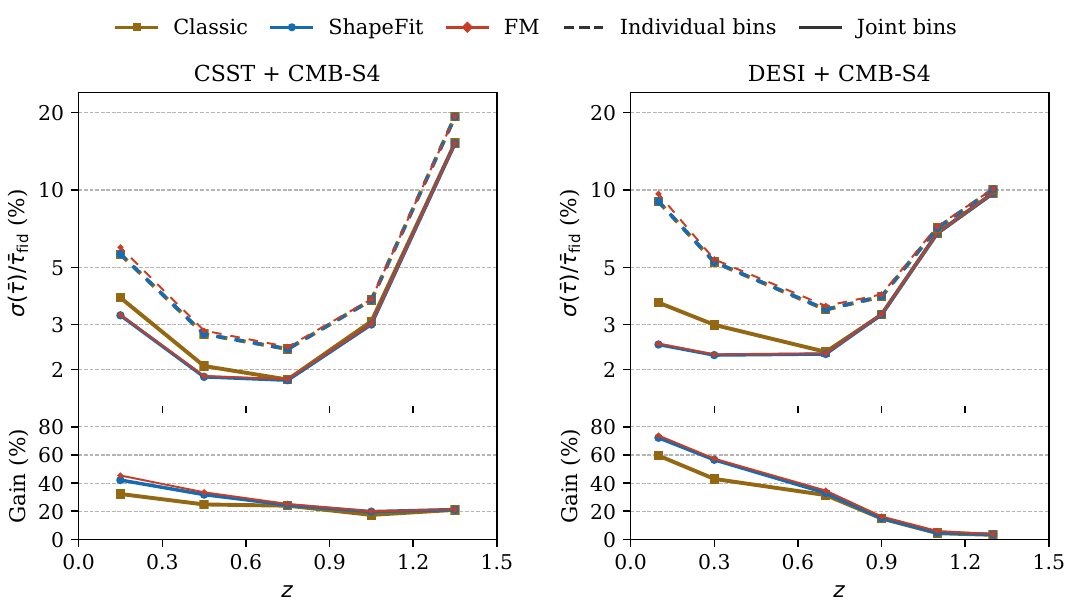}
    \caption{{Forecast constraints on the mean optical depth
    $\bar{\tau}$ from CSST and DESI combined with CMB-S4.
    The upper panels show the fractional uncertainties on
    $\bar{\tau}$ obtained by analyzing individual redshift bins
    (dashed lines) and jointly analyzing all redshift bins
    (solid lines). The lower panels show the fractional reduction
    in the uncertainties achieved by the joint analysis.
    Different colors represent the Classic, ShapeFit and
    full-modelling approaches.}}
    \label{fig:tau_stageIV}
\end{figure}

In section~\ref{subsec:cons_inter_paras_stageIV}, we presented the forecast constraints on the mean optical depth $\bar{\tau}$ from joint GC+kSZ analyses performed independently in each redshift bin. However, while the optical depth may vary with redshift and galaxy sample, the underlying cosmological parameters are common to all redshift bins. A joint analysis of multiple redshift bins can thus help break degeneracies between $\bar{\tau}$ and cosmological parameters, tightening constraints on $\bar{\tau}$ in each redshift bin. %

{For this analysis, we fix $\mu_0$ to its GR value of zero
and adopt the following parameter set for the joint analysis:
\begin{equation}
    \mathbf{q}_{\rm joint} =
    \left\{\omega_{cb}, h, w_0, w_a, \sigma_{8,0},
    \bar{\tau}_1, \bar{\tau}_2, \ldots, \bar{\tau}_{N_z}\right\},
\end{equation}
where $N_z$ is the number of redshift bins. The five
cosmological parameters are shared across all redshift bins,
while $\bar{\tau}_i$ is allowed to vary independently in
each bin. For the Classic and ShapeFit approaches, we extend
the Fisher matrix projection in eq.~(\ref{eq:fisher_proj})
by retaining $\bar{\tau}_i$ as a free parameter in each bin.
For the full-modelling approach, the Fisher matrix is constructed
directly in terms of the cosmological parameters and
$\bar{\tau}_i$. Assuming statistical independence between
redshift bins, we then sum their Fisher matrices in the
common parameter space $\mathbf{q}_{\rm joint}$.}

{Figure~\ref{fig:tau_stageIV} compares the forecast
constraints on $\bar{\tau}$ from individual and joint
redshift-bin analyses for CSST and DESI combined with CMB-S4.
For both surveys, the improvement is most pronounced at low
redshifts and generally diminishes towards higher redshifts.
At $z<0.5$, combining all redshift bins reduces the uncertainties
on $\bar{\tau}$ by approximately $25\%$--$45\%$ for CSST and
$43\%$--$74\%$ for DESI across the three analysis methods.
At $z\geq1$, the corresponding improvements decrease to
$17\%$--$21\%$ and $3\%$--$6\%$, respectively.
Interestingly, the ShapeFit and full-modelling approaches yield
nearly identical constraints on $\bar{\tau}$ in the joint
analysis. This suggests that ShapeFit retains most of the
cosmological information needed to break the degeneracy
between $\bar{\tau}$ and the amplitude of the peculiar
velocity field.}

\section{Forecasts for Stage-V surveys}
\label{sec:result_stageV}
Forecasts for Stage-V surveys will be presented in this section. We expect that the full-shape analysis will be standard in this era, and will only show its results. {ShapeFit and full-modelling approaches give nearly identical results, so we will mainly show those from the full-modelling, if not stated otherwise.}
\subsection{Measurement S/N ratios}
\label{subsec:SN_stageV}
\begin{figure}[t!]
\centering
\includegraphics[width=1.\textwidth]{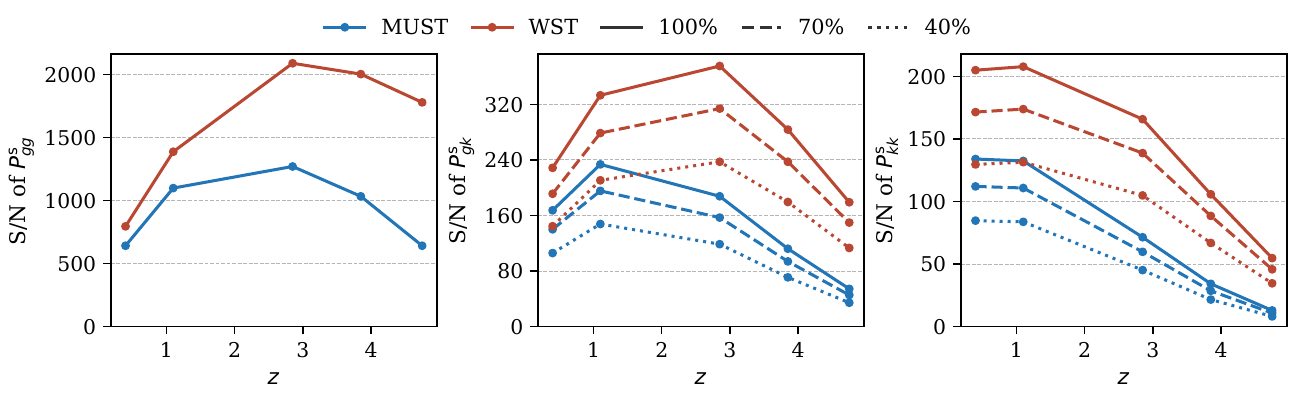}
\caption{The same as figure~\ref{fig:StoN}, but for Stage-V surveys.}
\label{fig:StoN_stageV}
\end{figure}

Figure~\ref{fig:StoN_stageV} presents the S/N ratios for Stage-V galaxy surveys. Owing to higher galaxy number densities and larger survey volumes at high redshifts, the S/N for $\pgg$ can reach $\sim 1000$, while the S/N for $\pgk$ and $\pkk$ improves by up to an order of magnitude. Benefiting from its larger effective volume {and higher galaxy number density}, the WST-like survey combined with an ideal CMB experiment yields S/N ratios roughly twice as high as those from the MUST-like counterpart, particularly at high redshifts. These substantial gains in measurement precision translate directly into tighter cosmological parameter constraints, as we will demonstrate in the following sections.

\subsection{Cross-correlation coefficients}
\label{subsec:cross-coeff_stageV}
\begin{figure}[t!]
    \centering
    \includegraphics[width=\linewidth]{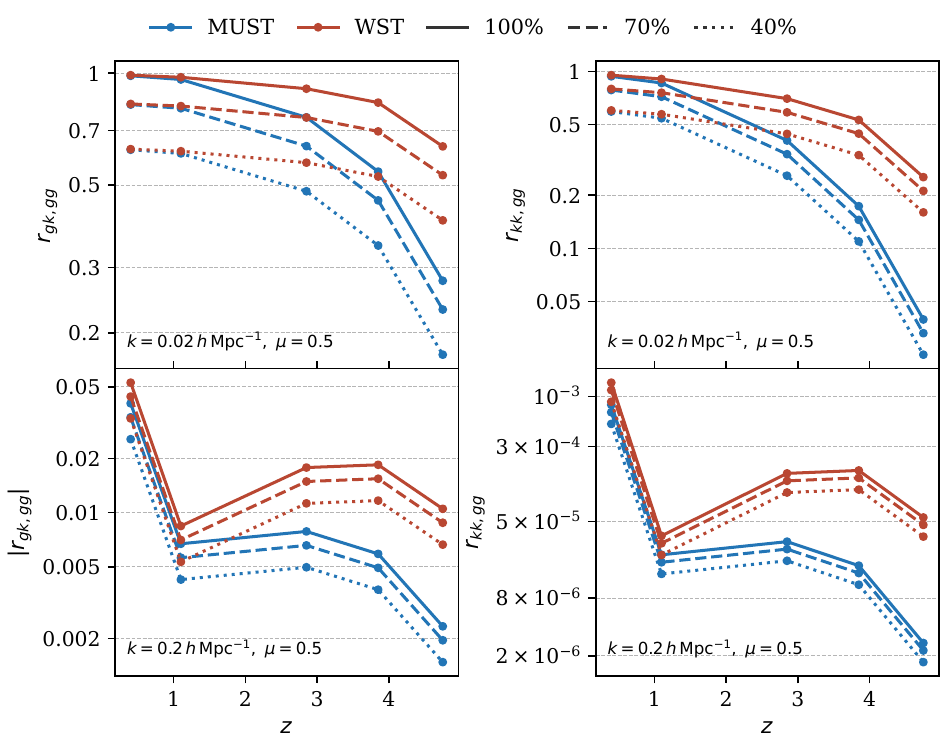}
    \caption{As in figure~\ref{fig:cross_coeff}, but for Stage-V surveys.
{Only the lower-left panel shows $|r|$, as $r$ is negative
in the lowest redshift bin ($z=0.4$) of both MUST and WST
for all three sky overlap fractions.}}
    \label{fig:cross_coeff_stageV}
\end{figure}
As expected, the cross-correlation coefficients between power spectra at linear scales increase significantly, as shown in figure~\ref{fig:cross_coeff_stageV}. In particular, these coefficients clearly rise with increasing sky overlap between the galaxy and CMB surveys. Remarkably, for the full-overlap configuration (WST + kSZ with $100\%$ overlap), the coefficient reaches
$r_{gk,gg}>0.9$ up to $z\sim3$ at $k=0.02\,\hmpc$
and $\mu=0.5$. This high correlation ensures effective cancellation of cosmic variance and will lead to substantially improved constraints on cosmological parameters.

\subsection{Constraints on dynamical dark energy}
\label{subsubsec:cons_DE_stageV}
\begin{figure}[t!]
    \centering    \includegraphics[width=0.8\linewidth]{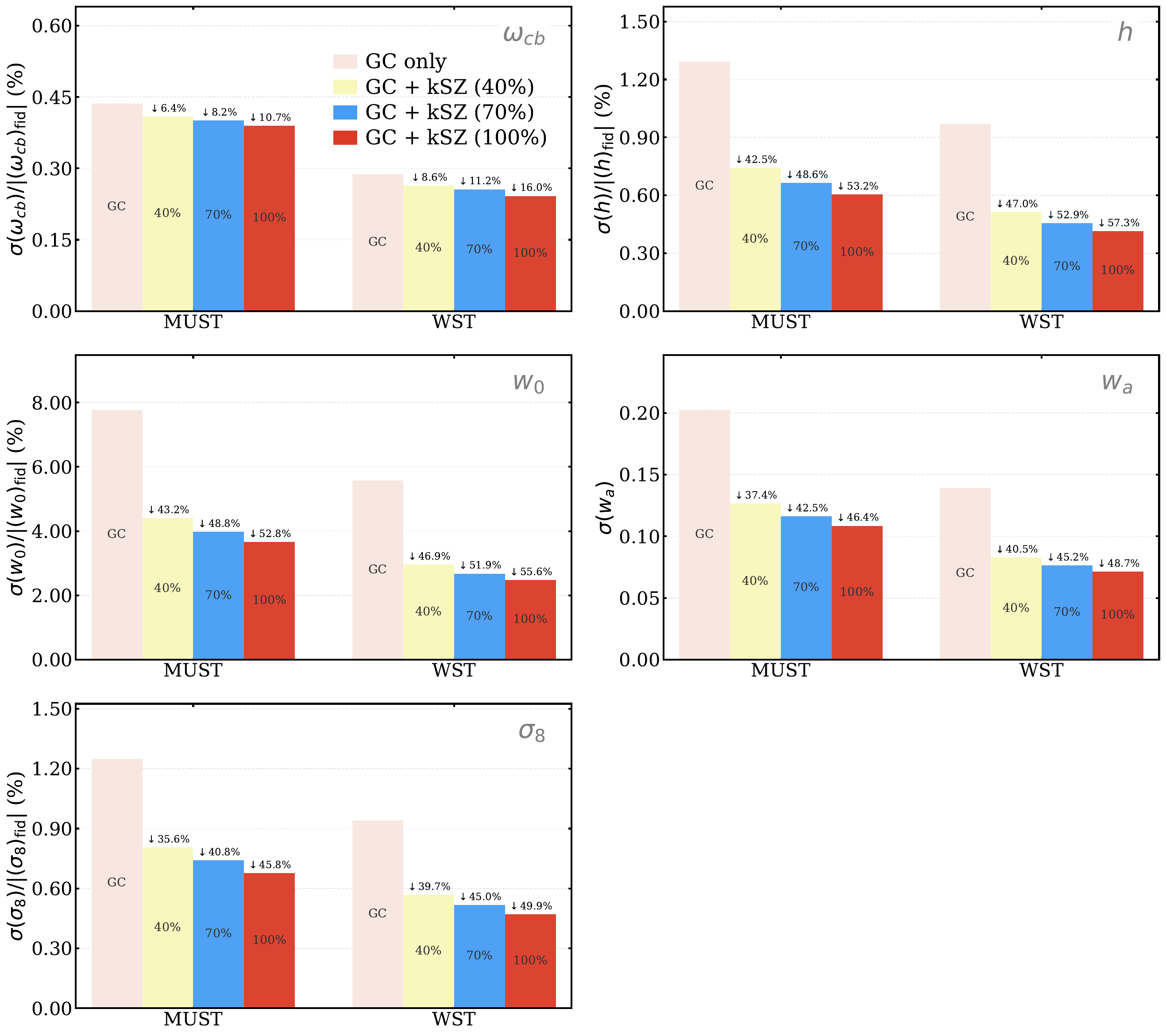}
    \caption{{Forecast constraints on cosmological parameters for Stage-V surveys using the full-modelling approach. In each panel, the two bars correspond to MUST and WST, from left to right. Each group shows GC-only constraints and +kSZ constraints with an ideal CMB experiment for sky overlap fractions of $40\%$, $70\%$ and $100\%$, respectively. We show the relative uncertainties for all parameters except $w_a$, for which the absolute uncertainty is shown. Downward arrows indicate the percentage reduction in marginalized uncertainties relative to the GC-only analysis.}}
    \label{fig:cosmo_para_DE_FM_stageV}
\end{figure}

We first present constraints on dynamical dark energy models from Stage-V surveys. Considering that the full-shape methodology will be the standard analysis paradigm by then, and since ShapeFit and full-modelling give nearly identical results, we show only the full-modelling forecasts in figure~\ref{fig:cosmo_para_DE_FM_stageV}. 2-D contours of the parameter constraints are presented in appendix~\ref{subapp:cosmo_2D_stageV}. Compared to the Stage-IV results in figures~\ref{fig:cosmo_para_DE_DESI}--\ref{fig:cosmo_para_DE_PFS}, Stage-V surveys are expected to improve cosmological parameter constraints by {a factor of a few}. For example, even the GC-only analysis of Stage-V surveys can already achieve {$\sim 1\%$-level} precision on the Hubble parameter, demonstrating the substantial constraining power of these future surveys.

Incorporating kSZ data from an ideal CMB experiment further enhances these constraints. Owing to the increased cross-correlation coefficients between galaxy clustering and kSZ observations, cosmic variance cancellation becomes more effective, leading to significant additional gains of {($35\%$--$60\%$ for $h$, $w_0$, $w_a$ and $\sigma_8$, and $6\%$--$16\%$ for $\omega_{cb}$)} over the GC-only analysis. These improvements scale with the sky overlap between galaxy and CMB surveys, highlighting the advantage of co-locating both instruments. As an example, in the case of 100\% overlap,  the improvement reaches $\sim$ 50\%-60\% for most parameters, compared with a 30\%--40\% improvement in the case of 40\% overlap. Notably, with the inclusion of kSZ data, the Hubble parameter can be constrained to $0.5\%$ precision, and $w_0$ reaches the few-percent level---underscoring the bright prospects of joint GC+kSZ analyses.

\subsection{Constraints on dynamical dark energy + modified gravity}
\label{subsubsec:cons_DE_MG_stageV}
\begin{figure}[t!]
    \centering    \includegraphics[width=0.8\linewidth]{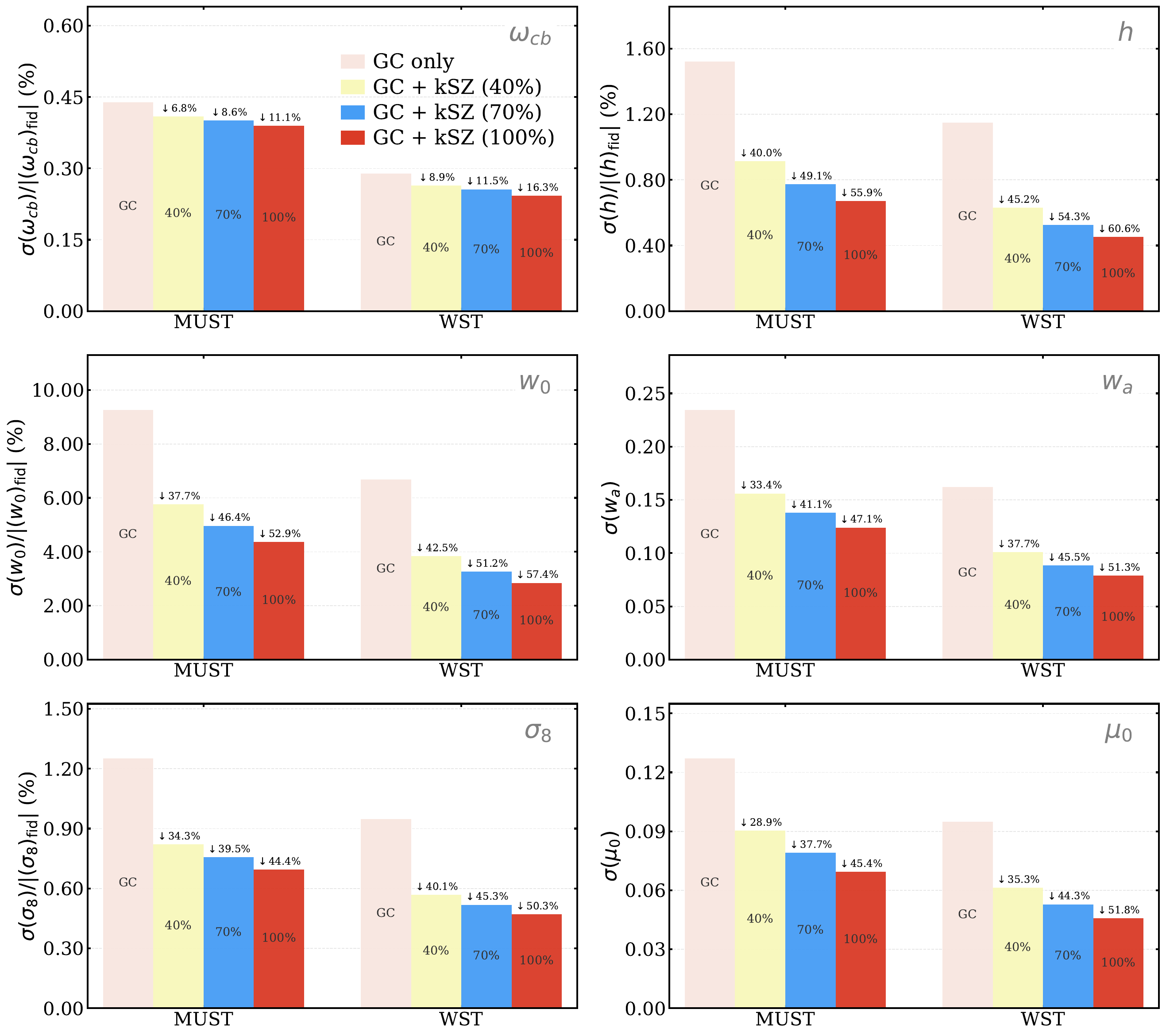}
    \caption{{The same as figure~\ref{fig:cosmo_para_DE_FM_stageV}, but with the modified gravity parameter $\mu_0$ allowed to vary. Absolute uncertainties are shown for both $w_a$ and $\mu_0$.}}    \label{fig:cosmo_para_DE_MG_FM_stageV}
\end{figure}
We next extend the parameter space to include the modified gravity {parameter $\mu_0$}. The full-modelling forecasts for this extended model are shown in figure~\ref{fig:cosmo_para_DE_MG_FM_stageV}. {Allowing $\mu_0$ to vary moderately degrades the constraints on dark energy parameters, increasing the marginalized uncertainties on $w_0$ and $w_a$ by approximately $15\%$--$20\%$ in the GC-only analysis. Meanwhile, Stage-V surveys yield substantially tighter constraints on $\mu_0$ than Stage-IV surveys, with $\sigma(\mu_0)=0.127$ and $0.095$ for MUST and WST, respectively, using GC-only data.}

Including kSZ data from an ideal CMB experiment further improves the constraints on {$\mu_0$ by approximately $30\%$--$50\%$}, with the gain scaling with the sky overlap between the galaxy and CMB surveys.  This again further highlights the advantage of joint GC+kSZ analyses.

\subsection{Improved optical depth constraints from multiple redshift bins}
\label{subsec:tau_stageV}

\begin{figure}[t!]
    \centering
    \includegraphics[width=\linewidth]{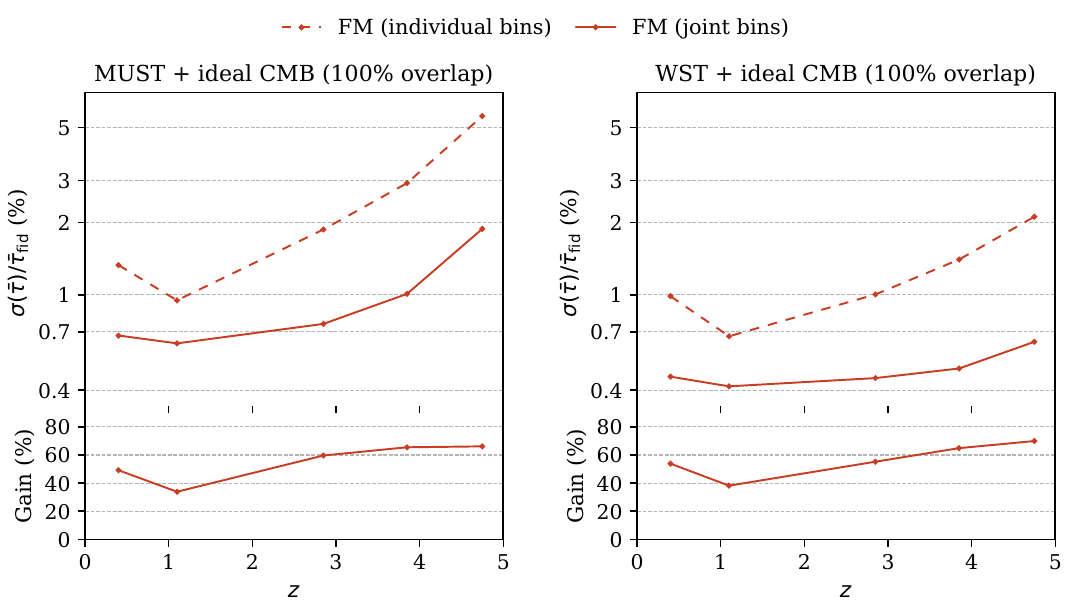}
    \caption{{As in figure~\ref{fig:tau_stageIV}, but for
    MUST and WST combined with an ideal CMB experiment,
    assuming $100\%$ sky overlap. Only the full-modelling
    results are shown, and ShapeFit gives nearly identical results.}}
    \label{fig:tau_stageV}
\end{figure}

{Following the approach described in
section~\ref{subsec:tau_stageIV}, we show how combining
multiple redshift bins improves the constraints on $\bar{\tau}$
for Stage-V surveys. Figure~\ref{fig:tau_stageV} compares the
full-modelling forecasts from individual and joint redshift-bin
analyses for MUST and WST combined with an ideal CMB experiment,
assuming $100\%$ sky overlap.}

{Combining multiple redshift bins reduces the marginalized
uncertainties on $\bar{\tau}$ by $34\%$--$66\%$ for MUST and
$38\%$--$70\%$ for WST. Interestingly, unlike the Stage-IV
surveys, for which the improvement is most pronounced at low
redshifts, both MUST and WST exhibit increasingly significant
improvements towards higher redshifts at $z>1$, with the
largest gains achieved in the highest redshift bin ($z=4.75$).
This is because at high redshifts, the constraints on $\bar{\tau}$ from
Stage-IV surveys are limited by kSZ measurement noise.
The higher kSZ S/N of Stage-V surveys allows for greater gains
from breaking degeneracies with cosmological parameters
through the inclusion of lower-redshift information.
With the joint analysis, WST+CMB-HD can achieve sub-percent precision
on $\bar{\tau}$ across all redshift bins, highlighting the
potential of future GC+kSZ observations to probe the redshift
evolution of the free electron distribution around galaxies.}

\section{Conclusions and discussion}
\label{sec:conclusion}

In this work, we have presented a comprehensive forecast of the synergy between galaxy clustering (GC) and the kinetic Sunyaev--Zel'dovich (kSZ) effect for next-generation cosmological surveys. By combining the redshift-space galaxy power spectrum, the galaxy--kSZ cross-power spectrum, and the kSZ auto-power spectrum, we have investigated the potential of a multi-tracer analysis to improve constraints on cosmological parameters, particularly those describing dynamical dark energy and modified gravity. We have considered a range of Stage-IV survey combinations, including DESI, CSST, Euclid, and PFS combined with the Simons Observatory (SO) and CMB-S4, as well as more ambitious Stage-V configurations represented by MUST- and WST-like surveys combined with an idealized high-sensitivity CMB experiment. We adopt nonlinear models for galaxy clustering and the galaxy--kSZ cross-power spectrum to investigate the complementarity of these observables and quantify the potential gains from their joint analysis.

Our main findings can be summarized as follows.

First, the joint GC+kSZ analysis provides additional cosmological information through the complementarity of the underlying observables and the cancellation of cosmic variance. The kSZ signal contains peculiar-velocity information that is complementary to that extracted from redshift-space galaxy clustering. In particular, the nonlinear evolution of the density and velocity fields introduces scale-dependent information that helps break the degeneracy between the optical depth and the growth rate. Meanwhile, the cross-correlation between the GC and kSZ power spectra enables partial cancellation of cosmic variance, with the improvement depending strongly on the galaxy number density, CMB map noise, and overlapping survey volume. For Stage-IV surveys, this synergy is most effective at relatively low redshifts, where the kSZ measurements have higher signal-to-noise ratios and the cross-correlation between the two tracers is stronger. For example, combining DESI with CMB-S4 can improve the constraints on dynamical dark energy parameters by up to approximately $20\%$ in the full-shape analysis. The gains are generally more modest for Euclid and PFS under our adopted, more conservative CMB noise assumptions.

Second, we have investigated the complementarity between kSZ measurements and different approaches to galaxy clustering analysis, including the classic GC, ShapeFit, and full-modelling methods. As expected from previous studies, retaining the broadband shape information in the full-shape analysis provides tighter constraints on cosmological parameters than the classic BAO and RSD analysis. In particular, the information associated with the matter--radiation equality scale improves the constraints on the physical matter density, $\omega_{\rm cb}$, and helps break parameter degeneracies, leading to tighter constraints on dynamical dark energy. Building upon this established advantage of full-shape analyses, our results further demonstrate that incorporating kSZ information provides additional gains in constraining both dark energy and modified gravity. The inclusion of CMB-S4 kSZ measurements improves the constraints on $\mu_0$ by approximately $18\%$--$20\%$ for DESI and CSST, whereas the corresponding gains for Euclid and PFS are relatively small. We also find that ShapeFit and full-modelling generally yield consistent cosmological constraints, supporting their complementary applications to future galaxy surveys.

Third, the Stage-V surveys offer substantially greater potential for joint GC+kSZ cosmological analyses. Their larger survey volumes and higher galaxy number densities significantly improve the signal-to-noise ratios of the kSZ-related power spectra, while the increased cross-correlation between GC and kSZ measurements enables more effective cosmic variance cancellation. In particular, for a WST-like survey with complete sky overlap with an idealized CMB experiment, the cross-correlation coefficient between the galaxy and galaxy--kSZ power spectra can exceed $0.9$ up to $z\sim 3$. Incorporating kSZ information improves the constraints on most cosmological parameters by approximately $35\%$--$60\%$, depending on the survey and sky overlap fraction. For the full-overlap configuration, the Hubble parameter can be constrained to approximately $0.5\%$ precision, while the uncertainty on $w_0$ approaches the few-percent level. Furthermore, even when modified gravity is included in the parameter space, the kSZ information improves the constraints on $\mu_0$ by approximately $30\%$--$50\%$. These results highlight the importance of maximizing the overlapping sky coverage of future galaxy and CMB surveys to fully exploit the multi-tracer technique.

Beyond cosmological parameter estimation, the joint GC+kSZ analysis also provides a powerful probe of the baryonic content of dark matter halos. Because the kSZ signal measures the optical-depth-weighted electron momentum, its amplitude is directly sensitive to the free-electron distribution around galaxies. In single-bin Stage-IV analyses, the mean optical depth $\overline{\tau}$ can be detected with $S/N$ up to ${\sim}30$ (CSST+SO) and $42$ (CSST+CMB-S4). Jointly analyzing multiple redshift bins with shared cosmological parameters and independent $\overline{\tau}_i$ further breaks the degeneracy between $\overline{\tau}$ and the peculiar-velocity amplitude. For Stage-IV surveys combined with CMB-S4, the largest gains occur at $z < 0.5$, reducing $\sigma(\overline{\tau})$ by $25\%$--$45\%$ (CSST) and $43\%$--$74\%$ (DESI). For Stage-V surveys with $100\%$ overlap, uncertainties drop by $34\%$--$66\%$ (MUST) and $38\%$--$70\%$ (WST). Unlike Stage-IV, these gains peak at the highest redshift ($z = 4.75$), where higher kSZ $S/N$ allows low-redshift data to break degeneracies. Notably, WST with a CMB-HD-like experiment achieves sub-percent precision on $\overline{\tau}$ across all bins. Combined with varying aperture filters, these measurements will map halo electron-density profiles, trace their redshift evolution, and constrain baryonic feedback, so as to mitigate a major systematic uncertainty for future weak-lensing surveys.

Finally, we emphasize that our forecasts are intended primarily to quantify the relative improvement enabled by incorporating kSZ information into conventional GC analyses. Although we have adopted nonlinear descriptions of the galaxy and kSZ power spectra, our models remain phenomenological and do not capture all aspects of nonlinear structure formation. In particular, the simplified bias prescription and the treatment of nonlinear velocity effects may introduce additional modeling uncertainties. More sophisticated theoretical descriptions, together with realistic mock observations and end-to-end analyses, will be necessary to establish the ultimate precision achievable by future surveys. Furthermore, exploring alternative galaxy and halo selections, particularly samples residing in more massive halos with larger optical depths, may provide additional opportunities to enhance the kSZ signal and its cosmological applications.

Overall, our results demonstrate that combining galaxy clustering with the kSZ effect provides a promising avenue for extracting complementary information from future large-scale structure and CMB surveys. The combination of nonlinear modeling and multi-tracer analysis can significantly improve constraints on the expansion and growth histories of the Universe, offering new opportunities to test dynamical dark energy and gravity on cosmological scales, while simultaneously advancing our understanding of baryonic physics in and around dark matter halos.

\acknowledgments

We thank Haitao Miao and Yan Gong for useful discussions. This work is supported by the National SKA Program of China (2025SKA0150100). 

\appendix

\section{Cosmological constraints for Stage-IV surveys}
\label{app:cosmo_stageIV}

\subsection{1-D parameter uncertainties}
\label{subapp:cosmo_1D_stageIV}
\begin{figure}[t!]
    \centering
    \includegraphics[width=0.8\linewidth]{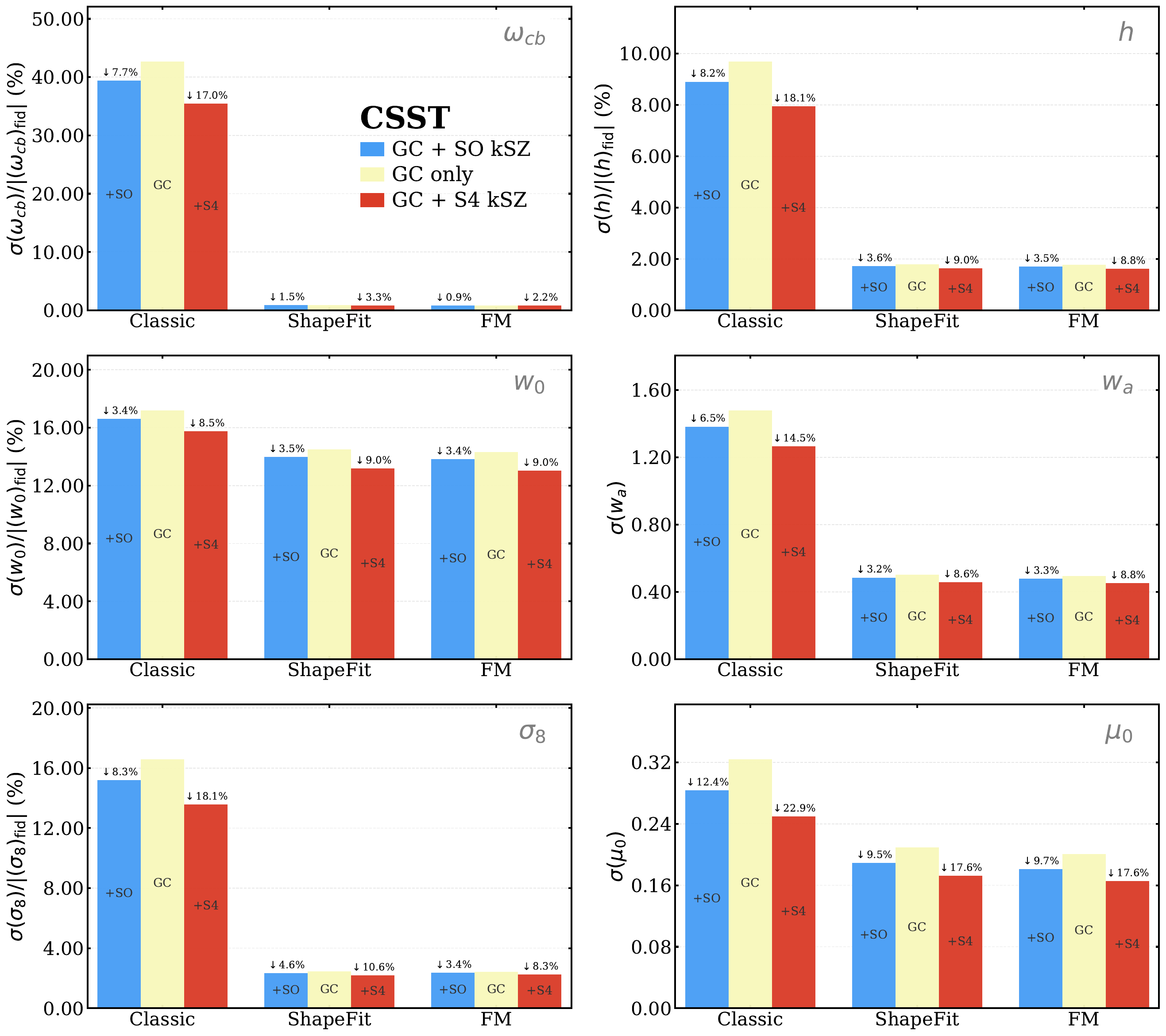}
    \caption{The same as figure~\ref{fig:cosmo_para_DE_MG_DESI} but for CSST.}
    \label{fig:cosmo_para_DE_MG_CSST}
\end{figure}
\begin{figure}[t!]
    \centering
    \includegraphics[width=0.8\linewidth]{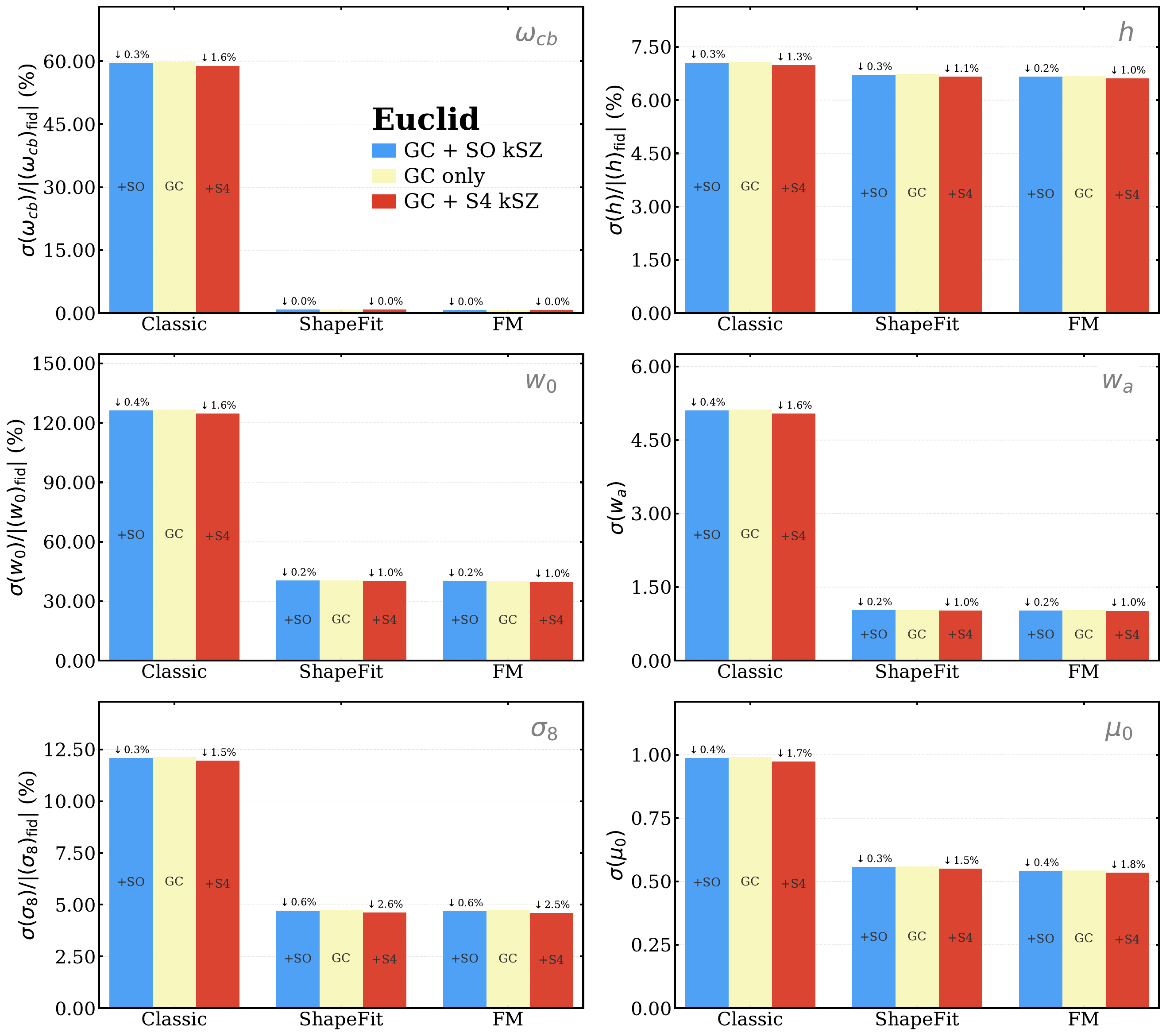}
    \caption{The same as figure~\ref{fig:cosmo_para_DE_MG_DESI}, but for Euclid.}
    \label{fig:cosmo_para_DE_MG_Euclid}
\end{figure}
\begin{figure}[t!]
    \centering
    \includegraphics[width=0.8\linewidth]{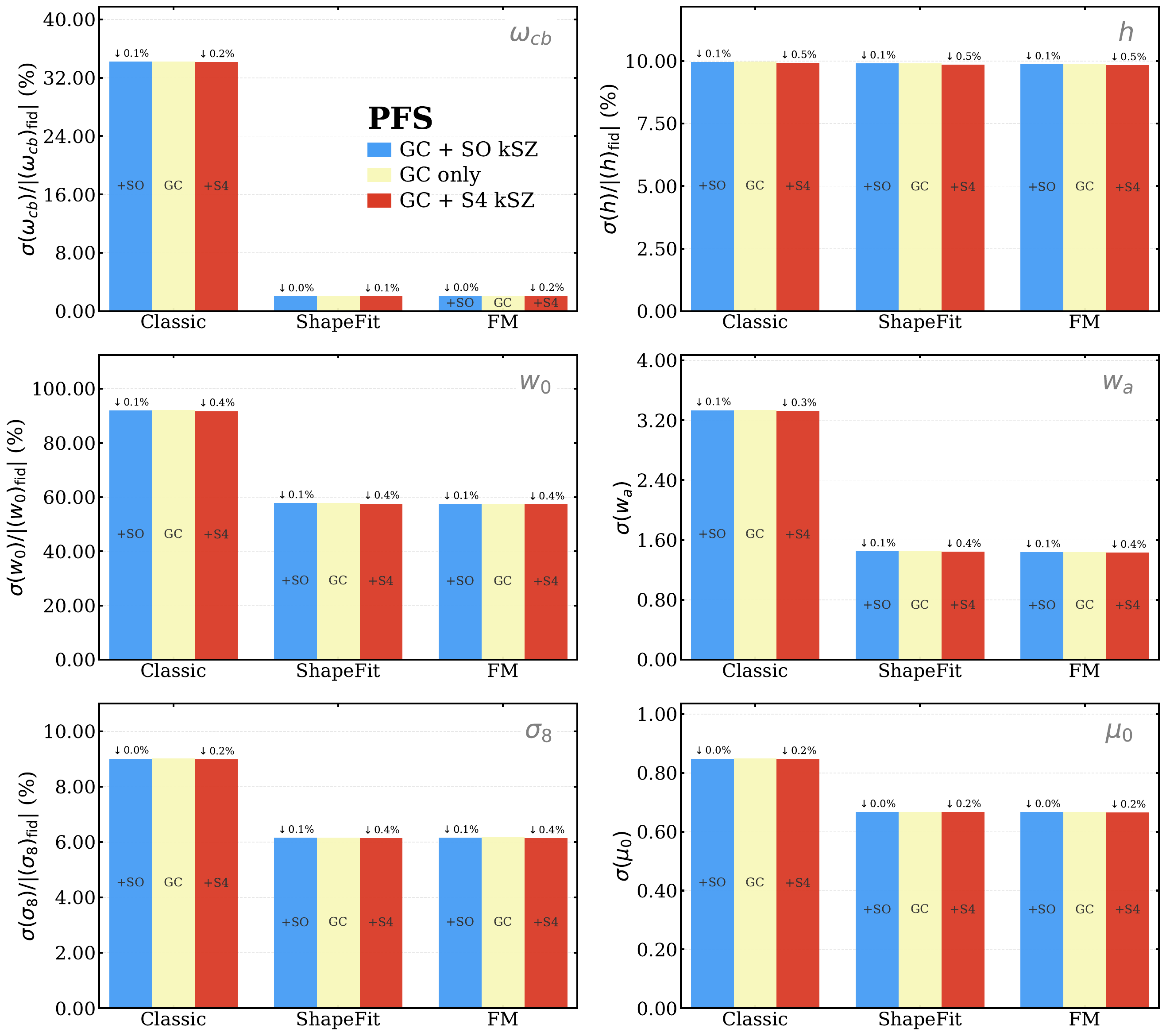}
    \caption{The same as figure~\ref{fig:cosmo_para_DE_MG_DESI}, but for PFS.}
    \label{fig:cosmo_para_DE_MG_PFS}
\end{figure}
Here we show forecast 1-D parameter uncertainties of the dynamical DE+MG model for CSST/Euclid/PFS+SO/S4 in figures~\ref{fig:cosmo_para_DE_MG_CSST} to~\ref{fig:cosmo_para_DE_MG_PFS}.

\subsection{2-D parameter constraint contours}
\label{subapp:cosmo_2D_stageIV}

\begin{figure}[t!]
    \centering
    \includegraphics[width=0.49\linewidth]{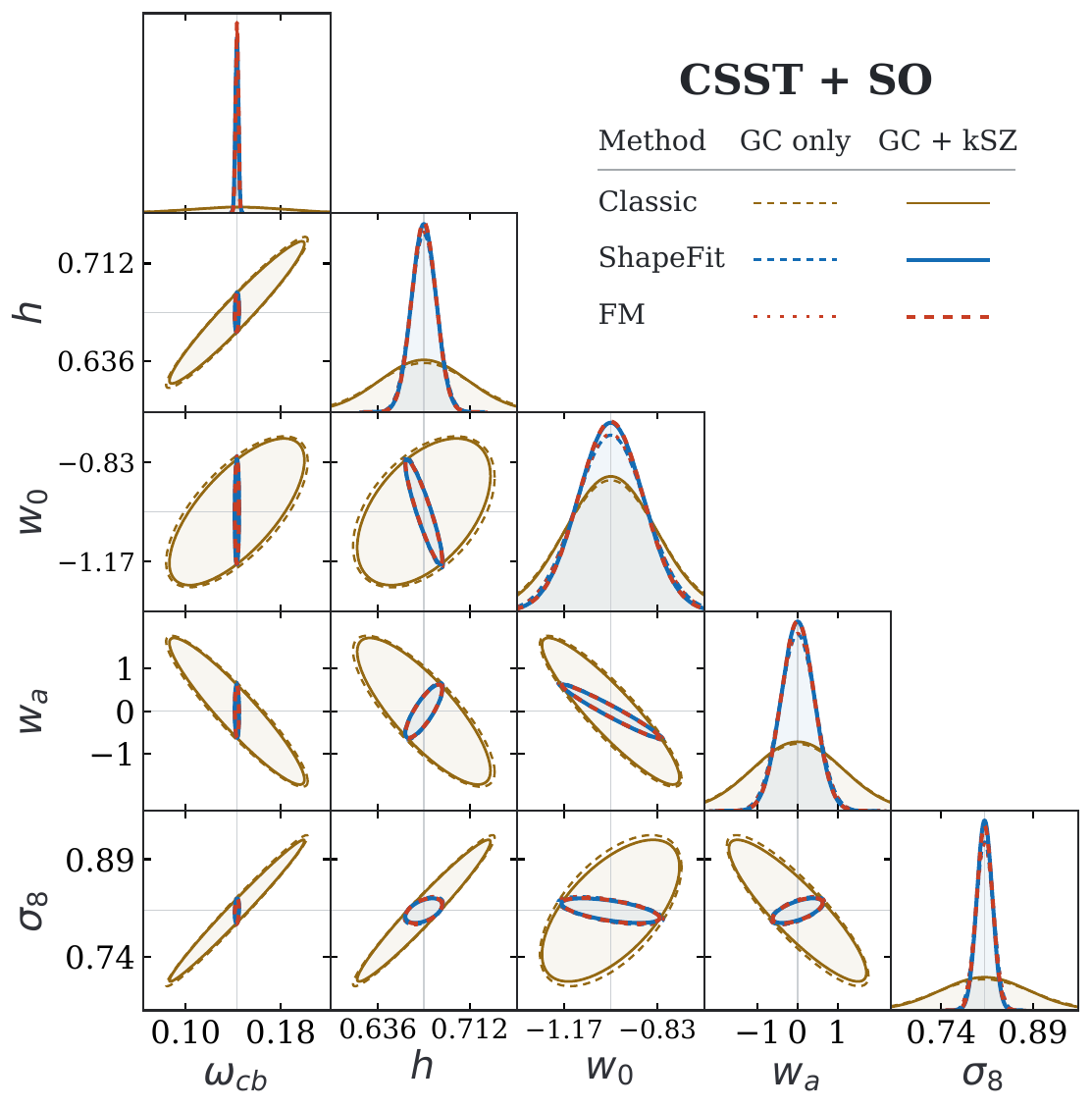}
    \includegraphics[width=0.49\linewidth]{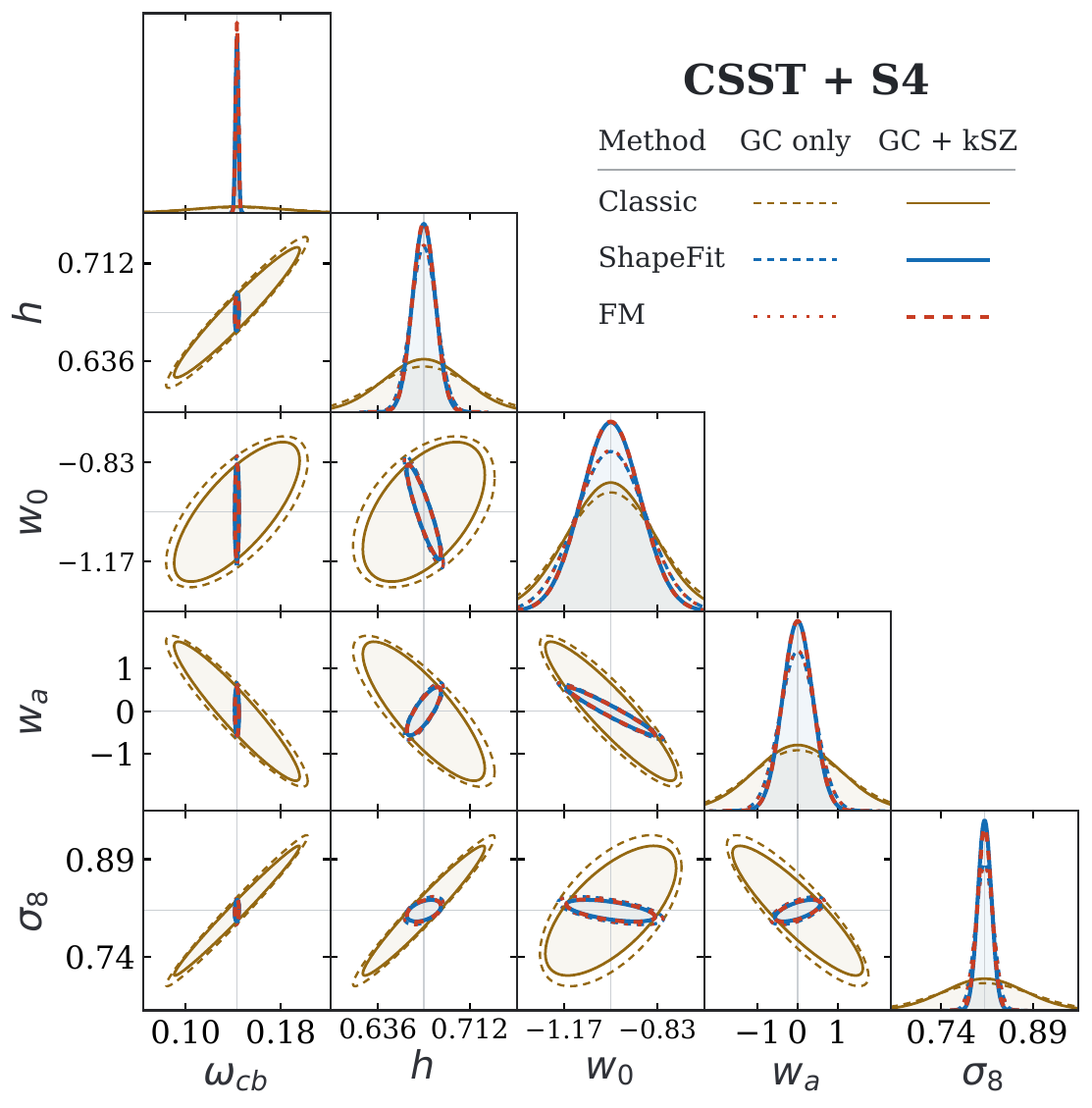}    
    \caption{Similar to figure~\ref{fig:contours_DE_DESI}, but for CSST.}
    \label{fig:contours_DE_CSST}
\end{figure}
\begin{figure}[t!]
    \centering
    \includegraphics[width=0.49\linewidth]{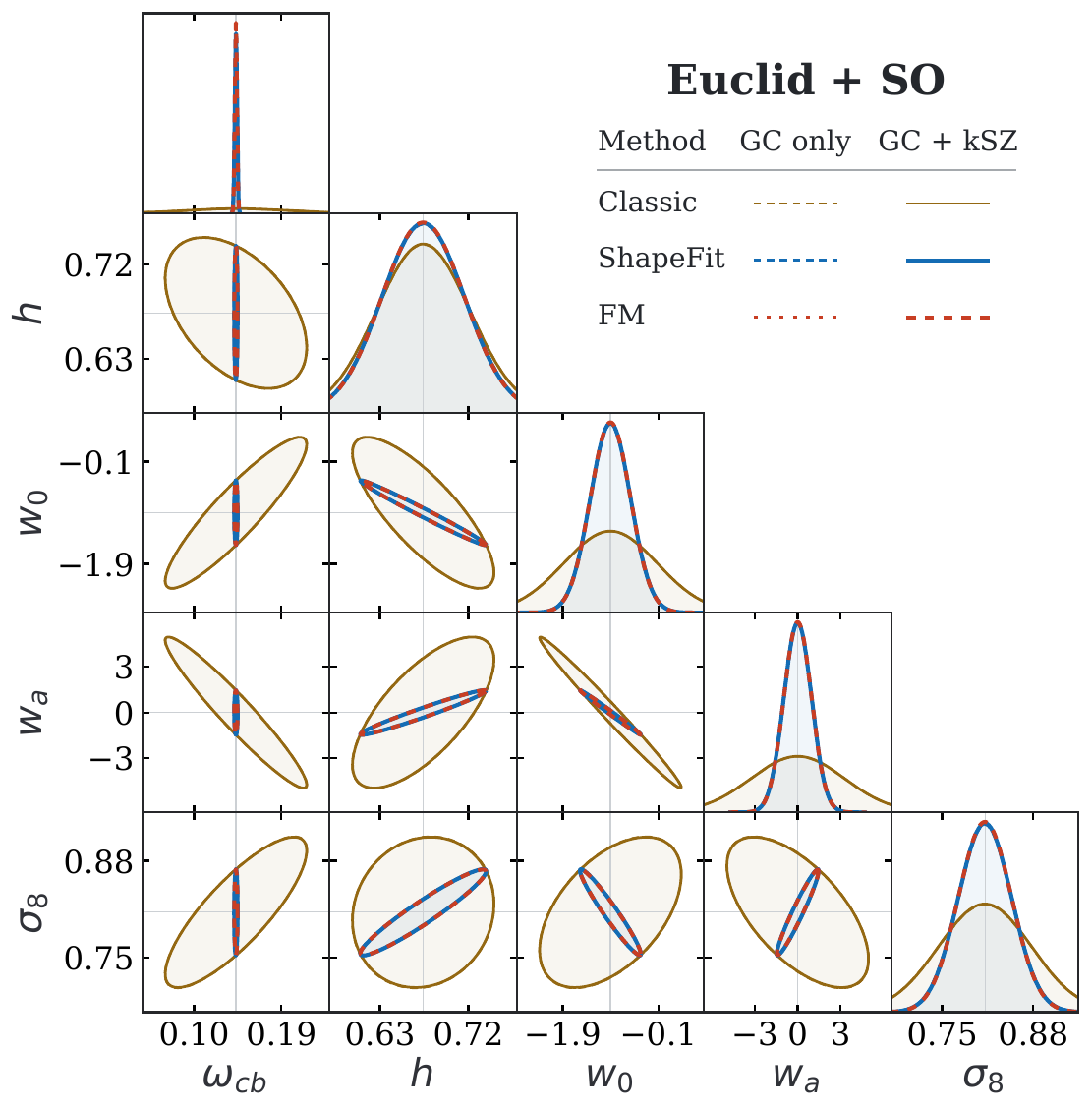}
    \includegraphics[width=0.49\linewidth]{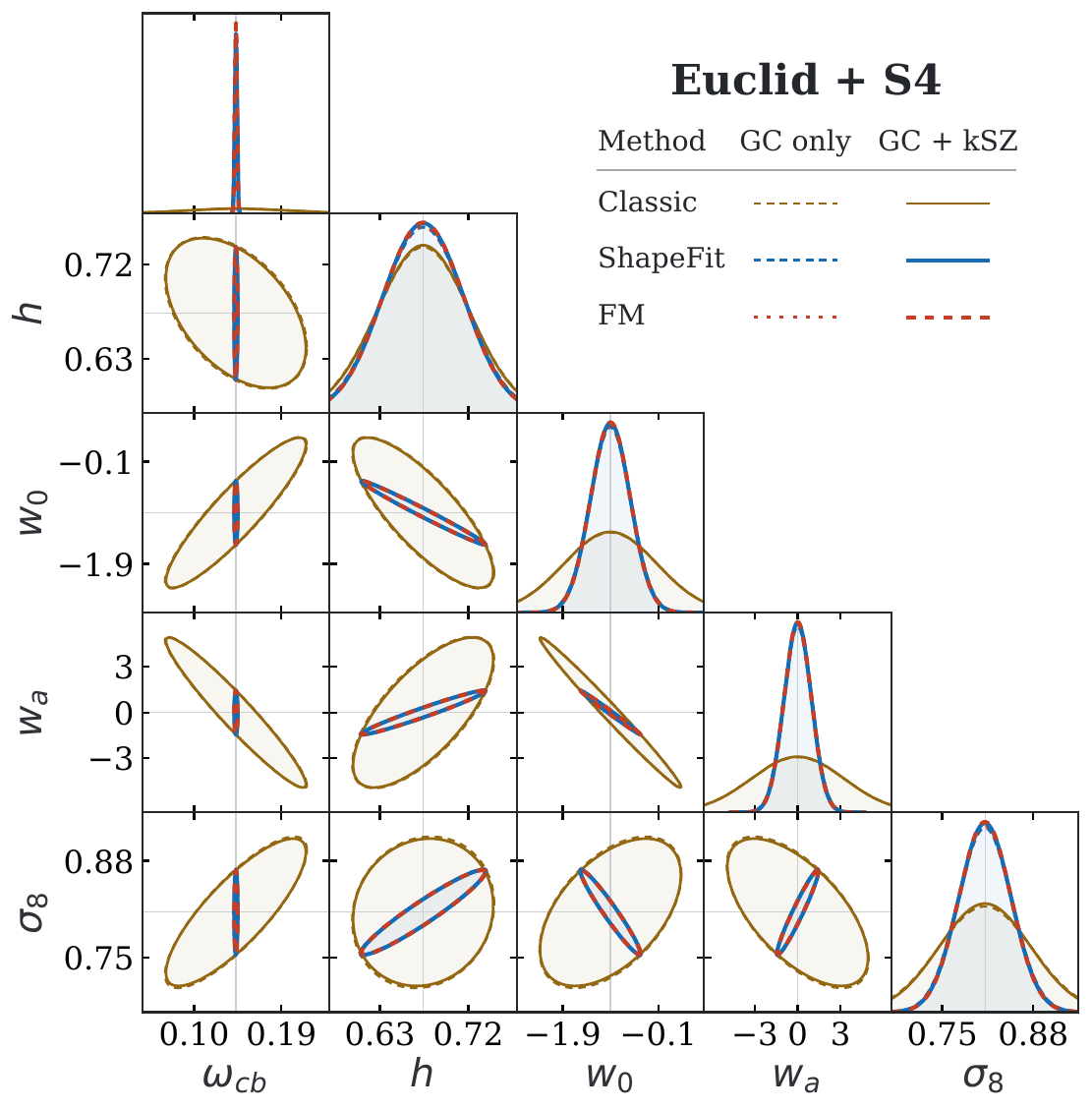}    
    \caption{Similar to figure~\ref{fig:contours_DE_DESI}, but for Euclid.}
    \label{fig:contours_DE_Euclid}
\end{figure}
\begin{figure}[t!]
    \centering
    \includegraphics[width=0.49\linewidth]{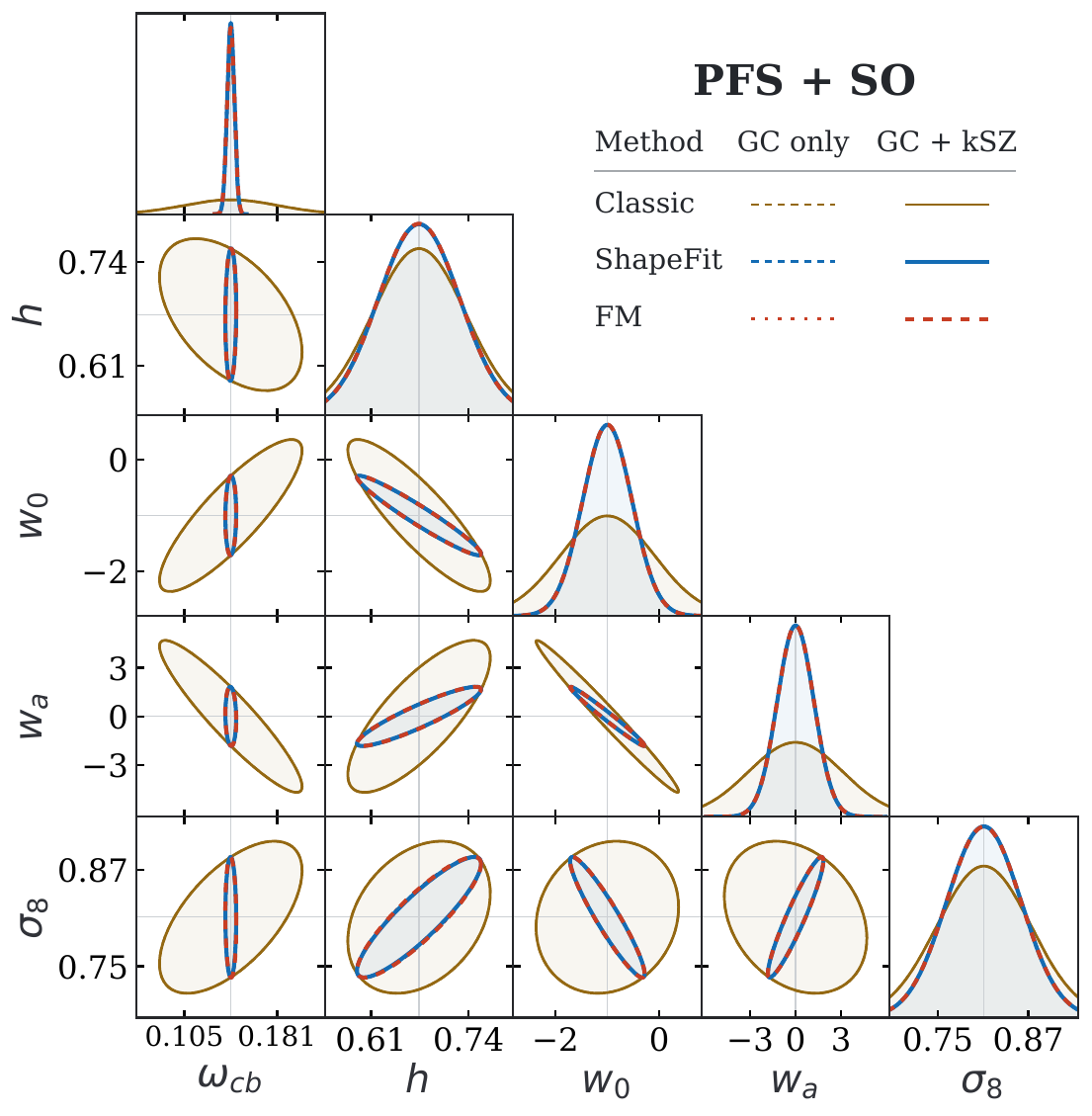}
    \includegraphics[width=0.49\linewidth]{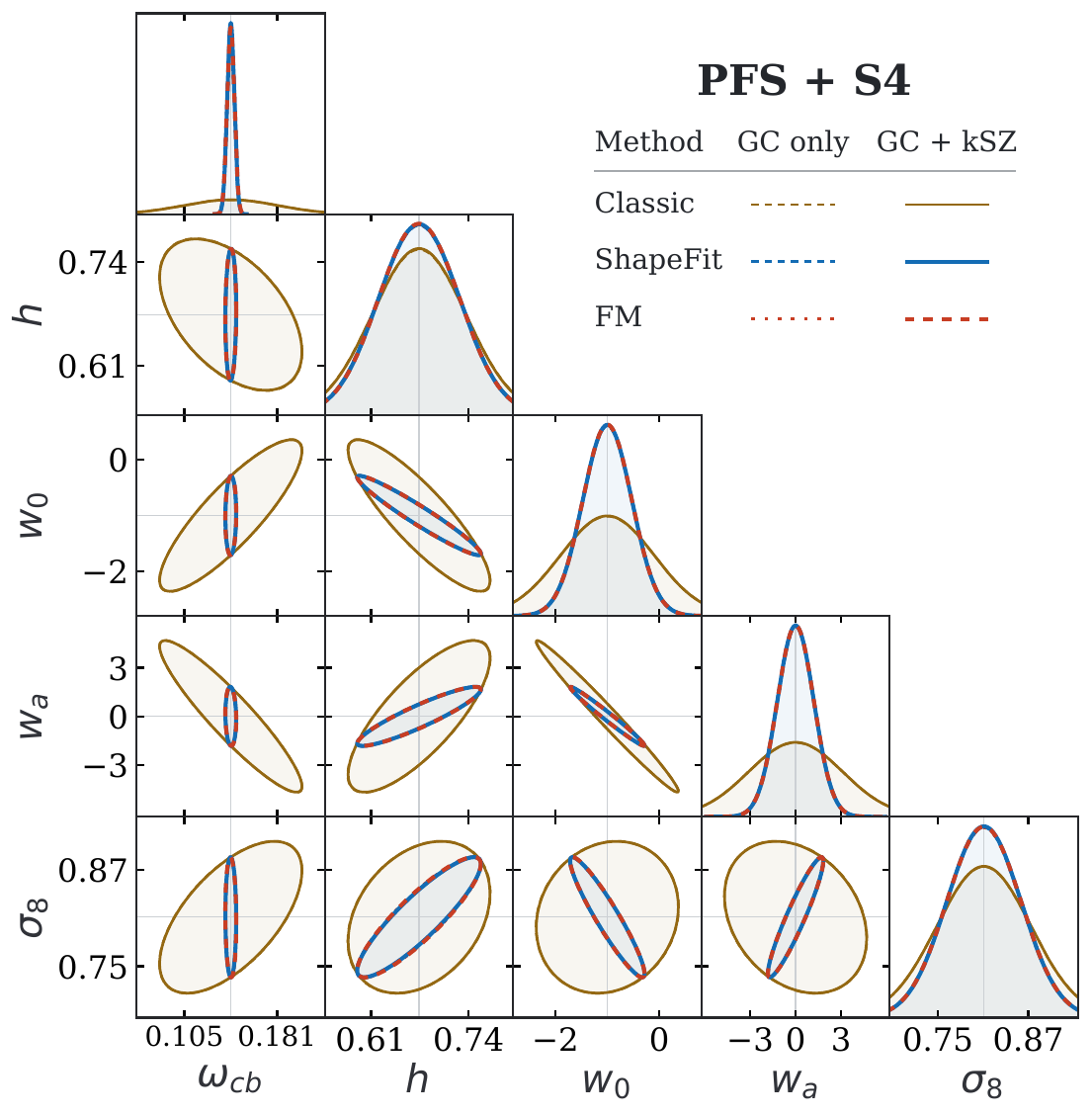}    
    \caption{Similar to figure~\ref{fig:contours_DE_DESI}, but for PFS.}
    \label{fig:contours_DE_PFS}
\end{figure}
\begin{figure}[t!]
    \centering
    \includegraphics[width=0.49\linewidth]{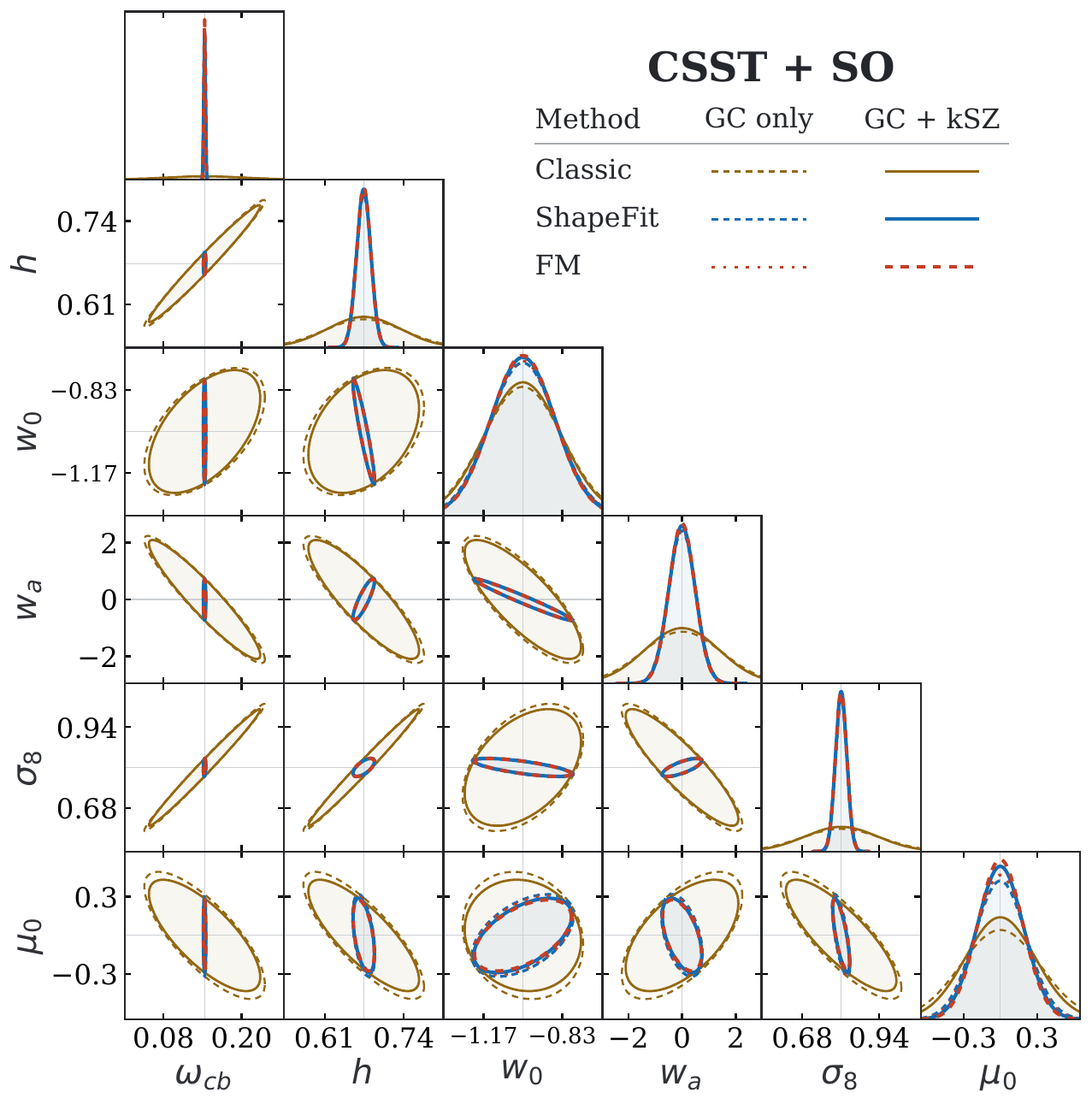}
    \includegraphics[width=0.49\linewidth]{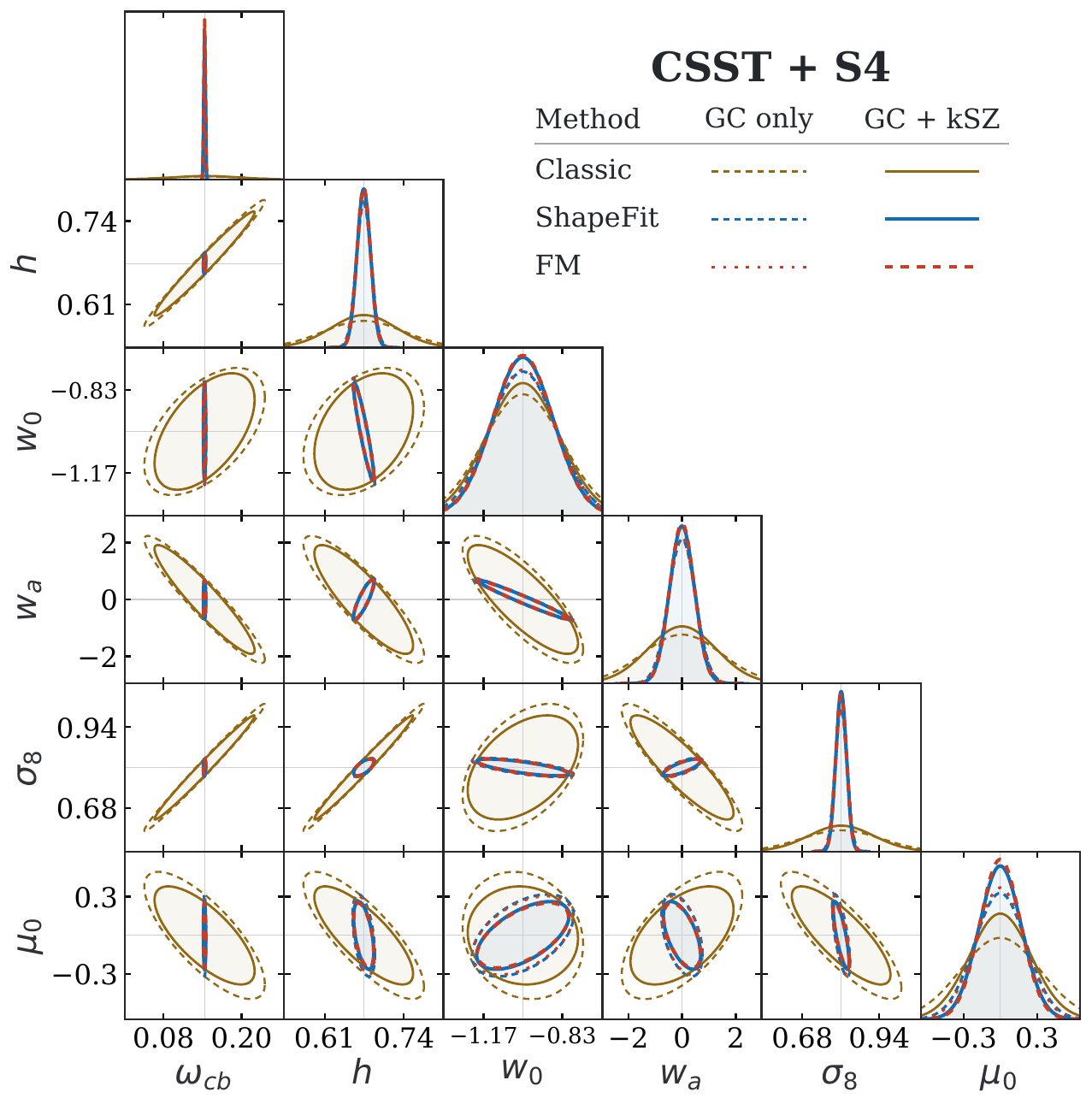}
    \caption{Similar to figure~\ref{fig:contours_DE_MG_DESI}, but for CSST.}
    \label{fig:contours_DE_MG_CSST}
\end{figure}
\begin{figure}[t!]
    \centering
    \includegraphics[width=0.49\linewidth]{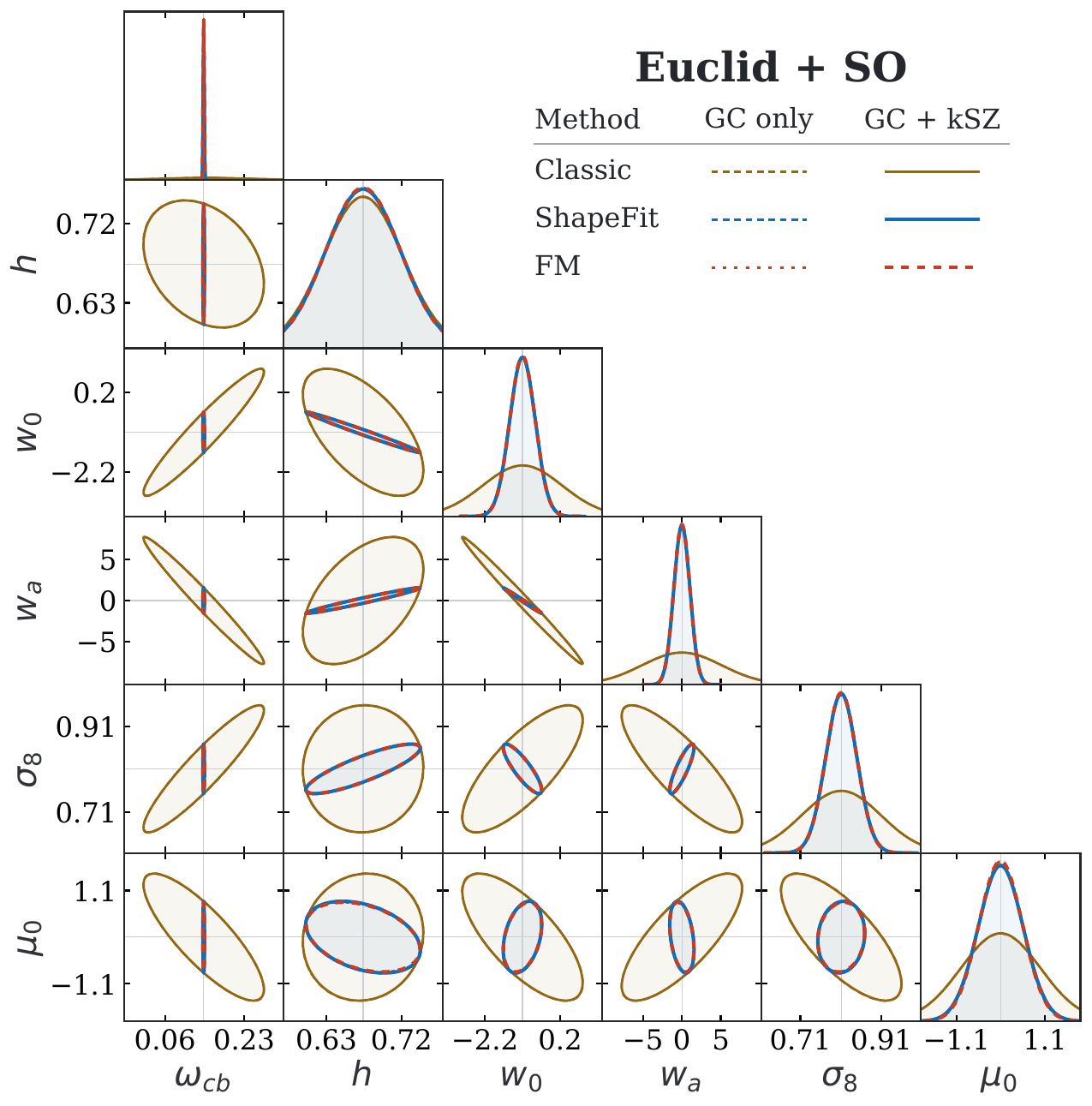}
    \includegraphics[width=0.49\linewidth]{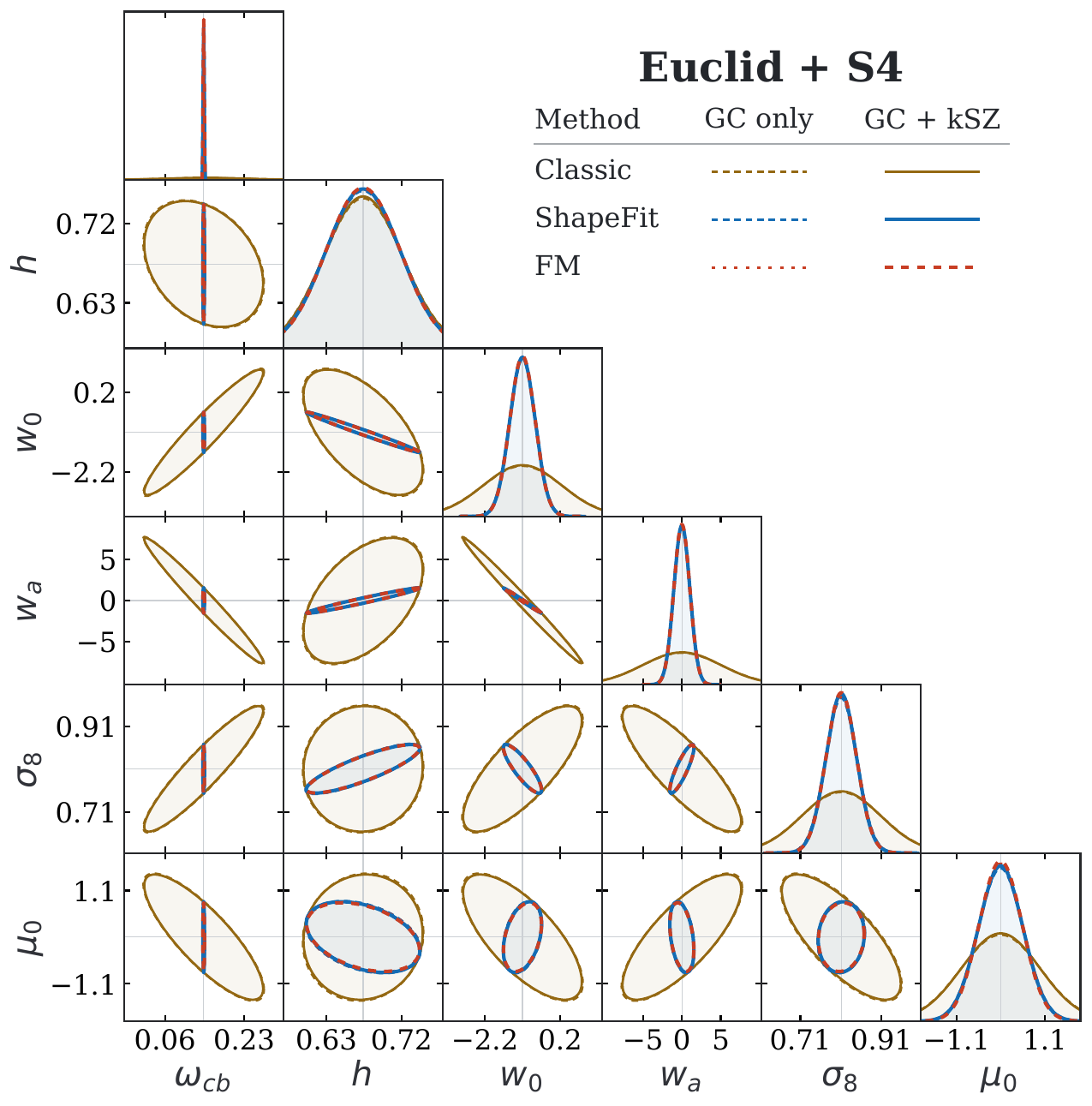}
    \caption{Similar to figure~\ref{fig:contours_DE_MG_DESI}, but for Euclid.}
    \label{fig:contours_DE_MG_Euclid}
\end{figure}
\begin{figure}[t!]
    \centering
    \includegraphics[width=0.49\linewidth]{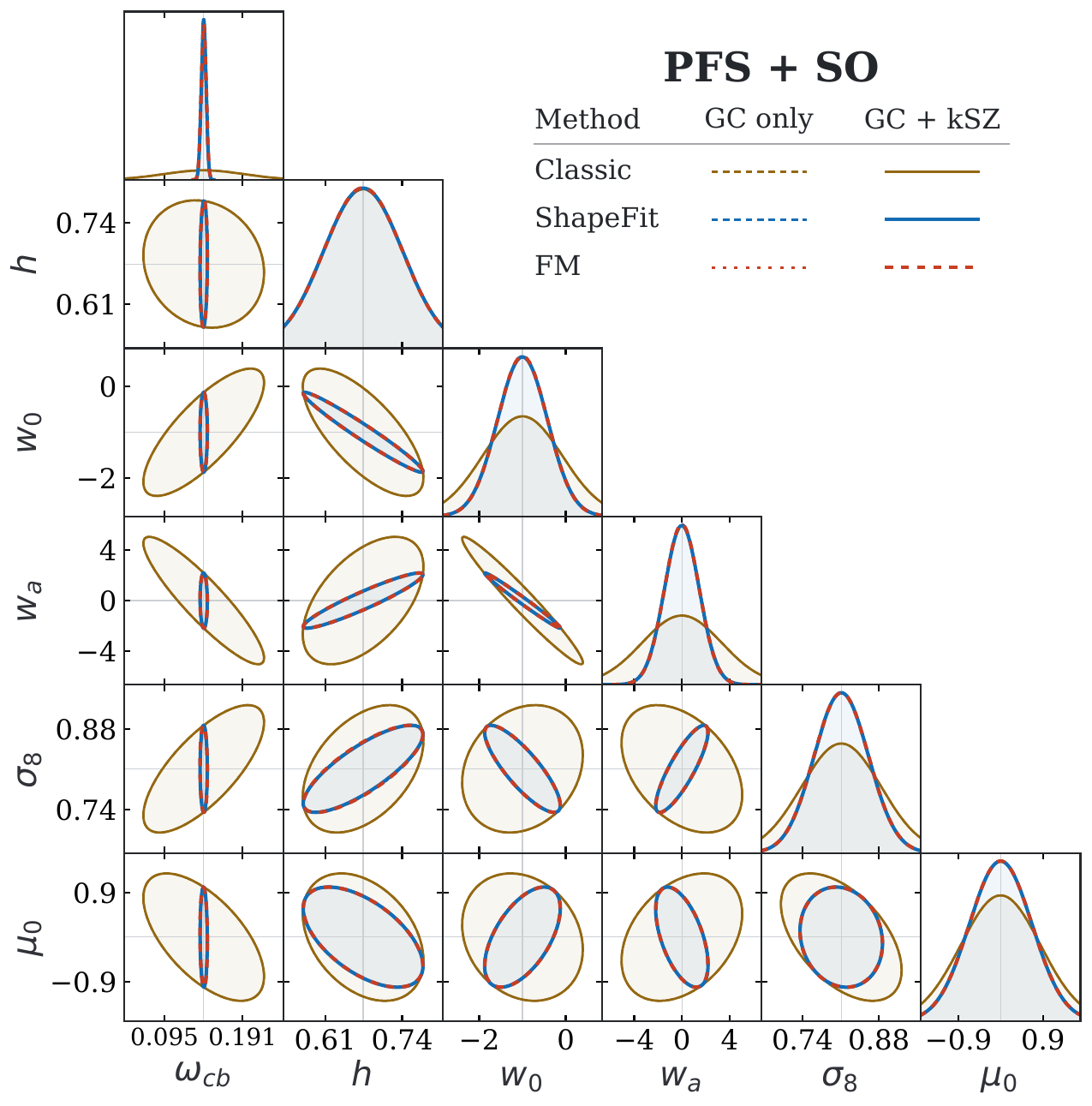}
    \includegraphics[width=0.49\linewidth]{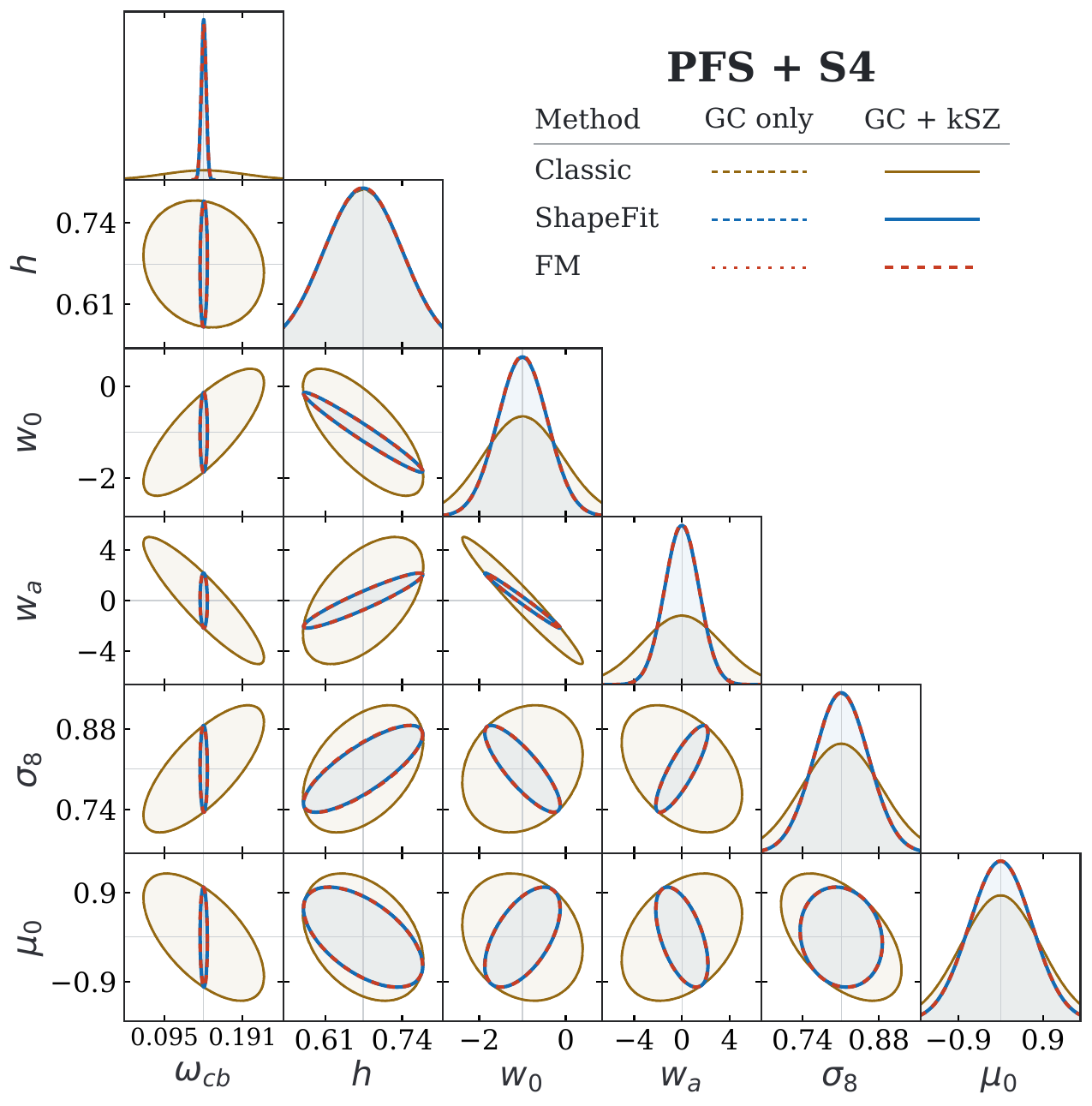}
    \caption{Similar to figure~\ref{fig:contours_DE_MG_DESI}, but for PFS.}
    \label{fig:contours_DE_MG_PFS}
\end{figure}
Here we show forecast 2-D parameter constraint contours of the dynamical DE model for CSST/Euclid/PFS+SO/S4 in figures~\ref{fig:contours_DE_CSST} to~\ref{fig:contours_DE_PFS}, and show those of the dynamical DE+MG model for CSST/Euclid/PFS+SO/S4 in figures~\ref{fig:contours_DE_MG_CSST} to~\ref{fig:contours_DE_MG_PFS}.

\section{Cosmological constraints for Stage-V surveys}
\label{app:cosmo_stageV}

\subsection{2-D parameter constraint contours}
\label{subapp:cosmo_2D_stageV}

\begin{figure}[t!]
    \centering
    \includegraphics[width=0.49\linewidth]{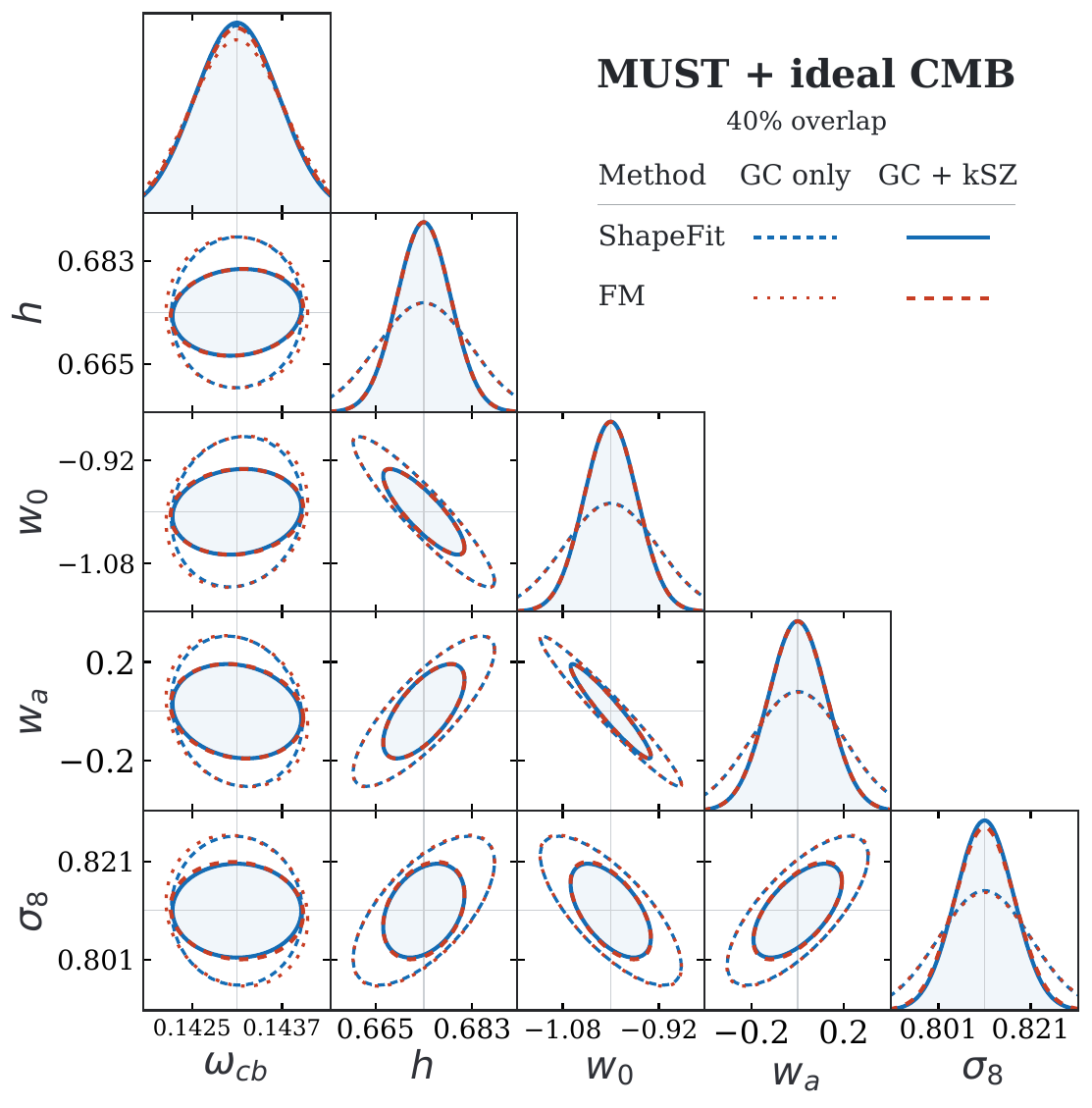}
    \includegraphics[width=0.49\linewidth]{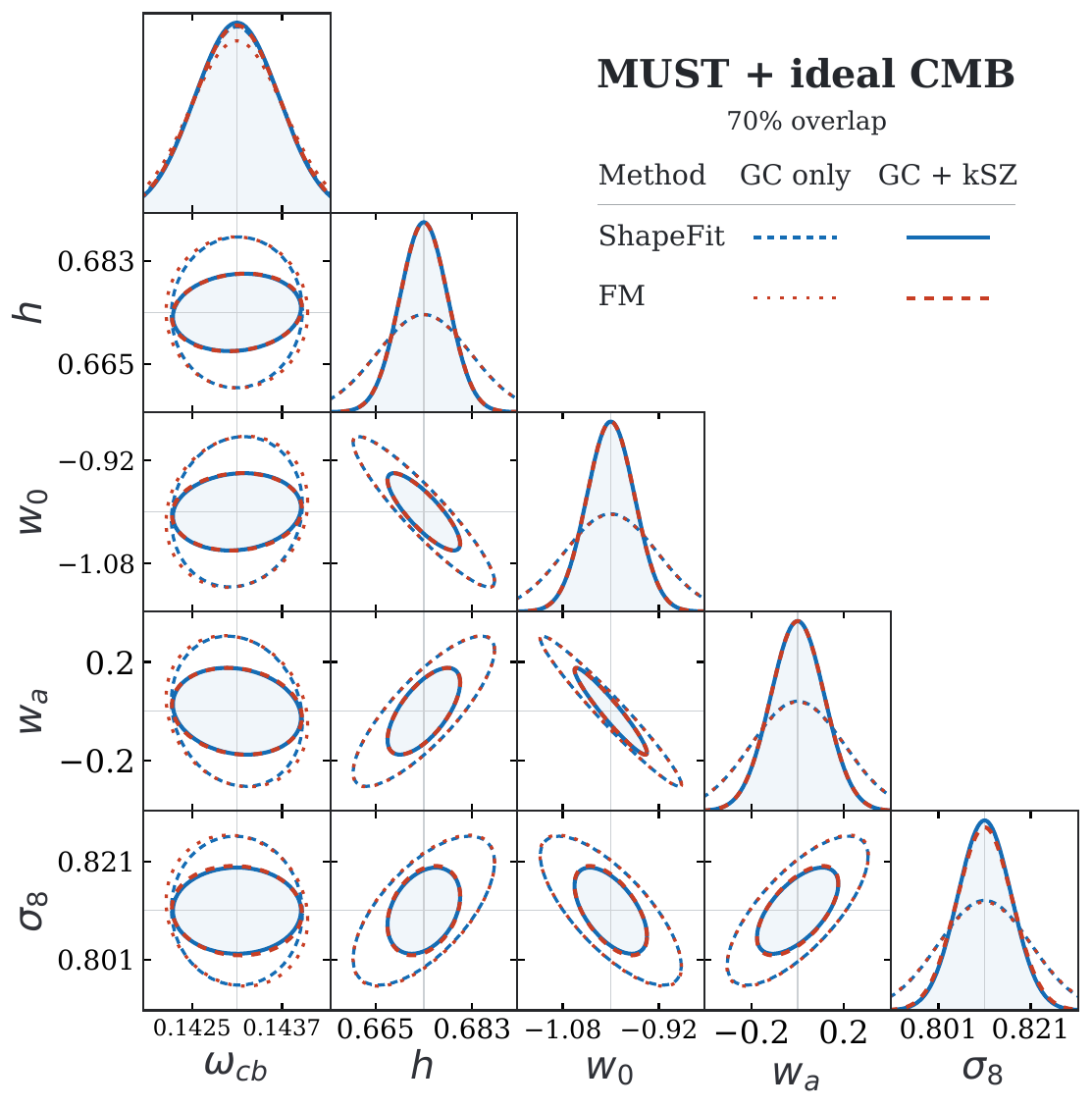}  
    \includegraphics[width=0.49\linewidth]{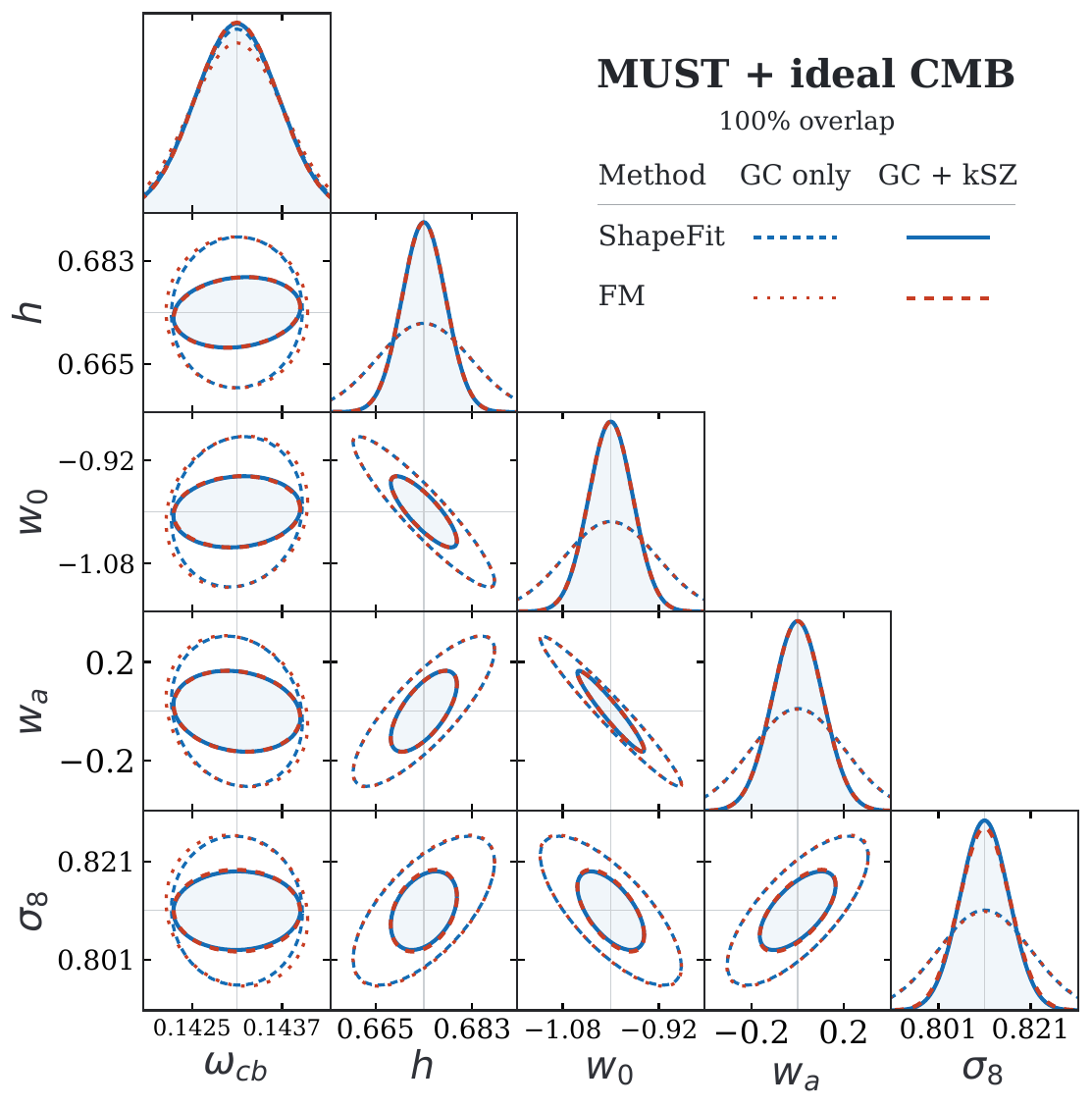}  
    \caption{Forecast 2-D confidence contours and 1-D PDFs for
cosmological parameters (including dynamical dark energy
parameters) from MUST combined with an ideal CMB experiment.}
    \label{fig:contours_DE_MUST}
\end{figure}
\begin{figure}[t!]
    \centering
    \includegraphics[width=0.49\linewidth]{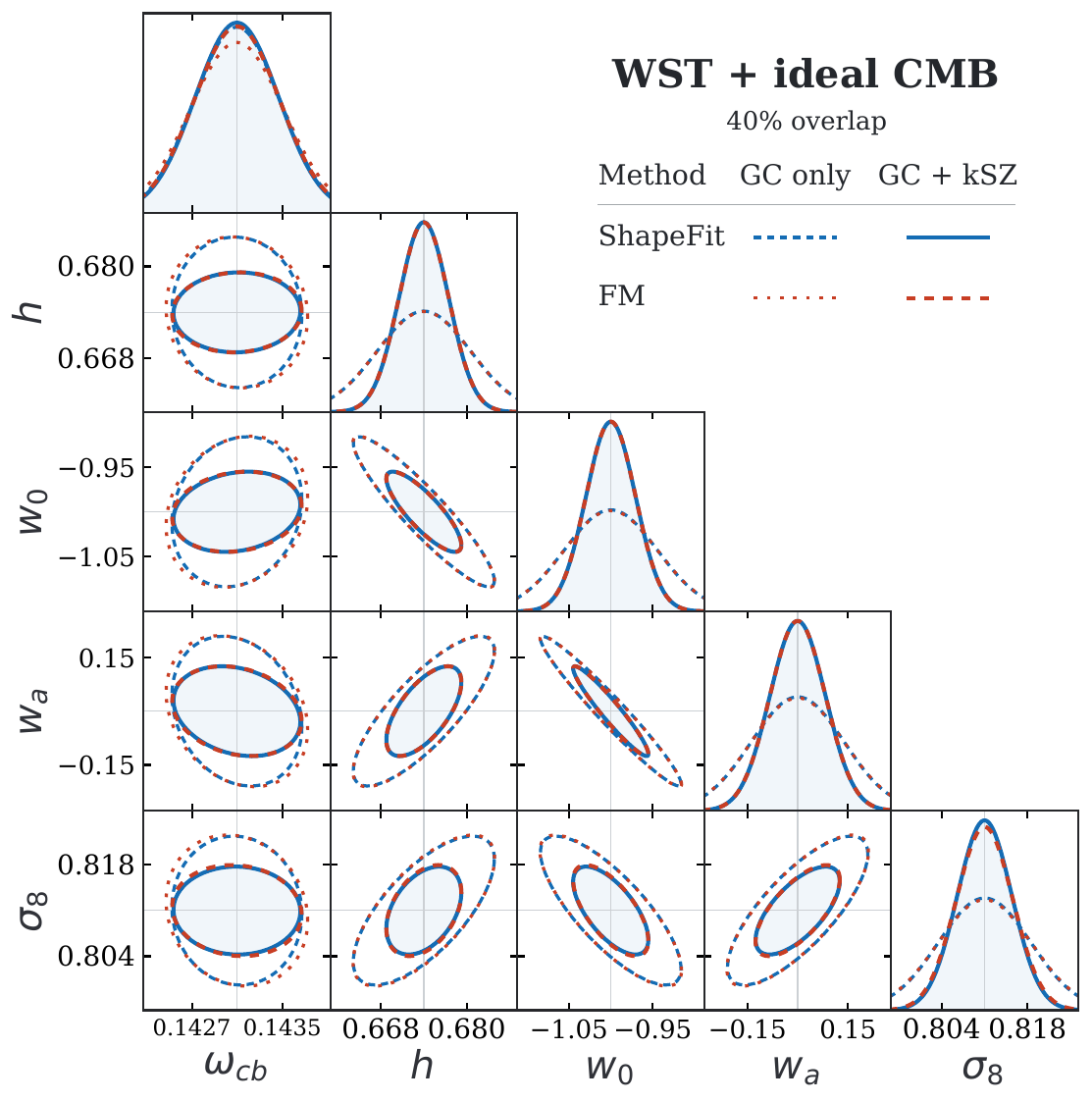}
    \includegraphics[width=0.49\linewidth]{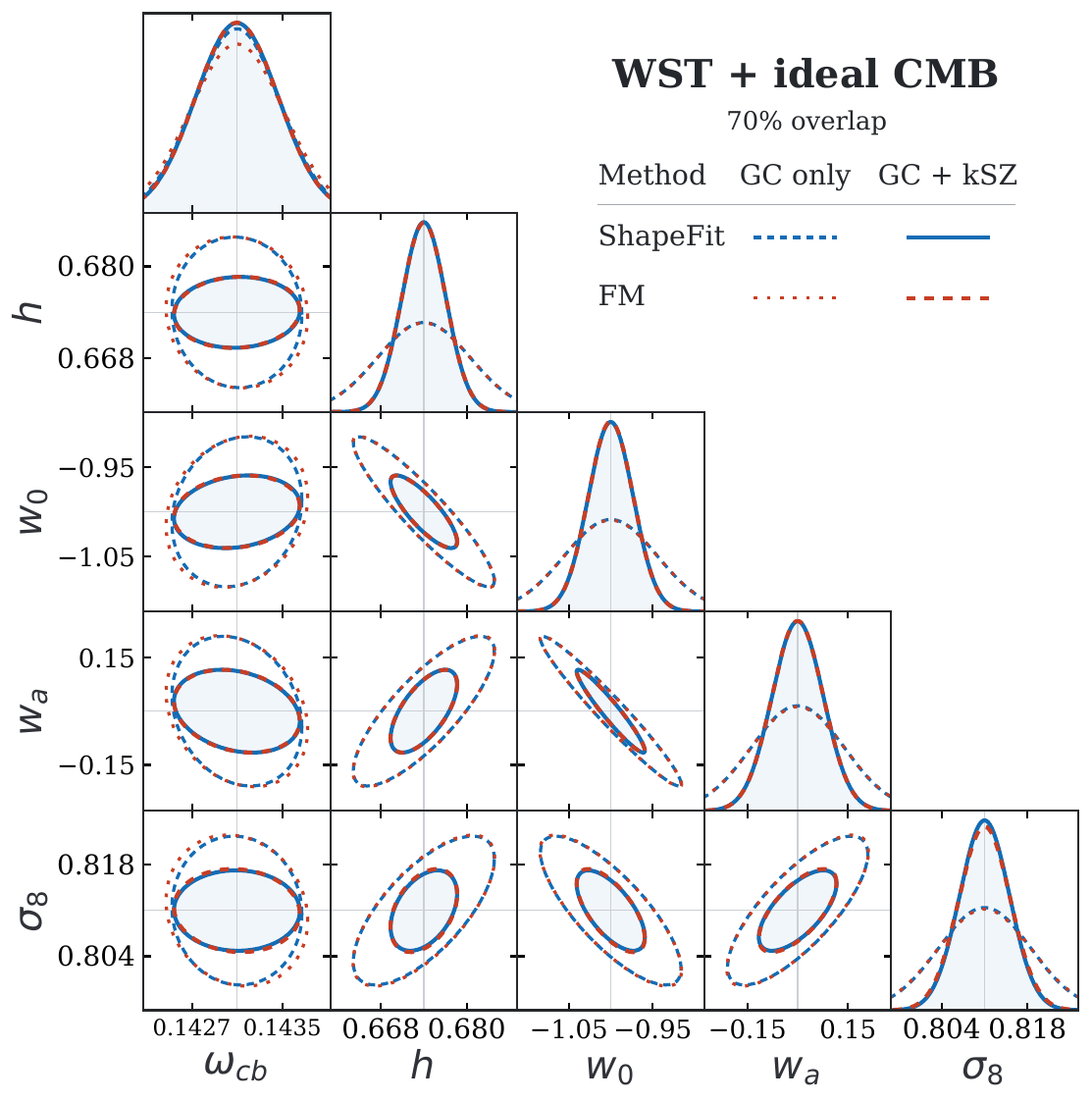}  
    \includegraphics[width=0.49\linewidth]{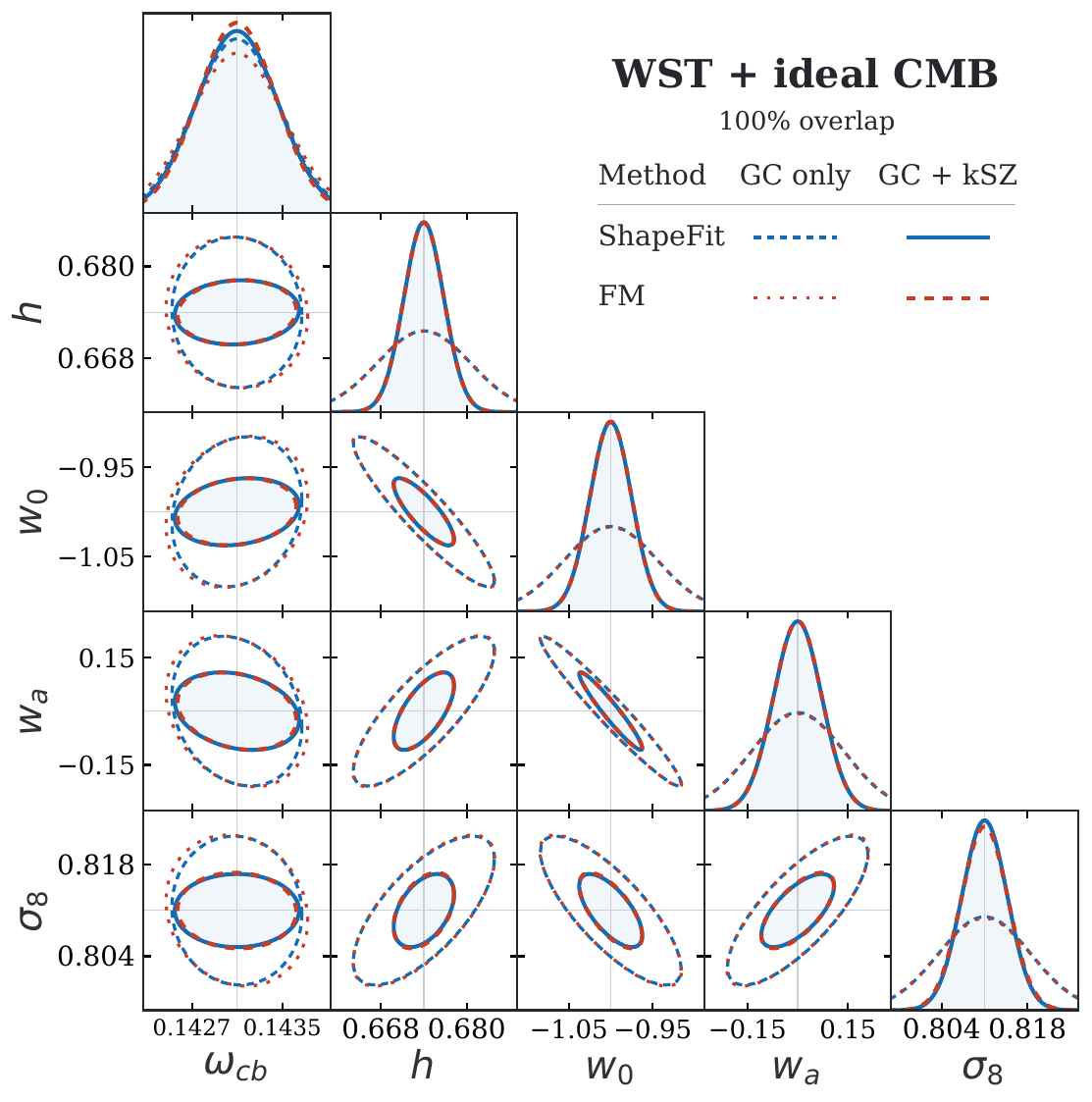}  
    \caption{As in figure~\ref{fig:contours_DE_MUST}, but for
a WST-like survey.}
    \label{fig:contours_DE_WST}
\end{figure}

\begin{figure}[t!]
    \centering
    \includegraphics[width=0.49\linewidth]{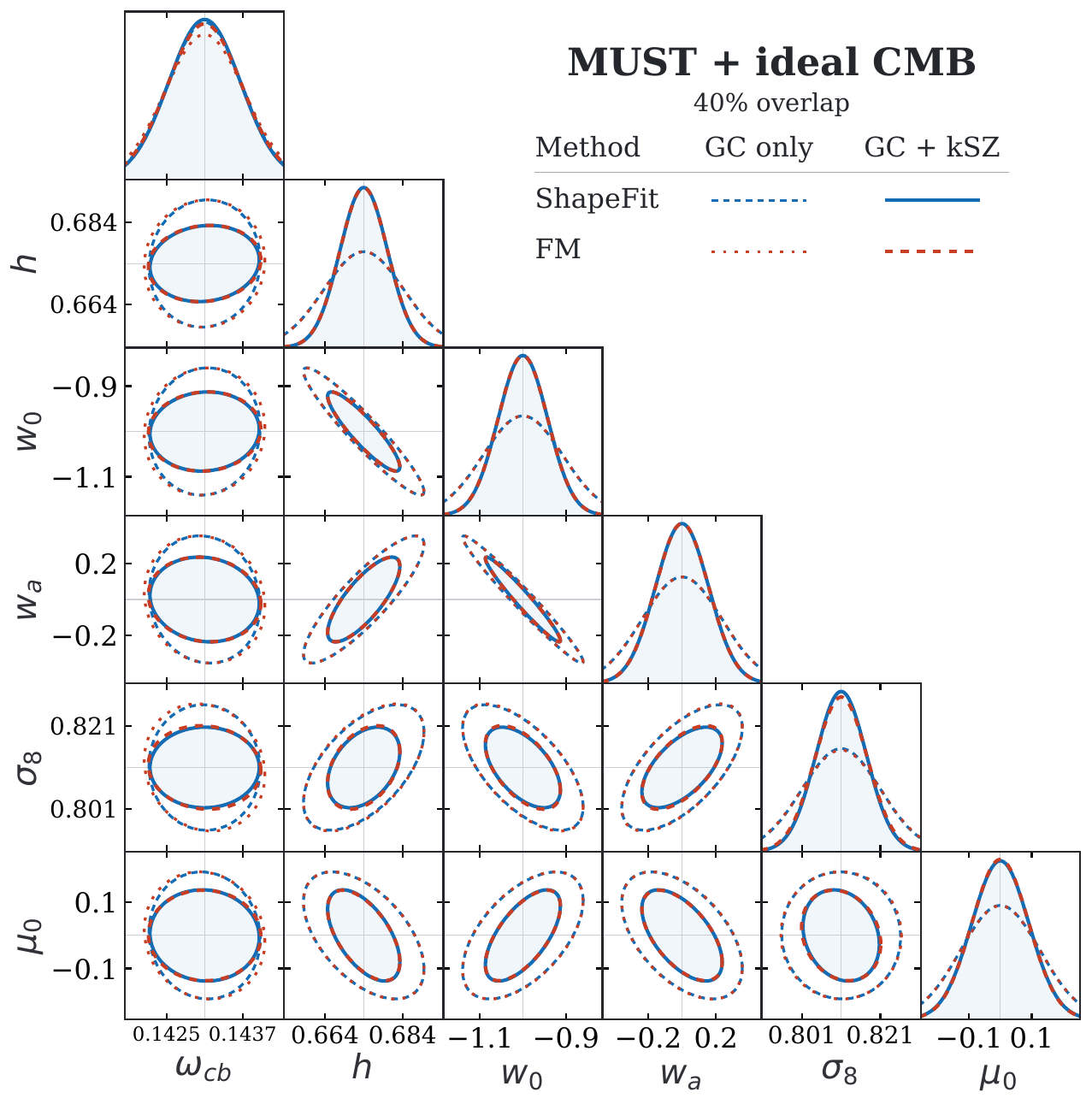}
    \includegraphics[width=0.49\linewidth]{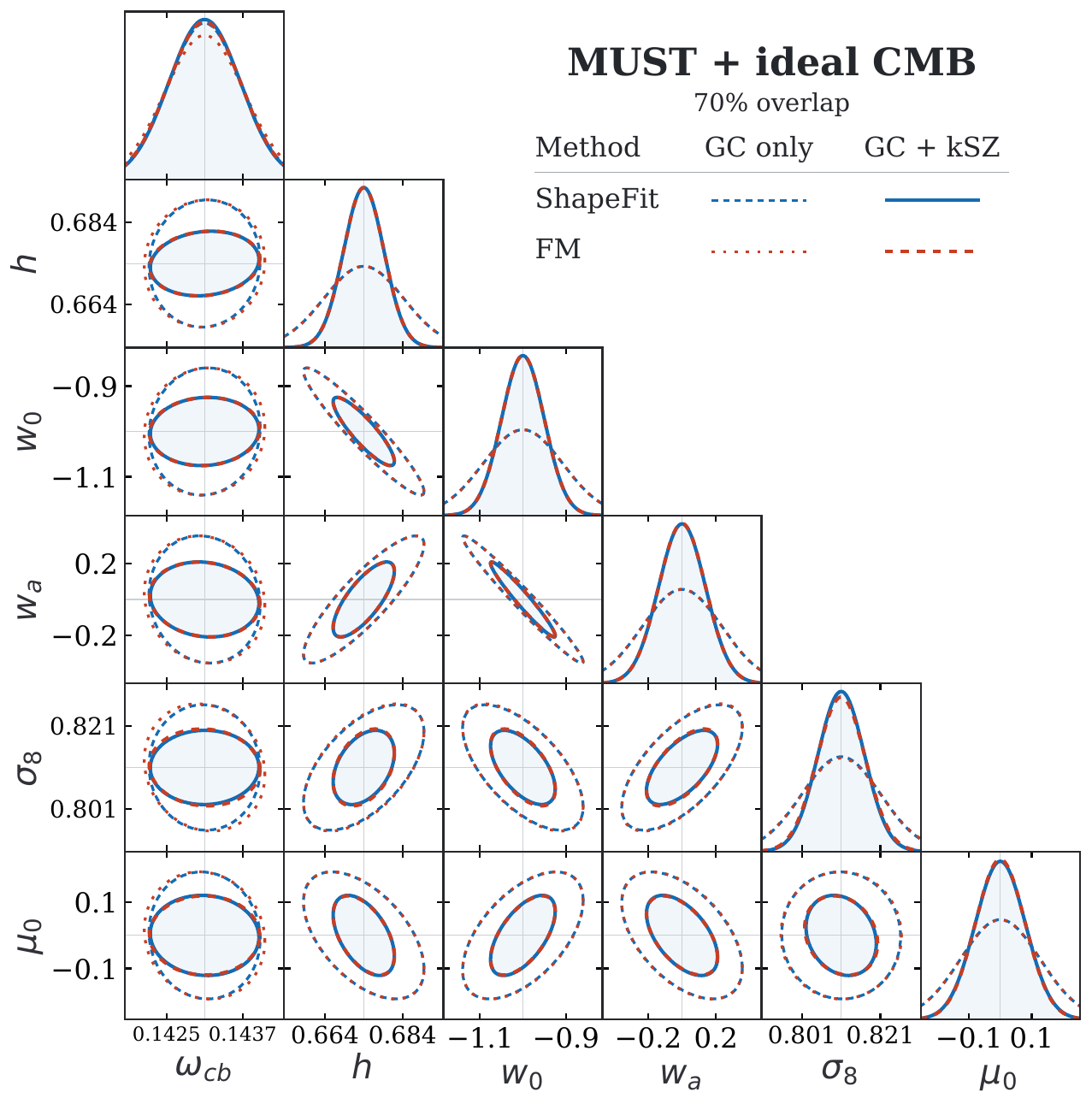}  
    \includegraphics[width=0.49\linewidth]{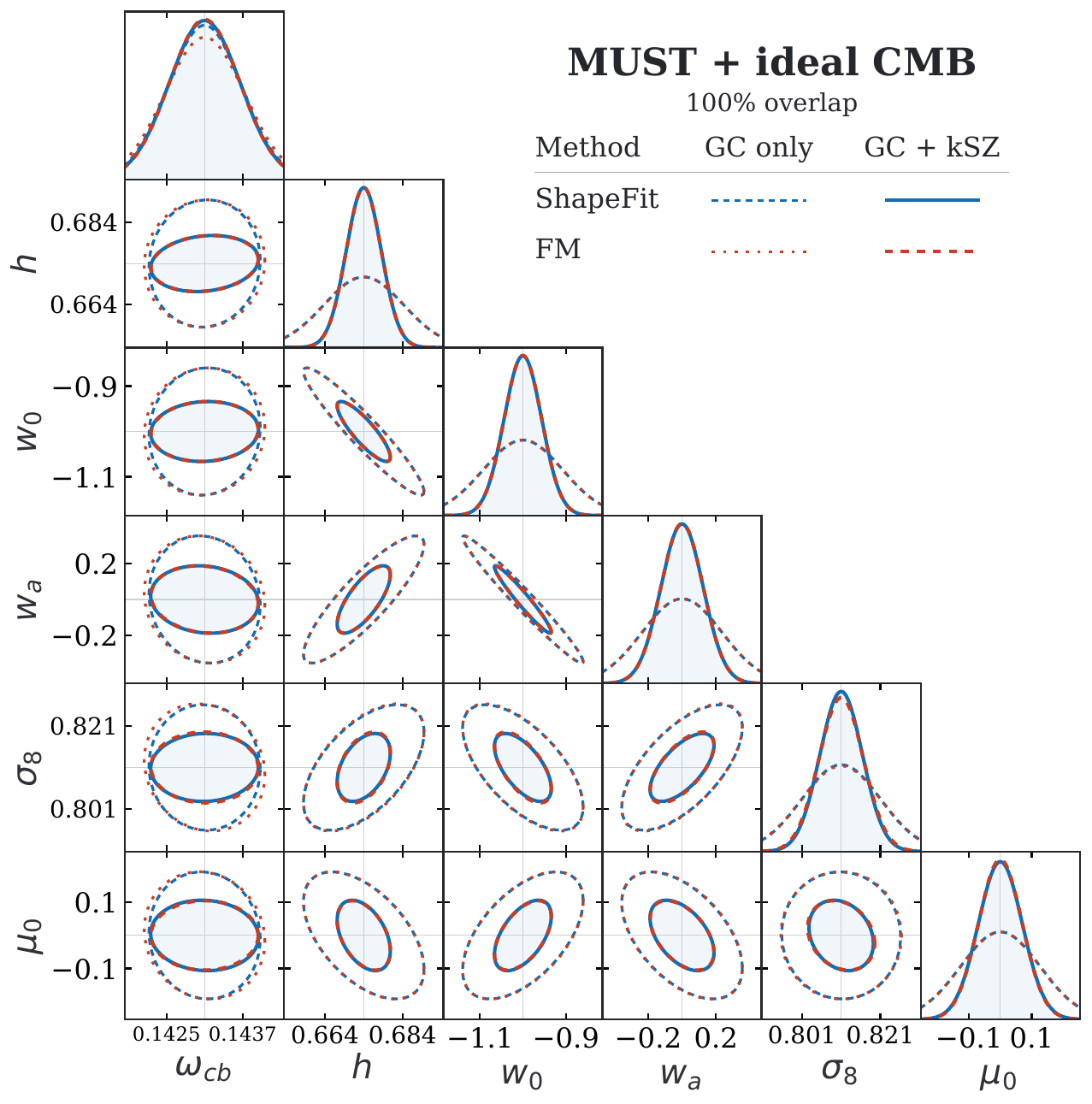}  
    \caption{As in figure~\ref{fig:contours_DE_MUST}, but with
the modified gravity parameter $\mu_0$ allowed to vary.}
    \label{fig:contours_DE_MG_MUST}
\end{figure}
\begin{figure}[t!]
    \centering
    \includegraphics[width=0.49\linewidth]{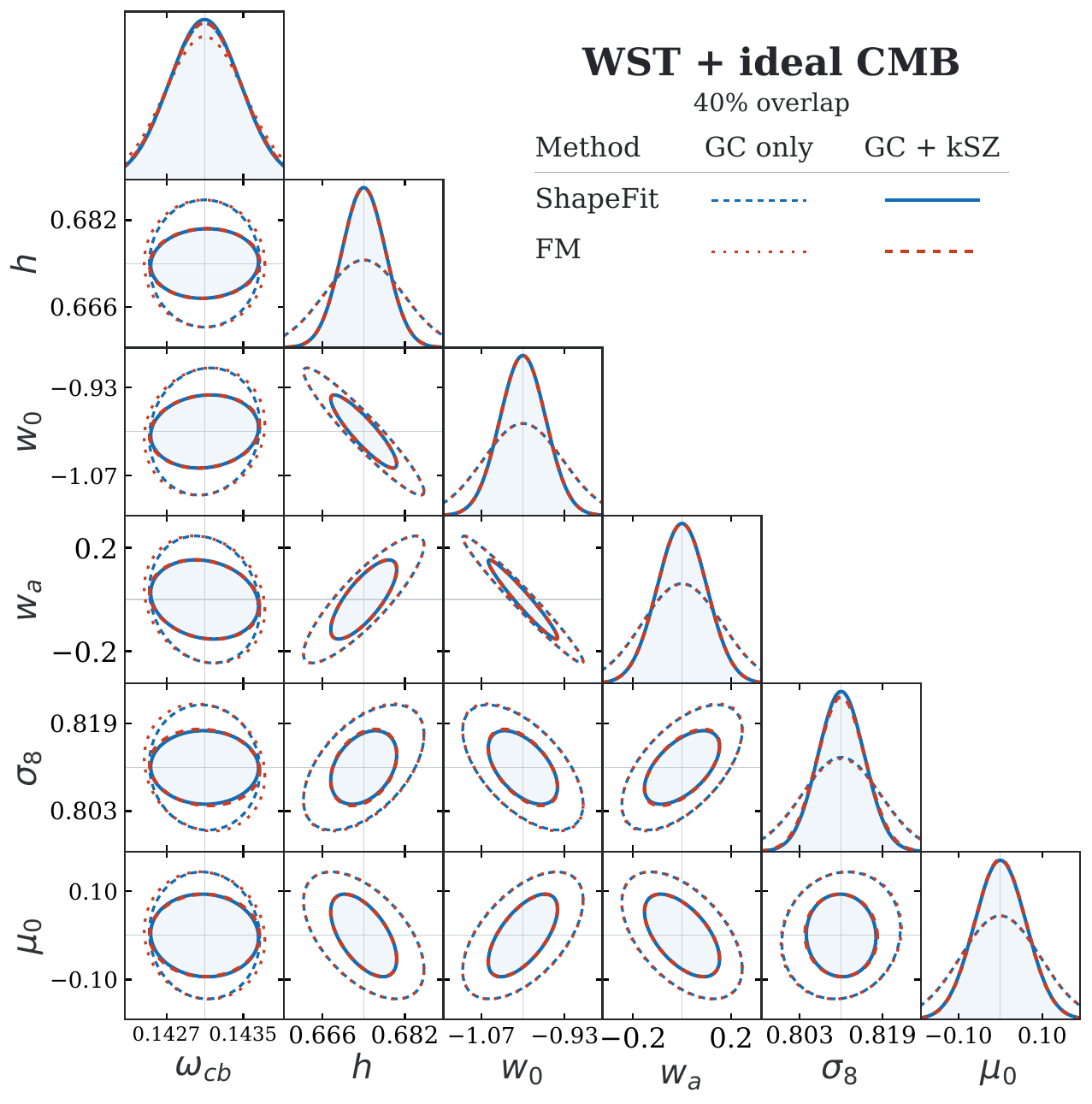}
    \includegraphics[width=0.49\linewidth]{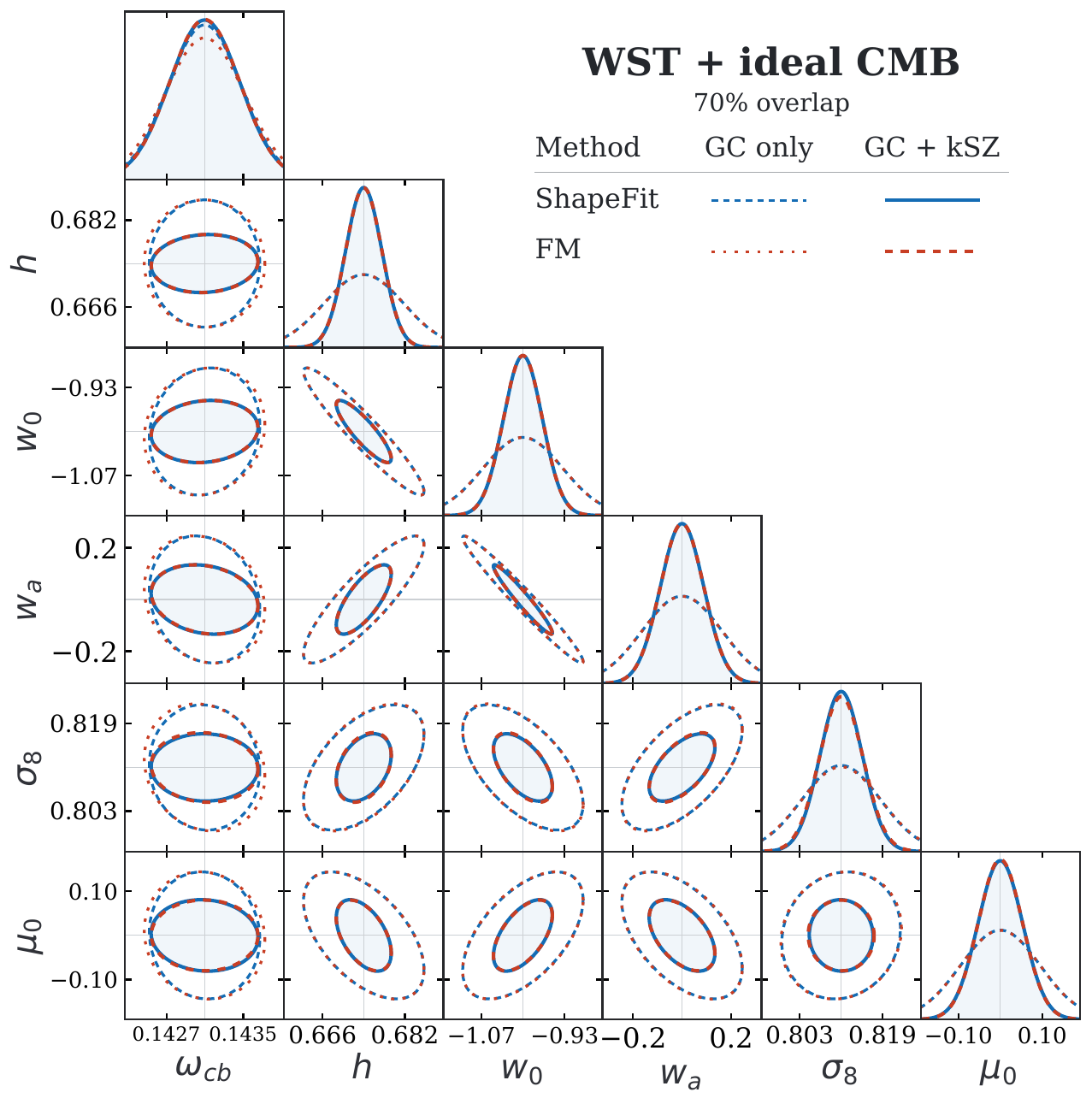}  
    \includegraphics[width=0.49\linewidth]{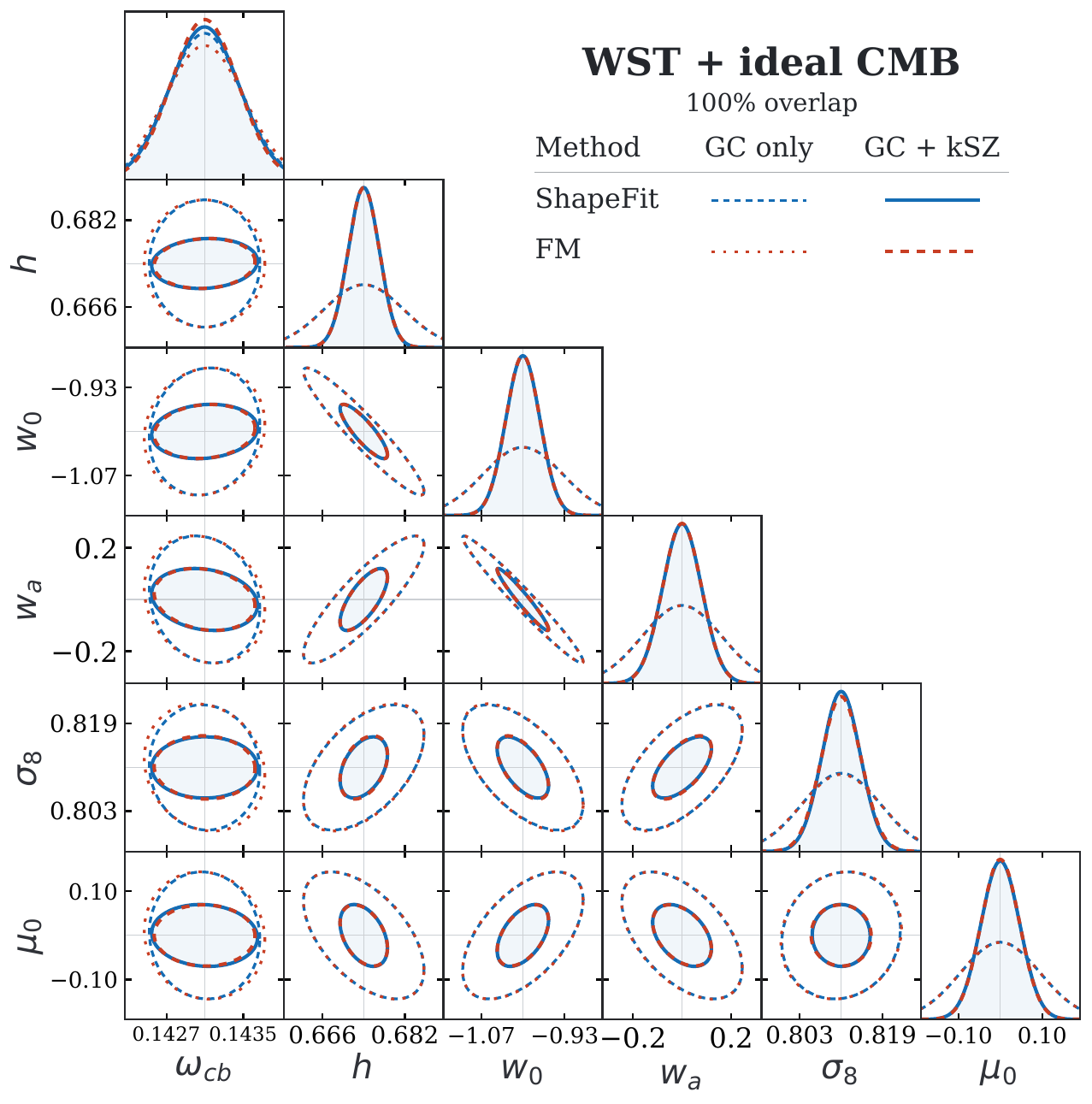}  
    \caption{As in figure~\ref{fig:contours_DE_WST}, but with
the modified gravity parameter $\mu_0$ allowed to vary.}
    \label{fig:contours_DE_MG_WST}
\end{figure}

Here we show forecast 2-D parameter constraint contours of the dynamical DE model for Stage-V surveys in figures~\ref{fig:contours_DE_MUST} and~\ref{fig:contours_DE_WST}, and show those of the dynamical DE+MG model for Stage-V surveys in figures~\ref{fig:contours_DE_MG_MUST} and~\ref{fig:contours_DE_MG_WST}.

\bibliographystyle{JHEP}
\bibliography{mybib}%

\end{document}